\documentclass[11pt,a4paper]{article}
\usepackage{float}

\newif\ifextendedfigures
\extendedfigurestrue

\usepackage{jheppub}
\usepackage[T1]{fontenc}
\usepackage[utf8]{inputenc}
\usepackage[english]{babel}
\usepackage{mathtools,amssymb,booktabs}
\usepackage{xcolor}
\newcommand{\epsEFT}{\varepsilon_{\mathrm{EFT}}}
\newcommand{\epsEFTmax}{\varepsilon_{\mathrm{EFT}}^{\max}}
\newcommand{\epsWKB}{\varepsilon_{\mathrm{WKB}}}
\newcommand{\xWKB}{x_{\mathrm{WKB}}}
\allowdisplaybreaks[1]
\numberwithin{equation}{section}
\hypersetup{hidelinks,pdftitle={Purity of cosmological perturbations in a contracting Horndeski universe}}

\title{Initial states and the purity of primordial perturbations in a contracting universe}

\author[a,b,c]{Yulia A. Ageeva}
\author[a,d]{and Zlata V. Evarovskaya}
\affiliation[a]{Institute for Nuclear Research of the Russian Academy of Sciences,
  60th October Anniversary Prospect 7a, 117312 Moscow, Russia}
\affiliation[b]{Institute for Theoretical and Mathematical Physics,
  M.V. Lomonosov Moscow State University, 119991 Moscow, Russia}
\affiliation[c]{Department of Particle Physics and Cosmology, Faculty of Physics,
  M.V. Lomonosov Moscow State University, 119991 Moscow, Russia}
\affiliation[d]{Department of Quantum Theory and High-Energy Physics, Faculty of Physics,
  M.V. Lomonosov Moscow State University, 119991 Moscow, Russia}
\abstract{
We study the quantum purity of scalar and tensor cosmological
perturbations in a contracting universe within the framework
of Horndeski scalar--tensor theory.
Using exact mode functions, we derive the leading contribution of
cubic interactions to the purity of a pair of scalar modes or tensor
modes of fixed helicity with opposite momenta.
Towards the past, adiabaticity improves, but mode frequencies approach
the lowest interaction scale of the effective theory. We derive the
resulting bounds on the initial time common to all modes in a given
frequency band.
For a narrow band around the pivot frequency, we compare a Gaussian
initial state with an interacting state specified by a local adiabatic
expansion of the cubic wavefunctional kernels.
On the reference background, the scalar purity at freeze-out depends
strongly on the preparation time for the Gaussian state and is nearly
independent of it for the adiabatic state. We attribute this difference
to destructive interference between initial and dynamically generated
correlations.
In both cases, scalar self-interactions dominate the scalar purity
deficit. At the same frequency, the much smaller tensor deficit arises
mainly from the coupling to two scalar modes.
For the Gaussian state, widening the traced frequency band can
invalidate the perturbative expansion of the scalar purity even when
all retained modes remain below the interaction scale.
}
\begin{document}
\maketitle
\section{Introduction}
\label{sec:introduction}

A contracting phase can generate nearly scale-invariant primordial
perturbations before a nonsingular bounce~\cite{Wands:1999,Finelli:2002,Battefeld:2015review,Brandenberger:2017review}.  We consider the Horndeski
construction of Ref.~\cite{AgeevaPetrovRubakov:2024}, which includes a
stable, subluminal continuation through a bounce to a general-relativistic
kination phase.  The power-law solution used below describes its early
contracting limit. We ask how strongly a given pair of
modes with momenta \(\mathbf p\) and \(-\mathbf p\) becomes entangled
with the other perturbations by the time it freezes out.
We consider in turn a scalar pair and a tensor pair of fixed helicity.
A convenient measure of this entanglement is the \textit{purity} of
the pair~\cite{DuasoPueyo:2025purity}.
The choice of a mode pair is motivated by the structure of the
quadratic Hamiltonian. In a homogeneous background
the latter couples each mode only to its partner
of opposite momentum. An initially pure pair thus remains pure even
when the two modes are strongly squeezed~\cite{Polarski:1996,Martin:2016}.
A cubic interaction couples \(\mathbf p\) to \(\mathbf k\) and
\(-\mathbf p-\mathbf k\)~\cite{Balasubramanian:2012}. The pair can
then lose purity. The magnitude of the leading correction to the purity provides
a check on the validity of perturbation theory~\cite{DuasoPueyo:2025purity,Cai:2025purity}.
Since the pair has unit purity at zeroth order, we require this
correction to remain much smaller than unity throughout the
evolution. A small correction at freeze-out alone does not
guarantee perturbative control at earlier times.

During inflation both scalar
perturbations~\cite{Nelson:2016,Burgess:2023minimal,Burgess:2024purity}
and gravitons~\cite{Lopez:2026,Burgess:2026tensor} contribute to the
decoherence\footnote{Decoherence refers to the suppression of interference
between distinct field configurations due to entanglement with
unobserved degrees of freedom. The purity provides a
basis-independent measure of the mixedness of the reduced state.} of a scalar mode. The gravitons themselves also lose
coherence~\cite{Ning:2023}. In a contracting Universe, one way to produce
decoherence is to couple the curvature perturbation to a second
field~\cite{Battarra:2014,Colas:2024fire}. Even for a single scalar
field, gravitational non-linearities entangle long and short modes in
ekpyrosis~\cite{Brahma:2021}.
To illustrate how the choice of subsystem affects the purity
deficit, we consider the cubic coupling of two scalar modes to a
graviton. For a scalar pair, we trace over a scalar mode and
a graviton, whereas for a tensor pair we trace over two scalar
modes. In the model considered here, scalar perturbations
propagate much more slowly than gravitons, \(c_s\ll c_T=1\).
A given frequency band therefore corresponds to a much larger
volume in momentum space for scalars than for gravitons.
As we show below, this explains why the same interaction
contributes much more to the tensor purity deficit than to
the scalar one.

We first introduce the model and briefly review the existing
theoretical and observational constraints on its parameters.
The model belongs to a subclass of Horndeski theory~\cite{Horndeski:1974wa}
(see Ref.~\cite{Kobayashi:2019hrl} for a review) with the action
\begin{align}
\label{eq:model-covariant-action}
&S_J=\int d^4x\sqrt{-g_J}
\left[G_2(\phi,X_J)-G_3(\phi,X_J)\Box_J\phi+G_4(\phi)R_J\right],
\\
&X_J=-\frac12 g_J^{\mu\nu}\partial_\mu\phi\partial_\nu\phi,\nonumber
\end{align}
with metric signature $(-,+,+,+)$. Here and below, the subscript
$J$ denotes quantities defined in the Jordan frame.  We specify its early-time
Lagrangian in unitary-gauge ADM variables~\cite{Arnowitt:1962hi,Gleyzes:2013ooa}:
\begin{align}
S_J=\int d^4x\sqrt{-g_J}\left[
A_2(\hat t,N)+A_3(\hat t,N)K
+A_4(\hat t\;)(K^2-K_{ij}K^{ij})
+B_4(\hat t\;)\,{}^{(3)}R\right],
\label{eq:eft-Jordan-ADM}
\end{align}
with
\begin{align}
A_2&=\hat g(-\hat t\;)^{-2\mu-2}
\left(c_2+\frac{d_2}{N}\right),
&A_3&=\hat g(-\hat t\;)^{-2\mu-1}
\left(c_3+\frac{d_3}{N}\right),\nonumber\\
A_4&=-B_4=-\frac{\hat g}{2}(-\hat t\;)^{-2\mu}.
\label{eq:eft-Jordan-functions}
\end{align}
Here $N$ is the lapse, $K_{ij}$ the extrinsic curvature and
${}^{(3)}R$ the intrinsic spatial curvature.  We fix the background
lapse to unity, so $\hat t=t_J$ and $g=\hat g>0$, see \cite{AgeevaPetrovRubakov:2024} for more details.  The
contracting solution is \cite{AgeevaPetrovRubakov:2024}
\begin{align}
\tau\equiv-t_J>0,\qquad a_J=d\tau^\chi,\qquad
H_J=-\frac{\chi}{\tau},\qquad 0<\chi<1,
\label{eq:eft-Jordan-background}
\end{align}
where $d$ fixes the arbitrary normalization of comoving spatial
coordinates, whereas $g$ determines the overall normalization of the
quadratic action. The phenomenologically relevant branch is obtained
by imposing the mild tuning $d_3=-2$. The background equations then give
\begin{align}
c_2=3\chi(2-\chi),\qquad
\varkappa\equiv(1+2\mu)c_3-d_2
=6+4(\mu-1)(1-\chi).
\label{eq:eft-background-algebraic}
\end{align}
We write the spatial metric in unitary gauge as
\(g_{ij}=a_J^2 e^{2\zeta}(e^h)_{ij}\), where \(\zeta\) is the
curvature perturbation and \(h_{ij}\) is transverse and traceless.
After eliminating the lapse and shift, the scalar and tensor quadratic
actions are~\cite{Kobayashi:2011nu}
\begin{align}
S^{(2)}_\zeta&=\int dt_J\,d^3x\,a_J^3
\left[\mathcal G_S\dot\zeta^2
-\frac{\mathcal F_S}{a_J^2}(\partial_i\zeta)^2\right],\nonumber\\
S^{(2)}_h&=\frac18\int dt_J\,d^3x\,a_J^3
\left[\mathcal G_T\dot h_{ij}^{\,2}
-\frac{\mathcal F_T}{a_J^2}(\partial_kh_{ij})^2\right],
\label{eq:model-quadratic-actions}
\end{align}
where $h_{ii}=\partial_i h_{ij}=0$, and
\begin{align}
\mathcal G_T=\mathcal F_T\equiv M_J^2=\frac{g}{\tau^{2\mu}},\qquad
\mathcal G_S=\frac{g g_S}{2\tau^{2\mu}},\qquad
\mathcal F_S=\frac{g f_S}{2\tau^{2\mu}}.
\label{eq:eft-Jordan-quadratic}
\end{align}
We use the compact notation
\begin{align}
\delta\equiv\mu-1,\qquad y\equiv1-\chi,
\label{eq:eft-delta-y}
\end{align}
so that the red-tilted branch corresponds to $\delta>0$ and $y>0$.
The explicit background solution gives
\begin{align}
g_S=\frac{6}{y^2},\qquad f_S=\frac{4\delta}{y},\qquad
c_s^2=\frac{f_S}{g_S}=\frac{2\delta y}{3}.
\label{eq:eft-contraction-sound-speed}
\end{align}
For \(\delta>0\) the kinetic and gradient terms have the
correct signs. The tensor propagation speed is unity. Since
\(a_J{\cal F}_T\) and \(a_J{\cal F}_S\) are both proportional to
\(\tau^{\chi-2\mu}\), the integral entering the no-go
theorem~\cite{Libanov:2016kfc,Kobayashi:2016xpl} converges in the past
for \(2\mu>1+\chi\). At the same time the effective Planck
mass tends to zero as \(\tau\to\infty\). The question is then how the
strong coupling scale compares with the rate of classical evolution
of the background~\cite{Ageeva:2020gti,Ageeva:2020Classical,Ageeva:2021StrongGravity,Ageeva:2022StrongCoupling}.

Next, the spectrum and tensor-to-scalar ratio satisfy
\begin{align}
n_s-1&=-\frac{2\delta}{y},&
\delta&=\frac{1-n_s}{2}y,\qquad
c_s^2=\frac{1-n_s}{3}y^2,
\label{eq:eft-tilt-relations}\\
\nu&=2-\frac{n_s}{2},&
r&=8g_Sc_s^{2\nu}
=48y^{2(\nu-1)}\left(\frac{1-n_s}{3}\right)^\nu.
\label{eq:eft-r-relation}
\end{align}
The small scalar sound speed and the slightly red scalar spectrum are
therefore controlled by the same small departure $\delta=\mu-1$ from
the scale-invariant solution~\cite{AgeevaPetrovRubakov:2024}. This also
controls the suppression of $r$. For the observed small tilt~\cite{Planck:2018parameters,Planck:2018inflation} the scalar
propagation is subluminal.

Other conditions \(2\mu+1>3\chi\) and \(2\mu>3\chi\)
enter for different reasons~\cite{AgeevaPetrovRubakov:2024,AgeevaKotenkoPetrov:2025}.
The former ensures the decay of the time-dependent long-wavelength
solutions and prevents the growth of anisotropy~\cite{Belinsky:1970ew}.
The latter is required by the freeze-out prescription used below.
The decay condition holds automatically for \(\mu>1\),
$0<\chi<1$. For \(d_3=-2\), the tree-level partial-wave condition at freeze-out
\(E_{\rm strong}(\tau_f)>E_{\rm class}(\tau_f)\) gives a lower bound
on \(r\) at fixed tilt~\cite{AgeevaPetrovRubakov:2024},
complementary to the observational upper bound.
We use the bound obtained in Ref.~\cite{Tristram:2021tvh} by
combining Planck and BICEP/Keck~\cite{BICEP:2021xfz} measurements
with baryon acoustic oscillation data.

There is a further restriction specific to the choice of
the initial state. Even if the homogeneous solution is an
attractor~\cite{Ageeva:2026attractors}, one still has to specify the quantum
state of the perturbations. Following a mode
towards the past improves the adiabatic approximation, but also brings
its frequency closer to the interaction scale.
Can one then choose a single initial time for all the modes
entering the calculation of the purity? If so, to what extent does the
purity at freeze-out depend on this choice? Interactions before that time
generally give rise to non-Gaussian initial correlations~\cite{Agarwal:2013,Collins:2014}.
Imposing a Gaussian state at two different times amounts to preparing
two different states.

The choice of initial state can also affect the scalar bispectrum
and hence the observational constraints on the model.
For the contracting background considered here, the scalar
bispectrum was calculated in Ref.~\cite{AgeevaKotenkoPetrov:2025}.
That analysis uses a conformal transformation to power-law
$G$-inflation~\cite{Kobayashi:2010}, regular at every finite time, and a leading expansion
in slowly varying Einstein-frame quantities~\cite{DeFelice:2011zh,DeFelice:2013ar}.
On uniform-field slices the conformal factor is
spatially homogeneous, so the transformation leaves \(\zeta\)
and \(h_{ij}\) unchanged~\cite{Gong:2011,AgeevaStepanov:2026}.\footnote{For the same physical state, the bispectrum is therefore
identical in both frames. We use the Einstein-frame constraints
to define a reference region in parameter space. Their validity
for the initial states considered here remains to be checked.}
The local result
obeys Maldacena's consistency relation~\cite{Maldacena:2002vr},
$f_{\rm NL}^{\rm local}=5(1-n_s)/12$. The equilateral and enfolded
constraints do not remove the region already selected by the
power spectrum and unitarity bounds.
We adopt the enfolded interval of
Ref.~\cite{AgeevaKotenkoPetrov:2025}, where the enfolded amplitude
is defined as half the difference between the equilateral and
orthogonal amplitudes constrained by Planck~\cite{Planck:2018ng}.
We use this region as a reference for the background.
Whether the two states prepared at finite time satisfy the same
bispectrum bounds remains to be checked.

We also note, that in Horndeski inflation the mixed and tensor bispectra were
calculated to leading order in slow variation in
\cite{Gao:2011vs,Gao:2012ib}. For power-law contraction the scalar
and tensor bispectra were obtained in Ref.~\cite{Akama:2019qeh} and,
for exactly scale-invariant spectra, the mixed bispectra in
Ref.~\cite{Akama:2025}. In \cite{AgeevaStepanov:2026}
the mixed and tensor bispectra were calculated to first order in slow
variation and authors applied their results to the model considered here.
One observation of Ref.~\cite{AgeevaStepanov:2026} is
particularly relevant to our calculation. Let \(q\) and \(k\)
be the graviton and scalar momenta in
\(\langle h\zeta\zeta\rangle\). For equal frequencies we have
\(q/k=c_s\ll1\), since \(c_T=1\). Thus the momentum triangle
is squeezed, yet the graviton oscillates as fast as the scalars.
The consistency relation for a soft graviton does not determine
the bispectrum in this configuration. Precisely such configurations
enter the dominant contribution to the tensor purity deficit
when the traced modes lie in a narrow frequency band around
the observed mode.

The mixed bispectrum and the corresponding contribution to the
tensor purity deficit depend on the same cubic kernel of the
wavefunctional, but in different ways. An equal-time field
bispectrum probes only \(|\Psi|^2\) and is therefore insensitive
to the phase of the wavefunctional. In a partial trace, however,
the observed pair can have different configurations in the bra
and ket. A phase coupling the pair to its environment can thus
affect the purity while leaving the bispectrum unchanged~\cite{Sou:2023,Ning:2023}. When the phase comes from a total time derivative,
the canonical momentum shifts as well~\cite{Braglia:2024}.
If the shift mixes different Fourier modes, using the shifted
momentum to define the pair changes the subsystem~\cite{Zanardi:2004,Sano:2025,Lu:2026boundary}.
We therefore specify the canonical variables that define the
subsystem and calculate both the real and imaginary parts of
the cubic wavefunctional kernels using the exact mode functions.

The momentum integrals which enter the purity and the
partial-wave unitarity bound are different. In the scattering
problem the available phase space at fixed energy depends on the
propagation speeds~\cite{Ageeva:2023Unitarity}. In the partial trace
we integrate over all momentum triangles in the chosen band
with one momentum fixed.

The paper is organized as follows. In Section~\ref{sec:purity} we specify the state and the choice of
canonical variables and obtain the leading correction to the purity.
In Section~\ref{sec:comparison} we determine when the initial conditions
can be imposed within the effective field theory (EFT).
Section~\ref{sec:purity-results} contains our results for both pairs.
We conclude in Section~\ref{sec:conclusions}. We give the estimates of
the interaction scales in Appendices~\ref{sec:eft_constraints}
and~\ref{sec:eft_mixed_tensor_constraints}, the cubic action and kernels
in Appendix~\ref{sec:purity-cubic}, and the details of the calculation
in Appendices~\ref{sec:purity-numerics} and~\ref{sec:prep-details}.

\section{Reduced state and purity of a mode pair}
\label{sec:contracting-purity}
\label{sec:purity}

In this section, we first specify the canonical variables that define the
momentum pair. We then give the initial wavefunctional and fix the
boundary terms in the action, since we evolve the state between two
finite times.

\subsection{Canonical variables and finite-time state}

We use Jordan-frame time \(t=t_J\) and scale factor \(a=a_J\)
as in Eq.~\eqref{eq:eft-Jordan-background}. With unit background lapse
and tensor speed, the conformal time is given by
\begin{align}
d\eta
&=
\frac{dt}{a},
&
\eta
&=
-\frac{\tau^{y}}{dy},
&
\tau
&=
-t>0,
&
y
&=
1-\chi.
\label{eq:purity-contracting-conformal-time}
\end{align}
It is useful to introduce the tensor-frame scale factor and the scalar
normalization
\begin{align}
a_{(h)}
&=
a\sqrt{\mathcal G_T},
&
z_S
&=
a\sqrt{2\mathcal G_S}.
\label{eq:purity-contracting-normalizations}
\end{align}
Both quantities are invariant under a regular conformal transformation
when they are viewed as normalizations of the physical perturbations at
fixed coordinates. On the power-law background,
\begin{align}
a_{(h)}
&=
d\sqrt g\,\tau^{\chi-\mu},
&
z_S
&=
d\sqrt{g g_S}\,\tau^{\chi-\mu},
&
g_S
&=
\frac{6}{y^2},
\label{eq:purity-contracting-normalizations-background}
\end{align}
so their logarithmic conformal-time derivatives coincide. We write
\begin{align}
\sigma(\eta)
&\equiv
\frac{z_S'}{z_S}
=
\frac{a_{(h)}'}{a_{(h)}}
=
\frac{\frac12-\nu}{\eta},
&
\nu
&=
\frac{1+2\mu-3\chi}{2y}
=
2-\frac{n_s}{2}.
\label{eq:purity-contracting-sigma}
\end{align}

The scalar canonical field and the canonical tensor matrix are defined by
\begin{align}
v_S
&=
z_S\zeta,
&
\mathsf h_{ij}
&=
a_{(h)}h_{ij},
\nonumber\\
\mathsf h_{ij}(\mathbf k)
&=
\sqrt2\sum_{\lambda=\pm2}
e_{ij}^{\lambda}(\widehat{\mathbf k})
v_{T,\lambda}(\mathbf k),
&
e_{ij}^{\lambda}e_{ij}^{\lambda' *}
&=
2\delta_{\lambda\lambda'}.
\label{eq:purity-contracting-canonical-fields}
\end{align}
The factor \(\sqrt2\) in the tensor decomposition ensures unit residue for
each helicity. We shall repeatedly use the combinations
\begin{align}
Y
&=
v_S'-\sigma v_S,
&
W
&=
\partial^{-2}Y,
&
Z_{ij}
&=
\mathsf h_{ij}'-\sigma\mathsf h_{ij}.
\label{eq:purity-contracting-YWZ}
\end{align}
Substitution in the reduced action~\eqref{eq:model-quadratic-actions}
gives, without further integration by parts,
\begin{align}
S_2
={}&
\frac12\int d\eta\,d^3x
\left[
Y^2-c_s^2(\partial_i v_S)^2
\right]
\nonumber\\
&+
\frac12\sum_{\lambda=\pm2}
\int d\eta\,d^3x
\left[
\left(v_{T,\lambda}'-\sigma v_{T,\lambda}\right)^2
-(\partial_i v_{T,\lambda})^2
\right].
\label{eq:purity-contracting-quadratic-action}
\end{align}
The scalar and tensor free modes obey
\begin{align}
&u_{A,k}''
+
\left[
c_A^2k^2-\frac{\nu^2-\frac14}{\eta^2}
\right]u_{A,k}
=
0,
\\
&u_{A,k}u_{A,k}^{*\prime}
-u_{A,k}'u_{A,k}^*
=
i,\label{eq:purity-contracting-mode-equation}
\\
&c_T
=
1,
\quad A=S,T.
\nonumber
\end{align}
We use the normalized Hankel solution
\begin{align}
u_{A,k}(\eta)
&=
\frac{\sqrt{-\pi\eta}}{2}
e^{i\pi(2\nu+1)/4}
H_{\nu}^{(1)}(-c_Ak\eta),
\label{eq:purity-contracting-Hankel-mode}
\end{align}
whose short-wavelength limit is
\begin{align}
u_{A,k}(\eta)
&\longrightarrow
\frac{e^{-ic_Ak\eta}}{\sqrt{2c_Ak}}
\qquad
\text{for}
\qquad
-c_Ak\eta\gg1.
\label{eq:purity-contracting-Hankel-WKB}
\end{align}
The bulk-to-boundary profiles normalized at the evaluation slice
\(\eta=\eta_\star\) are
\begin{align}
K_A(k,\eta)
&\equiv
\frac{u_{A,k}^*(\eta)}
{u_{A,k}^*(\eta_\star)},\quad
K_A(k,\eta_\star)
=
1,
\nonumber\\
D_AK_A(k,\eta)
&\equiv
K_A'(k,\eta)-\sigma(\eta)K_A(k,\eta)
=
-c_Ak
\sqrt{\frac{-\eta}{-\eta_\star}}
\frac{
H_{\nu-1}^{(2)}(-c_Ak\eta)
}{
H_{\nu}^{(2)}(-c_Ak\eta_\star)
}.
\label{eq:purity-contracting-bulk-boundary}
\end{align}
In the unintegrated quadratic convention of
Eq.~\eqref{eq:purity-contracting-quadratic-action}, the Gaussian
wavefunctional kernel is
\begin{align}
&A_A(k;\eta_\star)
=
-i\left[
\frac{u_{A,k}^{*\prime}}{u_{A,k}^*}
-\sigma
\right]_{\eta_\star},\\
&
a_A(k;\eta_\star)
\equiv
\operatorname{Re}A_A(k;\eta_\star)
=
\frac{1}{2|u_{A,k}(\eta_\star)|^2}
=
\frac{
2
}{
\pi(-\eta_\star)
\left|
H_\nu^{(1)}(-c_Ak\eta_\star)
\right|^2
}.
\label{eq:purity-contracting-Gaussian-width}
\end{align}
The term proportional to \(\sigma\) is the canonical momentum
contribution associated with the action in
Eq.~\eqref{eq:purity-contracting-quadratic-action}. Equivalently, one may
integrate the quadratic cross term by parts and retain the resulting
quadratic endpoint. The two conventions differ only by a phase that
factorizes over momentum pairs and therefore does not change the purity.

The purity formalism of Ref.~\cite{DuasoPueyo:2025purity} starts from the
wavefunctional of a specified state on the time slice at which the reduced
density matrix is constructed; it does not, by itself, prescribe how that
state was prepared. In the de Sitter examples of
Ref.~\cite{Cai:2025purity}, the Bunch--Davies state is selected in the
asymptotic past and the interaction-generated wavefunction coefficients
are obtained by integrating from the corresponding \(i\epsilon\) contour.
No independent non-Gaussian boundary functional is added at that
asymptotic boundary. If the same interacting state were instead described
from a finite time \(\eta_i\), the evolution accumulated before \(\eta_i\)
would generically appear as a nonzero initial non-Gaussian kernel.

In the red-tilted contracting solution the interacting
theory ceases to be weakly coupled towards the past. For both
preparations we fix the quadratic kernel at finite \(\eta_i\)
using the positive-frequency Hankel mode~\eqref{eq:purity-contracting-Hankel-mode}.
This requires no interacting evolution from \(\eta=-\infty\).
Our Gaussian reference state is
\begin{align}
\Psi_i[v_S,v_T]
={}&
{\cal N}_i
\exp\Bigg\{
-\frac12\int_{\mathbf k}
A_{S,i}(k)
v_{S,\mathbf k}v_{S,-\mathbf k}
\nonumber\\
&\hspace{19mm}
-\frac12\sum_{\lambda=\pm2}
\int_{\mathbf k}
A_{T,i}(k)
v_{T,\lambda,\mathbf k}
v_{T,\lambda,-\mathbf k}
\Bigg\},
\label{eq:purity-contracting-initial-state}
\end{align}
where \(\int_{\mathbf k}\equiv\int d^3k/(2\pi)^3\) and
\begin{align}
A_{A,i}(k)
&=
-i\left[
\frac{u_{A,k}^{*\prime}}{u_{A,k}^*}
-\sigma
\right]_{\eta_i}.
\label{eq:purity-contracting-initial-Gaussian-kernel}
\end{align}
Its initial cubic kernels vanish,
\begin{align}
\psi_{SSS,i}
&=
\psi_{SST,i}
=
\psi_{STT,i}
=
\psi_{TTT,i}
=
0.
\label{eq:purity-contracting-zero-initial-cubic}
\end{align}
We refer to this choice as G. It allows us to isolate the
entanglement generated after \(\eta_i\). In the second state, A, we
keep the same quadratic kernel~\eqref{eq:purity-contracting-initial-Gaussian-kernel}
and obtain the initial cubic kernels from the local adiabatic
expansion~\eqref{eq:scan-adiabatic-kernel}. The full state is pure
in either case. In A the pair can already be entangled with other
modes at \(\eta_i\). Adiabaticity of the free modes alone does not
fix these correlations.

For both preparations we impose the same conditions on every
retained mode at \(\eta_i\). With \(E_{\rm bg}=1/\tau\) and
\(E_A=c_Ak/a\), we require
\begin{align}
 c_A k|\eta_i| &> \xWKB,\qquad
 E_{\rm bg}(\eta_i)<E_A(k,\eta_i)<\Lambda_{\star,J}^{\rm all}(\eta_i),
 \qquad A=S,T .
 \label{eq:purity-contracting-initial-domain}
\end{align}
Section~\ref{sec:pivot-initial-window} defines the WKB threshold
\(\xWKB\) and the separate bound on the background variation rate.
The upper scale in Eq.~\eqref{eq:eft-complete-local-window} is an
estimate based on local operator coefficients. The inequalities above
allow a narrow separation of scales. We test the cubic expansion
separately in appendix~\ref{sec:adiabatic-cubic}.

\subsection{Boundary prescription}

For a general initial state and a general action representation, a cubic
wavefunctional coefficient at \(\eta_\star\) has the form
\begin{align}
\psi_{ABC}(1,2,3;\eta_\star)
={}&
K_A(k_1,\eta_i)
K_B(k_2,\eta_i)
K_C(k_3,\eta_i)
\psi_{ABC,i}(1,2,3)
\nonumber\\
&-
i\int_{\eta_i}^{\eta_\star}
d\eta\,
{\cal V}_{ABC}(1,2,3;\eta)
\nonumber\\
&-
i\left[
{\cal B}_{ABC}(1,2,3;\eta)
\right]_{\eta_i}^{\eta_\star}.
\label{eq:purity-contracting-kernel-general}
\end{align}
The first line is intrinsic non-Gaussianity of the initial state, the
second is generated by bulk evolution, and the last is produced when the
chosen cubic action contains an explicit endpoint functional or when a
time integration by parts is used to change its representation.

Before specifying the cubic vertices, we need to fix a
boundary convention. Two actions differing by a total time
derivative give the same bulk equations of motion. At finite
time, however, they assign different phases to the
wavefunctional. This distinction matters for the purity,
since a phase coupling the observed momentum pair to its
environment need not cancel in the partial trace.

In the present model this issue arises already in expanding
the ADM action, prior to any integrations by parts in the
cubic action for perturbations. As shown in
appendix~\ref{sec:purity-cubic}, the ADM action contains a
total time derivative of the product of the spatial volume
and a background-dependent coefficient. We subtract this term
and work with
\begin{align*}
 S_{\rm rep}
 &=S_J^{\rm ADM}-[F_\partial]_{t_i}^{t_\star},\\
 F_\partial(t)
 &=P_{\rm ADM}(t)\int d^3x\,\sqrt{\det g_{ij}}
 =a^3P_{\rm ADM}(t)\int d^3x\,e^{3\zeta},\\
 P_{\rm ADM}(t)
 &=A_3(t,1)-2H{\cal G}_T
 =\frac{{\cal G}_T}{\tau}(c_3-2y).
\end{align*}
Here \(a=a_J\), \(H=H_J\), and \(S_J^{\rm ADM}\) is the
action in Eq.~\eqref{eq:eft-Jordan-ADM}. The subtraction is
allowed because the induced metric is held fixed at the
endpoints. Equivalently, it amounts to choosing \(c_3=2y\)
while keeping \(\varkappa\) fixed, and hence leaves the
bulk dynamics unchanged.

The cubic part of the subtracted functional is
\begin{align*}
 F_\partial^{(3)}(t)
 &=\frac92 a^3P_{\rm ADM}(t)
   \int d^3x\,\zeta^3 .
\end{align*}
It contains no tensor perturbations since \(\det e^h=1\).
We define the canonical subsystem and both initial
preparations in the representation specified by
\(S_{\rm rep}\).

We substitute the linear lapse and shift into the
full scalar cubic action, Eq.~\eqref{eq:purity-contracting-raw-scalar-preconstraint}. In the mixed
sectors we use the unredefined actions of Ref.~\cite{Gao:2012ib} before
the nonlinear field redefinitions that remove terms proportional to the
linear equations of motion. We then make the canonical substitutions
without a time integration by parts. In this representative we include no further cubic endpoint
functional, so that
\begin{align}
{\cal B}_{SSS}
&=
{\cal B}_{SST}
=
{\cal B}_{STT}
=
{\cal B}_{TTT}
=
0,
\nonumber\\
\psi_{ABC}^{\mathrm{bdry}}
&=
-i\left[
{\cal B}_{ABC}
\right]_{\eta_i}^{\eta_\star}
=
0.
\label{eq:purity-contracting-zero-boundary-kernels}
\end{align}
This removes only the last line of
Eq.~\eqref{eq:purity-contracting-kernel-general}. The first line
still contributes for A. Integrating by parts in time or redefining
the fields requires keeping the induced boundary terms and
transforming the state. A comparison of the same
physical subsystem also requires transforming its operators.

To describe the same state using the original ADM action,
one must also transform the initial wavefunctional,
\begin{align*}
 \Psi_{{\rm ADM},i}
 &=e^{iF_\partial(t_i)}\Psi_{{\rm rep},i}.
\end{align*}
The initial phase cancels the lower endpoint in the
evolution kernel, leaving
\begin{align*}
 \Psi_{{\rm ADM},\star}
 &=e^{iF_\partial(t_\star)}\Psi_{{\rm rep},\star}.
\end{align*}
The cubic part of \(F_\partial\) shifts the scalar canonical
momentum by
\begin{align*}
 \frac{\delta F_\partial^{(3)}}{\delta\zeta(\mathbf x)}
 &=\frac{27}{2}a^3P_{\rm ADM}\zeta^2(\mathbf x),
\end{align*}
which mixes different Fourier modes. The role of such a shift
in defining a subsystem in inflation was discussed in
Ref.~\cite{Lu:2026boundary}.

It suffices to solve the lapse and shift constraints to first
order. In the cubic action the second-order corrections multiply
the linear constraints and hence drop out. The substitution itself
produces no boundary term. We give the resulting vertices and
kernels in appendix~\ref{sec:purity-cubic}.

\subsection{Reduced state and perturbative criterion}

We assign a pure state to the retained band and keep its comoving
modes fixed throughout the evolution. All traces below are taken
within this band.

At \(\eta_\star\) we choose as the subsystem the nonzero scalar momentum
pair
\begin{align}
{\mathcal A_S}(\mathbf p)
&=
\{
v_{S,\mathbf p},
v_{S,-\mathbf p}
\},
&
p
&=
|\mathbf p|>0.
\label{eq:purity-contracting-subsystem}
\end{align}
The environment consists of the remaining scalar modes
and both tensor helicities in the same band,
\begin{align}
{\mathcal E_S}(\mathbf p)
={}&
\{
v_{S,\mathbf k}:
\mathbf k\ \text{in the band},\ \mathbf k\neq\pm\mathbf p
\}
\nonumber\\
&\cup
\{
v_{T,\lambda,\mathbf k}:
\lambda=\pm2,
\ \text{all retained }\mathbf k
\}.
\label{eq:purity-contracting-environment}
\end{align}
The reduced density matrix and purity are
\begin{align}
\rho_S(\mathbf p;\eta_\star)
&=
\operatorname{Tr}_{{\mathcal E_S}(\mathbf p)}
|\Psi(\eta_\star)\rangle
\langle\Psi(\eta_\star)|,
\nonumber\\
\gamma_S(p;\eta_\star)
&=
\frac{
\operatorname{Tr}_{{\mathcal A_S}}\rho_S^2
}{
\left(
\operatorname{Tr}_{{\mathcal A_S}}\rho_S
\right)^2
}.
\label{eq:purity-contracting-definition}
\end{align}
The denominator makes the expression independent of the overall
normalization chosen for the wavefunctional. One may perform the
derivation in a finite periodic box and take the continuum limit only
after cancellation of the volume factors.

Let \(Q\) denote the real and imaginary parts of \(v_{S,\mathbf p}\)
and \({\cal E}\) the remaining coordinates. In the field basis,
\begin{align*}
 \rho_S(Q,Q')&=\int {\cal D}{\cal E}\,
 \Psi(Q,{\cal E})\Psi^*(Q',{\cal E}),\\
 \gamma_S&=\frac{\int dQ\,dQ'\,|\rho_S(Q,Q')|^2}
                 {\left[\int dQ\,\rho_S(Q,Q)\right]^2} .
\end{align*}
For the eigenvalues \(p_n\) of \(\rho_S/\operatorname{Tr}\rho_S\),
we have \(\gamma_S=\sum_n p_n^2\). Since the full state is pure,
\(\gamma_S=1\) precisely when the pair factorizes from its
environment. Free squeezing acts within each pair and leaves this
purity unchanged.
The cubic term \(W_3\) in Eq.~\eqref{eq:purity-contracting-W3}
can excite both the pair and its environment. If the resulting
small eigenvalues have total weight \(P_\perp\), the largest
eigenvalue is \(1-P_\perp\). Since \(P_\perp\) is quadratic in
the cubic kernels, the leading purity deficit is \(2P_\perp\).
Appendix~\ref{sec:purity-numerics} gives the short
derivation for a complex cubic kernel.

At the first nontrivial order generated by the cubic action,
\begin{align}
1-\gamma_S(p;\eta_\star)
={}&
\Delta_{SSS}(p;\eta_\star)
+
\Delta_{SST}(p;\eta_\star)
+
\Delta_{STT}(p;\eta_\star)
+
\text{higher orders},
\label{eq:purity-contracting-decomposition}
\end{align}
where, with \(\mathbf r=-\mathbf p-\mathbf k\),
\begin{align}
\Delta_{SSS}
&=
\frac14
\int_{{\cal D}_{SS}}
\frac{d^3k}{(2\pi)^3}
\frac{
\left|
\psi_{SSS}
(\mathbf p,\mathbf k,\mathbf r;\eta_\star)
\right|^2
}{
a_S(p)a_S(k)a_S(r)
},
\label{eq:purity-contracting-Delta-SSS}
\\
\Delta_{SST}
&=
\frac12
\sum_\lambda
\int_{{\cal D}_{ST}}
\frac{d^3k}{(2\pi)^3}
\frac{
\left|
\psi_{SST_\lambda}
(\mathbf p,\mathbf k,\mathbf r;\eta_\star)
\right|^2
}{
a_S(p)a_S(k)a_T(r)
},
\label{eq:purity-contracting-Delta-SST}
\\
\Delta_{STT}
&=
\frac14
\sum_{\lambda,\lambda'}
\int_{{\cal D}_{TT}}
\frac{d^3k}{(2\pi)^3}
\frac{
\left|
\psi_{ST_\lambda T_{\lambda'}}
(\mathbf p,\mathbf k,\mathbf r;\eta_\star)
\right|^2
}{
a_S(p)a_T(k)a_T(r)
}.
\label{eq:purity-contracting-Delta-STT}
\end{align}
The pure tensor kernel does not appear in
Eq.~\eqref{eq:purity-contracting-decomposition}, because it contains no
scalar subsystem leg. The three environmental sectors are orthogonal and
are therefore added after taking their separate absolute squares. Within
each sector, by contrast, every operator contributing to the same kernel
must be added before the absolute square is taken.

For numerical work, choose \(\mathbf p\) as the polar axis and define
\begin{align}
u
&=
\widehat{\mathbf p}\cdot\widehat{\mathbf k},
&
r
&=
\sqrt{p^2+k^2+2pku},
&
\xi
&=
\widehat{\mathbf k}\cdot\widehat{\mathbf r}
=
-\frac{k+pu}{r}.
\label{eq:purity-contracting-triangle}
\end{align}
For a scalar pair the helicity sums in the mixed channels are
\begin{align}
\sum_\lambda
\left|
e_{ij}^{\lambda}(\widehat{\mathbf r})
p_i k_j
\right|^2
&=
\frac{
p^4k^4(1-u^2)^2
}{
r^4
},
\nonumber\\
\sum_{\lambda,\lambda'}
\left|
e^{\lambda}(\widehat{\mathbf k}):
e^{\lambda'}(\widehat{\mathbf r})
\right|^2
&=
1+6\xi^2+\xi^4,
\nonumber\\
\frac{d^3k}{(2\pi)^3}
&=
\frac{
k^2\,dk\,du
}{
4\pi^2
}.
\label{eq:purity-contracting-helicity-sums}
\end{align}
These relations reduce the final trace to a two-dimensional integral over
\(k\) and \(u\), after the time integrals defining the kernels have been
performed for each momentum triangle.

We now retain the tensor pair
\({\mathcal A_{T_\lambda}}(\mathbf p)=
\{v_{T,\lambda,\mathbf p},v_{T,\lambda,-\mathbf p}\}\)
and trace over its complement, including the other helicity.
We take \(e^\lambda_{ij}(-\widehat{\mathbf p})=
e^{\lambda *}_{ij}(\widehat{\mathbf p})\), so the two amplitudes
are complex conjugates. At fixed \(\lambda\) we obtain
\begin{align*}
 1-\gamma_{T_\lambda}
 &=\Delta_{T_\lambda SS}+\Delta_{T_\lambda ST}
   +\Delta_{T_\lambda TT}+\cdots,\\
 \Delta_{T_\lambda BC}(p)
 &=b_{BC}\sum_{\rm env.\ hel.}
   \int_{{\cal D}_{BC}(p)}\frac{d^3k}{(2\pi)^3}
   \frac{|\psi_{T_\lambda BC}(\mathbf p,\mathbf k,\mathbf r;\eta_\star)|^2}
        {a_T(p)a_B(k)a_C(r)},\\
 b_{SS}&=b_{TT}=\tfrac14,\qquad b_{ST}=\tfrac12 .
\end{align*}
The sum runs over the environmental helicities only, with ordered
helicity pairs for \(TT\). For \(ST\) we assign \(\mathbf k\) to the
scalar. The \(T_\lambda SS\) term uses the same kernel as
Eq.~\eqref{eq:purity-contracting-Delta-SST}, now with the tensor
leg observed.

The system and every environmental leg must lie inside the range described
by the effective theory. At the final slice the high-frequency proper
energies are
\begin{align}
E_S(k,\eta_\star)
&=
\frac{c_sk}{a(\eta_\star)},
&
E_T(k,\eta_\star)
&=
\frac{k}{a(\eta_\star)}.
\label{eq:purity-contracting-species-energies}
\end{align}
A common physical interval
\(E_{\mathrm{IR}}\leq E\leq E_{\mathrm{UV}}\) therefore corresponds to
different comoving intervals for scalar and tensor modes. The domains
\({\cal D}_{SS}\), \({\cal D}_{ST}\), and \({\cal D}_{TT}\) are defined
by requiring the appropriate energy bound on every leg of the
corresponding kernel. For example,
\begin{align}
{\cal D}_{ST}(p)
=
\Big\{
\mathbf k:\ &
E_{\mathrm{IR}}
\leq
E_S(k,\eta_\star)
\leq
E_{\mathrm{UV}},
\nonumber\\
&
E_{\mathrm{IR}}
\leq
E_T(r,\eta_\star)
\leq
E_{\mathrm{UV}}
\Big\},
\label{eq:purity-contracting-domain-ST}
\end{align}
with analogous definitions for the other sectors. The observed mode must lie in the same interval. We also impose
the upper frequency bound throughout the evolution,
\begin{align}
 E_A(k,\eta)&<\Lambda_{\star,J}^{\rm all}(\eta),
 \qquad \eta_i\leq\eta\leq\eta_\star ,
 \label{eq:purity-contracting-history-validity}
\end{align}
for every retained leg. The band specifies which modes enter the
trace. The frequency test constrains the interval over which we
follow them.

A natural first evaluation is made at scalar freeze-out for the selected
system momentum. With
\begin{align}
B_f
&\equiv
2\mu-3\chi
>
0,
\end{align}
we choose
\begin{align}
\tau_{f,S}^{\,y}(p)
&=
\frac{dB_f}{c_sp},
&
\eta_\star
=
\eta_{f,S}(p)
&=
-\frac{B_f}{c_spy},
&
-c_sp\eta_\star
&=
\frac{B_f}{y}.
\label{eq:purity-contracting-freezeout-slice}
\end{align}
The exact Hankel profiles are used all the way to this slice; the WKB
approximation is required only in selecting the initial state and is not
substituted for the time-dependent kernels.

To compare the two pairs on the same slices we match their
frequencies. Since \(c_T=1\), Eq.~\eqref{eq:eft-scalar-tensor-freeze-times}
gives
\begin{align*}
 p_S&=p,\qquad p_T=c_s p_S,\qquad
 \tau_{f,T}(p_T)=\tau_{f,S}(p_S)\equiv\tau_f .
\end{align*}

The exact reduced density matrix must obey
\begin{align}
0
&\leq
\gamma_S(p;\eta_\star)
\leq
1.
\label{eq:purity-contracting-unitarity-range}
\end{align}
At the order displayed above, each \(\Delta\) is nonnegative, and the
formal positivity boundary is
\begin{align}
\Delta_{SSS}
+
\Delta_{SST}
+
\Delta_{STT}
&=
1.
\label{eq:purity-contracting-formal-boundary}
\end{align}
Our perturbative criterion for the scalar purity is
\begin{align}
\Delta_{SSS}
+
\Delta_{SST}
+
\Delta_{STT}
&\ll
1.
\label{eq:purity-contracting-perturbative-condition}
\end{align}
A large correction can arise, for instance, from integrating
over a wide range of momenta even when each mode is weakly
coupled. Conversely, a small correction for one pair tells us
little about the strength of interactions in other channels.

For the tensor pair we apply the same criterion to
\(\Delta_{T_\lambda SS}+\Delta_{T_\lambda ST}+\Delta_{T_\lambda TT}\).
For either pair the test should be applied throughout the evolution.
A small final correction alone places no bound on its size at
earlier times.

We have kept all terms quadratic in the cubic kernels. If an
independent quartic interaction contributes at the same order, one
must also calculate the quartic kernel.

\section{Adiabaticity and EFT bounds on the initial time}
\label{sec:comparison}

For which modes and over what time interval can we use the
above expressions? The partial-wave bound of
Ref.~\cite{AgeevaPetrovRubakov:2024} concerns scattering at
freeze-out. To follow the modes from preparation to freeze-out
we also need estimates of the interaction scales at earlier times.
We obtain these from the coefficients of the canonically normalized
operators in appendices~\ref{sec:eft_constraints}
and~\ref{sec:eft_mixed_tensor_constraints}.

For the scalar cubic operators retained in the appendix, the Jordan-frame
coefficient scales are
\begin{align}
\Lambda_{2,J}^4=
\frac{24g\,c_s^7}{(1-c_s^2)^2\tau^{2\mu+2}},\qquad
\Lambda_{3,J}^6=
\frac{216g\,c_s^{11}}{(\mu-1)^2\tau^{2\mu+4}}.
\label{eq:comparison-scales}
\end{align}
The second scale comes from the four-spatial-derivative cubic operator.
A parametrically wide frequency interval in the scalar sector would require
\begin{align}
\tau^{-1}\ll\omega_J\ll\Lambda_{\star,J},\qquad
\Lambda_{\star,J}=\min\{\Lambda_{2,J},\Lambda_{3,J}\}.
\label{eq:comparison-window}
\end{align}
This condition is stronger than requiring that a particular mode lie
below the coefficient scales at a particular time.  The scalar-sector
condition must also be checked against the mixed and tensor interactions.
Their derivation is given in appendix~\ref{sec:eft_mixed_tensor_constraints},
and the resulting scales are compared below.

We use the freeze-out convention
\(\omega_f=(2\mu-3\chi)/\tau_f\) and normalize the long-wavelength
spectrum at the comoving pivot, \(\mathcal P_\zeta(k_\star)=A_\zeta\).
Appendix~\ref{sec:eft_constraints} expresses
$\Lambda_{i,J}(\tau_f)\tau_f$ in terms of $A_\zeta$, $n_s$ and $\chi$.
At freeze-out the separation of the pivot frequency from an
interaction scale is given by
\begin{align}
 \frac{\Lambda_{i,J}(\tau_f)}{\omega_f}
 &=\frac{\Lambda_{i,J}(\tau_f)\tau_f}{B_f},
 \qquad B_f=2\mu-3\chi .
 \label{eq:eft-cutoff-over-freeze-frequency}
\end{align}
For small positive \(B_f\) this ratio can be large even when
\(\Lambda_{i,J}(\tau_f)\tau_f\) is of order unity. In particular,
if \(\Lambda_{3,J}(\tau_f)\tau_f=1\), there is no frequency
between the background rate and this scale. The enhancement of
the ratio as \(B_f\to0^+\) depends on the freeze-out prescription
in Eq.~\eqref{eq:eft-freeze-equality}.  Moreover, for $\mu>1$ both
$(\Lambda_{2,J}\tau)^4$ and $(\Lambda_{3,J}\tau)^6$ decrease as
$\tau^{-2(\mu-1)}$ toward the past.  The same exact power-law phase
therefore cannot support a weakly coupled local description at arbitrarily
early times.

Appendix~\ref{sec:eft_mixed_tensor_constraints} extends the same
constraint-inclusive normalization to the $SST$, $STT$ and $TTT$ sectors.
At fixed comoving momentum the scalar freezes out earlier than
the tensor Eq.~\eqref{eq:eft-scalar-tensor-freeze-times}.
At \(\tau_f=\tau_{f,S}(k_\star)\) we have
\begin{align}
 E_T(k_\star,\tau_f)&=\frac{B_f}{c_s\tau_f},&
 E_T(c_s k_\star,\tau_f)&=E_S(k_\star,\tau_f)=\frac{B_f}{\tau_f}.
 \label{eq:eft-SST-freezing-mode-check}
\end{align}
The second relation explains the choice \(p_T=c_s p_S\) in
section~\ref{sec:purity}. The two observed pairs then have the
same frequency throughout contraction and freeze out together.

Write \(\Lambda_{i,J}(\tau)\tau\propto\tau^{-\alpha_i}\).
Equations~\eqref{eq:eft-local-conditions}
and~\eqref{eq:eft-mixed-tensor-local-conditions} give
\begin{align}
 \alpha_3&=\frac{\delta}{3},&
 \alpha_2=\alpha_{SST,3}&=\frac{\delta}{2},&
 \alpha_{SST,2}=\alpha_{STT}=\alpha_T&=\delta .
 \label{eq:eft-scale-exponents}
\end{align}
Since \(E_A(k,\tau)=c_A k/a_J(\tau)\propto\tau^{-\chi}\) at fixed
comoving momentum,
\begin{align}
 \frac{E_A(k,\tau)}{\Lambda_{i,J}(\tau)}
 &=\frac{E_A(k,\tau_f)}{\Lambda_{i,J}(\tau_f)}
   \left(\frac{\tau}{\tau_f}\right)^{y+\alpha_i},
 \qquad A=S,T .
 \label{eq:eft-mode-history}
\end{align}
All exponents \(y+\alpha_i\) are positive. Each ratio is therefore
largest at preparation, when \(\tau=\tau_i\). Checking the upper
frequency bound there suffices for the entire evolution in the
power-law phase, Eq.~\eqref{eq:purity-contracting-history-validity}.

A parametrically wide local frequency interval common to all sectors
would require
\begin{align}
\frac1{\tau}
&\ll
\omega_J
\ll
\Lambda_{\star,J}^{\rm all},
&
\Lambda_{\star,J}^{\rm all}
&\equiv
\min
\left\{
\Lambda_{2,J},
\Lambda_{3,J},
\Lambda_{SST,2,J},
\Lambda_{SST,3,J},
\Lambda_{STT,J},
\Lambda_{T,J}
\right\},
\label{eq:eft-complete-local-window}
\end{align}
where all six scales are evaluated at the same time.
On the histories sampled in appendix~\ref{sec:prep-details},
\(\Lambda_{3,J}\) is the lowest scale at both endpoints. Since
each ratio \(\Lambda_{i,J}/\Lambda_{3,J}\) is a power of \(\tau\),
this ordering holds throughout each interval. The inequalities in
Eq.~\eqref{eq:purity-contracting-initial-domain} alone do not
establish the hierarchy in Eq.~\eqref{eq:eft-complete-local-window}.
The condition on \(E_{\rm strong}(\eta)\) in
Eq.~\eqref{eq:purity-numerics-history-check} is a separate test.
A partial-wave bound at freeze-out alone cannot establish it over
the full interval. A full unitarity analysis would also require
quartic interactions and coupled scattering channels.

These scales restrict the range of integration in the
purity calculation. The relative importance of the channels also
depends on the available momentum triangles and on the time
integrals in the kernels. We first find the allowed initial times
for a single scalar mode and then impose the same conditions on
the entire band in section~\ref{sec:purity-results}.

\begingroup
\subsection{Background scale, adiabaticity and the initial-time window}
\label{sec:pivot-initial-window}

We take the scalar pivot \(p=k_\star\) and write
\(\delta=\mu-1\), \(y=1-\chi\) and
\(B_f=2\mu-3\chi>0\). At the reference freeze-out time
\(\tau_f=\tau_{f,S}(k_\star)\), the physical pivot frequency
\(E_S=c_sk_\star/a_J\) equals the friction coefficient \(B_f/\tau_f\)
in the scalar mode equation, so \(E_S(\tau_f)\tau_f=B_f\), Eq.~\eqref{eq:eft-freeze-equality}. We write \(R=\tau/\tau_f\geq1\),
with larger \(R\) corresponding to an earlier time in contraction.

The dashed contour in the left panel of
figure~\ref{fig:preparation-window} encloses the
intersection of the background conditions of
section~\ref{sec:introduction}, the bounds on \(n_s\) and \(r\),
the bispectrum bounds of Ref.~\cite{AgeevaKotenkoPetrov:2025}
and the partial-wave condition of Ref.~\cite{AgeevaPetrovRubakov:2024},
\begin{align*}
 \frac{E_{\rm strong}(\tau_f)}{E_{\rm class}(\tau_f)}
 &\simeq {\cal C}_{\rm pw}\,y^{11/9}
 \left(\frac{r^{4/\nu}}{A_\zeta}\right)^{1/6}>1 .
\end{align*}
The caption of figure~\ref{fig:preparation-window} gives the inputs,
including the approximate prefactor \({\cal C}_{\rm pw}\).
We use the bispectrum bounds to define a reference region.
Testing them for G and A would require computing the bispectrum
for each preparation.
The scalar interaction scale and the WKB condition below give additional restrictions within this domain.

\paragraph{Background EFT bound.}
For the scalar operator with four spatial derivatives we define
\(\epsEFT(\tau)\equiv E_{\rm bg}/\Lambda_{3,J}(\tau)
=1/[\Lambda_{3,J}(\tau)\tau]\), where \(E_{\rm bg}=1/\tau\).
Equation~\eqref{eq:comparison-scales} gives
\((\Lambda_{3,J}\tau)^6=216g c_s^{11}/(\delta^2\tau^{2\delta})\).
Taking the inverse sixth root at \(\tau\) and at \(\tau_f\) gives
\(\epsEFT(\tau)/\epsEFT(\tau_f)=(R^{2\delta})^{1/6}=R^{\delta/3}\).
At freeze-out, Eq.~\eqref{eq:eft-g-over-freeze-time} fixes
\(g/\tau_f^{2\delta}\) with \(\mathcal P_\zeta(k_\star)=A_\zeta\) and
\(g_S=6/y^2\). Substitution yields
\begin{align}
 \epsEFT(\tau)
 =\left[
 \frac{36\Gamma^2(\nu)}{\pi^3 A_\zeta}
 \frac{c_s^8}{(\mu-1)^2}(1-\chi)^{5-n_s}
 \left(\frac{2\mu-3\chi}{2}\right)^{n_s-1}
 \right]^{-1/6}R^{(\mu-1)/3}.
 \label{eq:pivot-background-ratio}
\end{align}
For \(\delta>0\) the ratio increases towards the past. Its time dependence
is weak for the observed tilt. We impose \(\epsEFT(\tau)<\epsEFTmax\).
For the red tilt, the factor \(B_f^{(1-n_s)/6}\) drives the ratio to
zero as \(B_f\to0^+\). The resulting turn of the
EFT contour\ifextendedfigures\ in figure~\ref{fig:pivot-eft}\fi\
is due to the friction criterion for freeze-out
(appendix~\ref{sec:eft_constraints}, Eqs.~\eqref{eq:eft-freeze-equality}
and~\eqref{eq:eft-pump-crossing}).

\ifextendedfigures
Figure~\ref{fig:pivot-eft} shows how the bound on the
background variation rate restricts the reference region at
freeze-out.

\begin{figure}[!htbp]
\centering
\includegraphics[width=\linewidth,height=.55\textheight,keepaspectratio]{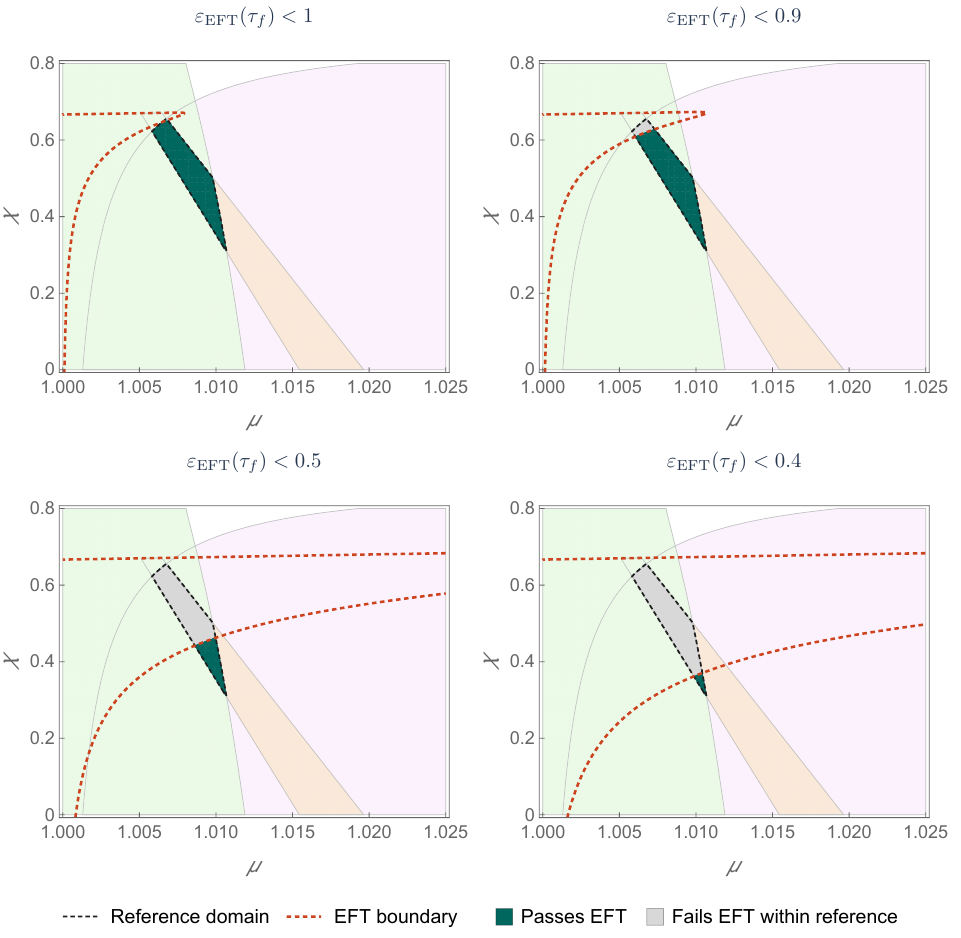}
\caption{Background EFT bound at scalar pivot freeze-out (\(R=1\)).
In reading order the red dashes mark
\(\epsEFT(\tau_f)=1,0.9,0.5,0.4\). Inside the black dashed contour,
dark green indicates \(\epsEFT(\tau_f)<\epsEFTmax\) and grey its complement.}
\label{fig:pivot-eft}
\end{figure}
\fi

\paragraph{Adiabaticity at a fixed time.}
The canonical pivot mode in Eq.~\eqref{eq:purity-contracting-mode-equation}
has \(\Omega^2=c_s^2k_\star^2-C_\nu/\eta^2\), with
\(C_\nu=\nu^2-1/4\). Equation~\eqref{eq:purity-contracting-freezeout-slice}
fixes its Hankel argument \(x=c_s k_\star|\eta|=(B_f/y)R^y\).
On the oscillatory branch \(\eta^2\Omega^2=x^2-C_\nu>0\).
Differentiating \(\Omega^2\) with respect to \(\eta\) gives
\begin{align*}
 \Omega\Omega'=\frac{C_\nu}{\eta^3},\qquad
 \Omega\Omega''=-\frac{3C_\nu}{\eta^4}-(\Omega')^2 .
\end{align*}
Expressing these derivatives in terms of \(x\) gives the finite-time criterion
\begin{align}
 x^2>C_\nu,\qquad
 \max\!\left(\frac{|\Omega'|}{\Omega^2},\frac{|\Omega''|}{\Omega^3}\right)
 =\max\!\left(
 \frac{C_\nu}{(x^2-C_\nu)^{3/2}},
 \frac{C_\nu(3x^2-2C_\nu)}{(x^2-C_\nu)^3}
 \right)<\epsWKB .
 \label{eq:pivot-adiabaticity}
\end{align}
For the leading Wentzel--Kramers--Brillouin (WKB) mode
\(v_{\rm WKB}\propto\Omega^{-1/2}\exp[-i\int^\eta\Omega\,d\eta']\),
one has \(v_{\rm WKB}'/v_{\rm WKB}=-i\Omega-\Omega'/(2\Omega)\).
Using \(v''/v=(v'/v)'+(v'/v)^2\) in \(v''+\Omega^2v=0\) gives a residual of
\(\tfrac34(\Omega'/\Omega^2)^2-\tfrac12\Omega''/\Omega^3\) relative to
\(\Omega^2v_{\rm WKB}\). Equation~\eqref{eq:pivot-adiabaticity} bounds each derivative
ratio separately. The relative residual therefore satisfies
\begin{align*}
 \left|\frac{v_{\rm WKB}''+\Omega^2v_{\rm WKB}}
                  {\Omega^2v_{\rm WKB}}\right|
 &<\frac{\epsWKB}{2}+\frac{3\varepsilon_{\mathrm{WKB}}^2}{4}.
\end{align*}
The tolerance \(\epsWKB\) controls this local test of the free
modes. The error in an evolved mode also depends on the initial
data and the subsequent evolution. We impose the WKB test only
at preparation and use the exact Hankel profiles of
Eq.~\eqref{eq:purity-contracting-Hankel-mode} up to freeze-out.
The adiabatic expansion of the initial cubic kernels in A
requires a separate check [appendix~\ref{sec:adiabatic-cubic}].

At fixed \((\mu,\chi)\) both derivative ratios decrease towards
the past on the oscillatory branch. An earlier initial slice thus
enlarges the region selected by WKB alone. At the same time every
ratio in Eq.~\eqref{eq:eft-mode-history} increases.

\ifextendedfigures
Figure~\ref{fig:pivot-wkb} compares the free scalar
pivot on two fixed initial slices before the EFT bounds are imposed.

\begin{figure}[!htbp]
\centering
\includegraphics[width=\linewidth,height=.43\textheight,keepaspectratio]{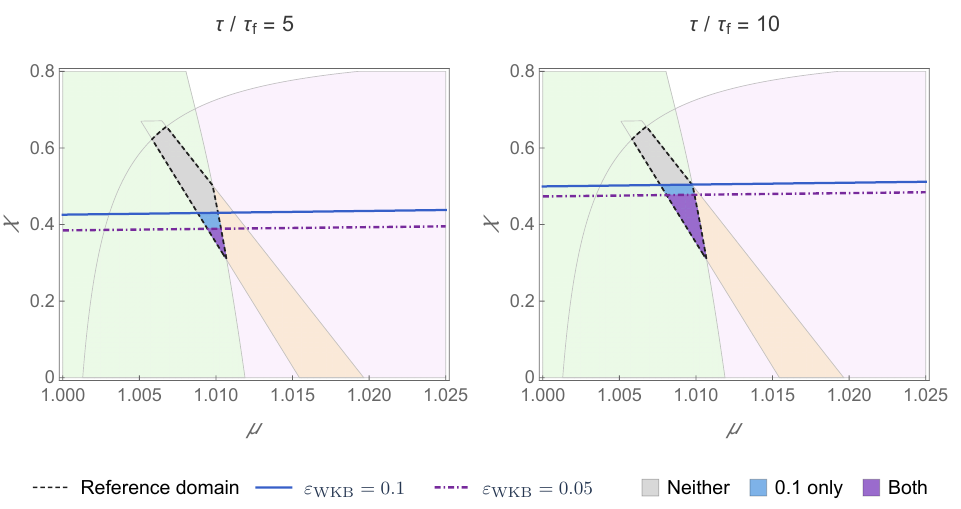}
\caption{WKB test for the scalar pivot at \(R=5\) (left) and \(R=10\)
(right). The solid blue and dot-dashed purple curves give the
\(\epsWKB=0.1\) and \(0.05\) boundaries, respectively. Inside the
reference contour, blue satisfies only the looser tolerance, violet
satisfies both and grey fails both. The shading tests WKB alone.}
\label{fig:pivot-wkb}
\end{figure}
\fi

\paragraph{A common initial time for WKB and EFT.}
At each \((\mu,\chi)\) we test the scalar pivot on a single initial slice
\(R=\tau_i/\tau_f\geq1\), at or before freeze-out. The pivot frequency
\(E_S=c_s k_\star/a_J\) scales as \(\tau^{-\chi}\), while
\(E_{\rm bg}=1/\tau\). The freeze-out condition \(E_S(\tau_f)\tau_f=B_f\)
therefore gives \(E_S(\tau_i)/E_{\rm bg}(\tau_i)
=E_S(\tau_f)\tau_f R^{1-\chi}=B_fR^y=yx\).
On this slice we require
\begin{align}
 x>\xWKB,\qquad \epsEFT(\tau_i)<\epsEFTmax,\qquad
 1<B_f R^y<\frac{1}{\epsEFT(\tau_i)} .
 \label{eq:pivot-common-window}
\end{align}
On the oscillatory branch both WKB ratios in Eq.~\eqref{eq:pivot-adiabaticity}
decrease with \(x\). At \(x=\xWKB\) their maximum equals \(\epsWKB\),
so \(x>\xWKB\) puts both ratios below the chosen tolerance.
The second condition bounds the background variation rate,
\(E_{\rm bg}<\epsEFTmax\Lambda_{3,J}\).
The last condition follows by dividing
\(E_{\rm bg}<E_S<\Lambda_{3,J}\) by \(E_{\rm bg}\).
It already implies \(E_{\rm bg}<\Lambda_{3,J}\). A tighter
bound on the background can further restrict the choice of
initial time.

Since \(yx=B_fR^y\), WKB requires \(B_fR^y>y\xWKB\) and
\(E_S>E_{\rm bg}\) requires \(B_fR^y>1\). Together they give
\(R^y>\max(1,y\xWKB)/B_f\), in addition to \(R\geq1\).
For the upper bounds, Eq.~\eqref{eq:pivot-background-ratio} gives
\(\epsEFT(\tau_i)=\epsEFT(\tau_f)R^{\delta/3}\), and
\(E_S/\Lambda_{3,J}=(E_S/E_{\rm bg})\,\epsEFT(\tau_i)\).
The background and mode bounds thus give, respectively,
\begin{align*}
 R^{\delta/3}<\frac{\epsEFTmax}{\epsEFT(\tau_f)},\qquad
 R^{y+\delta/3}<\frac{1}{B_f\,\epsEFT(\tau_f)} .
\end{align*}
Since \(y=1-\chi>0\) and \(\delta=\mu-1>0\), taking roots preserves
the inequalities. Their intersection selects the largest lower bound
and the smallest upper bound,
\begin{align}
 \begin{aligned}
 R_{\min}&=\max\!\left\{1,\left[\frac{\max(1,y\xWKB)}{B_f}\right]^{1/y}\right\},\\
 R_{\max}&=\min\!\left\{
   \left[\frac{\epsEFTmax}{\epsEFT(\tau_f)}\right]^{3/\delta},
   \left[\frac{1}{B_f\epsEFT(\tau_f)}\right]^{1/(y+\delta/3)}
 \right\}.
 \end{aligned}
 \label{eq:pivot-window-endpoints}
\end{align}
A common interval exists when \(R_{\min}<R_{\max}\), with \(R_{\max}\)
its earlier endpoint and \(R_{\min}\) its later one.
Eliminating \(R\)
from the frequency ratio gives
\begin{align*}
 \frac{E_S}{\Lambda_{3,J}}=
 \left[\frac{9\pi^3 A_\zeta}{64\Gamma^2(\nu)(\delta/y)^2}\right]^{1/6}
 y^{-2/3}x\left(\frac{x}{2}\right)^{\delta/(3y)} .
\end{align*}
At fixed background this ratio increases with \(x\) as both WKB
ratios decrease. When the upper frequency bound sets \(R_{\max}\),
Eq.~\eqref{eq:pivot-window-endpoints} gives
\begin{align*}
 \frac{E_S(k_\star,\tau_i)}{\Lambda_{3,J}(\tau_i)}
 &=\left(\frac{R}{R_{\max}}\right)^{y+\delta/3}.
\end{align*}
In this case, as \(R_{\min}/R_{\max}\) approaches unity,
the pivot approaches the interaction scale throughout the
allowed range of preparation times.
Tightening the background bound leaves the window unchanged as
long as the frequency bound sets the earlier endpoint\ifextendedfigures\ (figure~\ref{fig:pivot-joint})\fi.

\ifextendedfigures
\begin{figure}[H]
\centering
\includegraphics[width=\linewidth,height=.55\textheight,keepaspectratio]{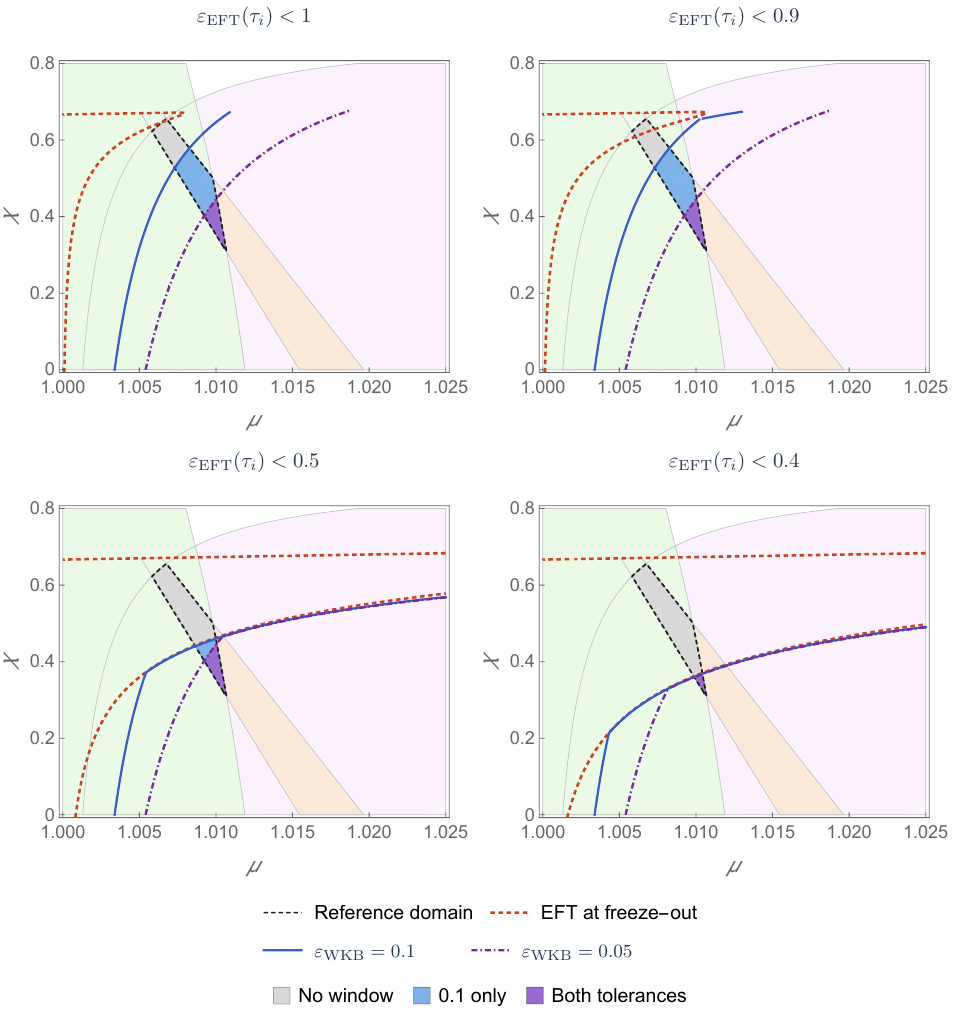}
\caption{For each \((\mu,\chi)\) we test whether
some \(R\) satisfies Eq.~\eqref{eq:pivot-common-window} for the scalar
pivot. The values of \(\epsEFTmax\) are \(1,0.9,0.5,0.4\)
in reading order. The red dashes reproduce figure~\ref{fig:pivot-eft}. Solid blue and
dot-dashed violet give the boundaries for \(\epsWKB=0.1,0.05\),
respectively. Violet admits both tolerances, blue only \(0.1\)
and grey neither.}
\label{fig:pivot-joint}
\end{figure}
\fi

The two edges of a frequency band restrict the preparation
time in opposite ways. The lowest frequency must be high enough
for the WKB approximation, while the highest must still be below
the interaction scale (figure~\ref{fig:preparation-window}).

\begin{figure}[!htbp]
\centering
\includegraphics[width=\linewidth,height=.43\textheight,keepaspectratio]{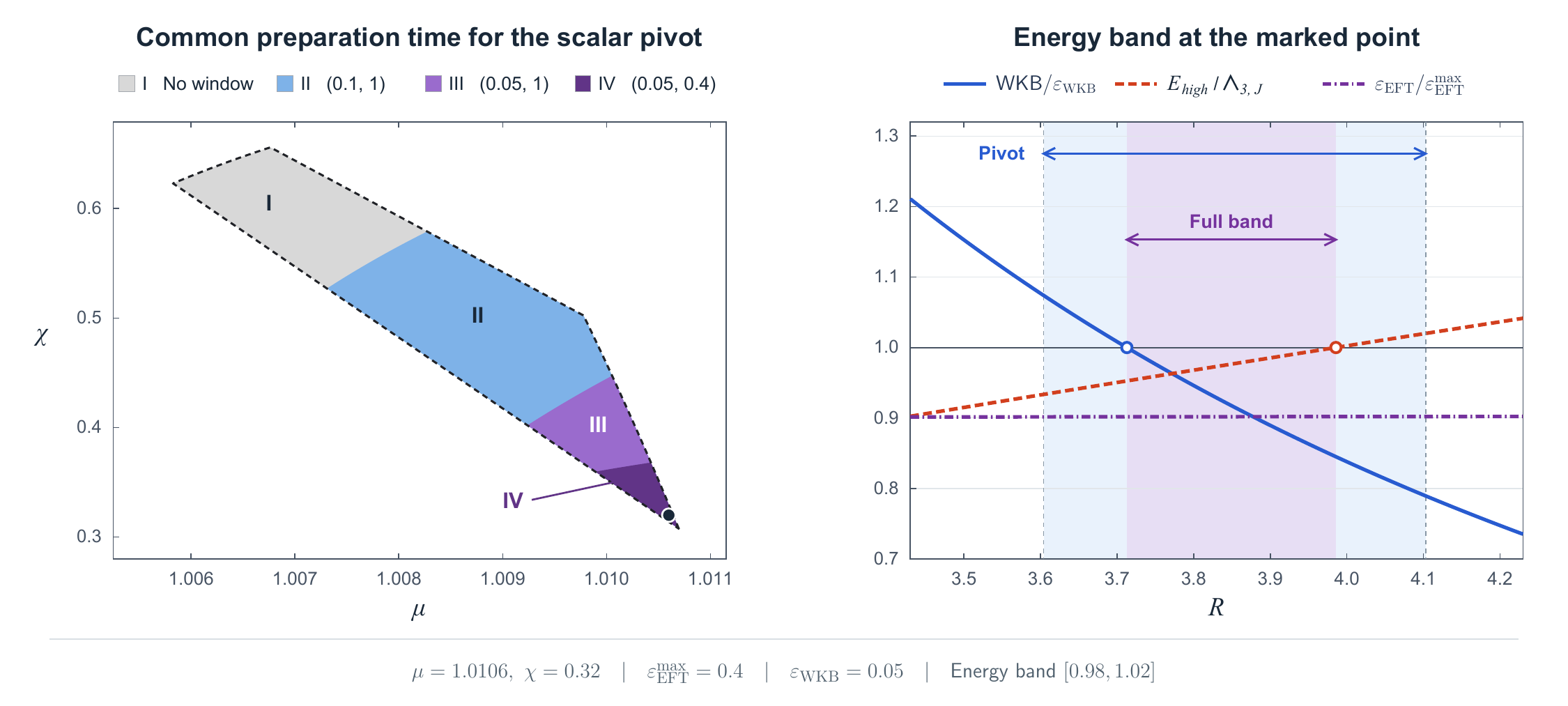}
\caption{Existence of a common preparation time.
Left, the reference contour uses \(A_\zeta=2.0\times10^{-9}\),
\(0.9607<n_s<0.9691\), \(r<0.032\), \({\cal C}_{\rm pw}=0.7\),
\(-73<f_{\rm NL}^{\rm equil}<21\) and
\(-24.5<f_{\rm NL}^{\rm enfold}<36.5\).
Regions II--IV show the tightest of the indicated
\((\epsWKB,\epsEFTmax)\) choices for which the pivot
admits a window. None works in I.
Right, at \((\mu,\chi)=(1.0106,0.32)\), with \((0.05,0.4)\) and
\(w=0.02\), the arrows compare the pivot and the full band.
The solid curve gives the maximum in Eq.~\eqref{eq:pivot-adiabaticity}
at the lower edge divided by \(\epsWKB\). The dashed curve uses
the highest retained frequency \(E_{\rm high}\).
All three ratios must lie below unity. The lowest frequency
exceeds \(E_{\rm bg}\) throughout the displayed interval.}
\label{fig:preparation-window}
\end{figure}
\endgroup

\begingroup

\section{Evolution of scalar and tensor purity}
\label{sec:purity-results}

In the previous section we derived the conditions for the
existence of an initial time at which the scalar pivot mode
satisfies both the adiabaticity and EFT requirements.
We now extend these conditions to all modes entering the
purity calculation and evaluate the scalar and tensor purities
at freeze-out. We investigate their dependence on the initial
state, the preparation time and the width of the traced
frequency band, and assess the validity of the perturbative
expansion throughout the evolution.

\subsection{Initial state and preparation time}
\label{sec:prep-results}

We evaluate the purity of a scalar pair and of a tensor pair of
fixed helicity \(\lambda\) on their common freeze-out slice.
We keep \(p=p_S=k_\star\) and take \(p_T=c_s p\).
The normalization \(\mathcal P_\zeta(k_\star)=A_\zeta\) is the
same in both calculations. For each pair we keep the quadratic
kernel, the evolution and the traced modes fixed when comparing
G and A. The initial cubic kernels vanish in G. In A we determine
them locally through order \(N\) in derivatives of the vertex
with its rapid phase removed. This finite-time prescription is a choice, since the
contracting solution alone does not select a unique interacting vacuum.

We choose a narrow energy band around the pivot to allow a common
initial time for all its modes. In the notation of
Eq.~\eqref{eq:purity-numerics-energy-window} we write
\begin{align}
 \ell_{\rm IR}&=1-w,\qquad \ell_{\rm UV}=1+w,\qquad
 \ell_{\rm IR}\leq\frac{c_A k}{c_s p}\leq\ell_{\rm UV},
 \qquad A=S,T .
 \label{eq:scan-band}
\end{align}
Here \(w\) is the relative half-width of the energy band.
The tensor momentum interval is \(c_s\) times the scalar one.
Both traces use the same comoving band.
We omit modes outside it.
At \(R=\tau_i/\tau_f\) the least energetic mode sets the WKB bound
and the most energetic mode tests the upper cutoff. Thus
Eq.~\eqref{eq:pivot-common-window} becomes
\begin{align}
 \ell_{\rm IR}B_fR^y&>\max(1,y\xWKB),\qquad
 \epsEFT(\tau_i)<\epsEFTmax,\qquad
 \ell_{\rm UV}B_f R^y\,\epsEFT(\tau_i)<1 .
 \label{eq:scan-all-legs}
\end{align}
For example, take \((\mu,\chi)=(1.0106,0.32)\), \(w=0.02\),
\(\epsWKB=0.05\) and \(\epsEFTmax=0.4\).
At \(R=3.8\) we find \(\epsEFT(\tau_i)=0.361\), whereas
\(E_{\rm high}(\tau_i)/\Lambda_{3,J}(\tau_i)=0.968\).
These are our reference parameters. We use \(N=4\) unless stated otherwise.

\subsection{Evaluation of the purity}

For each momentum triangle we evaluate the vertices with the exact
Hankel profiles of Eq.~\eqref{eq:purity-numerics-profiles}. For either observed
pair the integration variable is \(x=-c_s p\eta=-p_T\eta\).
Denoting the
three profiles at \(\eta_i\) by \(K_1,K_2,K_3\), our boundary convention
gives
\begin{align}
 \psi_f &= \psi^{\rm in}+\psi^{\rm bulk},&
 \psi^{\rm in}&=K_1K_2K_3\psi_i,&
 \psi^{\rm bulk}&=-\frac{i}{c_sp}
       \int_{x_\star}^{x_i} {\rm d}x\,{\cal V}(x).
 \label{eq:scan-amplitudes}
\end{align}
For A we remove the rapid phase of the three profiles
before expanding the vertex locally. We write
\(F(z)=e^{i\Omega_x z}{\cal V}(x_i+z)\), where
\(\Omega_x=\sum_{j=1}^3 c_{A_j}k_j/(c_sp)\)
is their total frequency in \(x\).
The initial contribution transported to the final slice is
{
\begin{align}
 \psi^{\rm in}_{\rm A}
 &\simeq -\frac{1}{c_s p\,\Omega_x}
 \sum_{n=0}^{N}\left(\frac{-i}{\Omega_x}\right)^n F^{(n)}(0).
 \label{eq:scan-adiabatic-kernel}
\end{align}
}
Appendix~\ref{sec:prep-details} derives this expression and tests the
effect of the next term. For G, \(\psi^{\rm in}_{\rm G}=0\).

We sum all contributions to a given kernel before forming its
modulus squared. Let \(\Delta_{X,f}\) denote the leading contribution
to \(1-\gamma_X(p_X;\eta_\star)\), with \(X=S,T_\lambda\).
Suppressing the final time on the individual channels, we have
\begin{align}
 |\psi_f|^2
 &=|\psi^{\rm bulk}|^2+|\psi^{\rm in}|^2
   +2\,{\rm Re}\!\left[\psi^{\rm in}(\psi^{\rm bulk})^*\right],
   \nonumber\\
 \Delta_{S,f}&=\Delta_{SSS}+\Delta_{SST}+\Delta_{STT},
   \nonumber\\
 \Delta_{T_\lambda,f}
 &=\Delta_{T_\lambda SS}+\Delta_{T_\lambda ST}+\Delta_{T_\lambda TT}.
 \label{eq:scan-purity}
\end{align}
The first index labels the observed pair. For a tensor pair we
sum only over environmental helicities. Equations~\eqref{eq:tensor-trace-D}
and~\eqref{eq:tensor-weights-D} give the corresponding integrals.

Momentum conservation closes two channels in the band used here.
Two tensor momenta can add up to at most \(2c_s p\ell_{\rm UV}\).
For an observed tensor and an environmental tensor the corresponding
maximum is \(c_s p(1+\ell_{\rm UV})\), while the scalar momentum
is at least \(p\ell_{\rm IR}\). Thus
\begin{align*}
 2c_s\ell_{\rm UV}<1
 &\quad\Longrightarrow\quad \Delta_{STT}=0,\\
 c_s(1+\ell_{\rm UV})<\ell_{\rm IR}
 &\quad\Longrightarrow\quad \Delta_{T_\lambda ST}=0 .
\end{align*}
Both inequalities hold for G and A on the sampled backgrounds.
Thus the \(STT\) vertex drops out of both traces
by momentum conservation alone.

To isolate the role of the initial correlations we multiply the
initial cubic kernels of A by a real constant \(b\), keeping the
quadratic state fixed. For either pair, Eqs.~\eqref{eq:scan-purity}
and~\eqref{eq:transport-widths} give
\begin{align*}
 \Delta_f(b)&=\Delta_{f,{\rm G}}+b\,\Delta_{\rm int}
                 +b^2\Delta_{i,{\rm A}} .
\end{align*}
Here \(\Delta_{\rm int}\) is the integrated cross term for A.
The choices \(b=0\) and \(b=1\) recover G and A, respectively.
For \(\Delta_{i,{\rm A}}>0\) the minimum is nonnegative by Cauchy--Schwarz,
\begin{align*}
 b_{\min}&=-\frac{\Delta_{\rm int}}{2\Delta_{i,{\rm A}}},&
 \Delta_f(b_{\min})&=\Delta_{f,{\rm G}}-
 \frac{\Delta_{\rm int}^2}{4\Delta_{i,{\rm A}}}\geq0 .
\end{align*}
At the reference point the minima occur at
\(b_{\min}=0.962\) for the scalar pair and \(0.807\) for the
tensor pair. Reducing the initial cubic kernels by \(3.8\%\)
lowers the scalar deficit from \(4.93\times10^{-4}\) to
\(4.87\times10^{-5}\) at this order.
\begin{figure}[!htbp]
\centering
\includegraphics[width=.57\linewidth,height=.36\textheight,keepaspectratio]{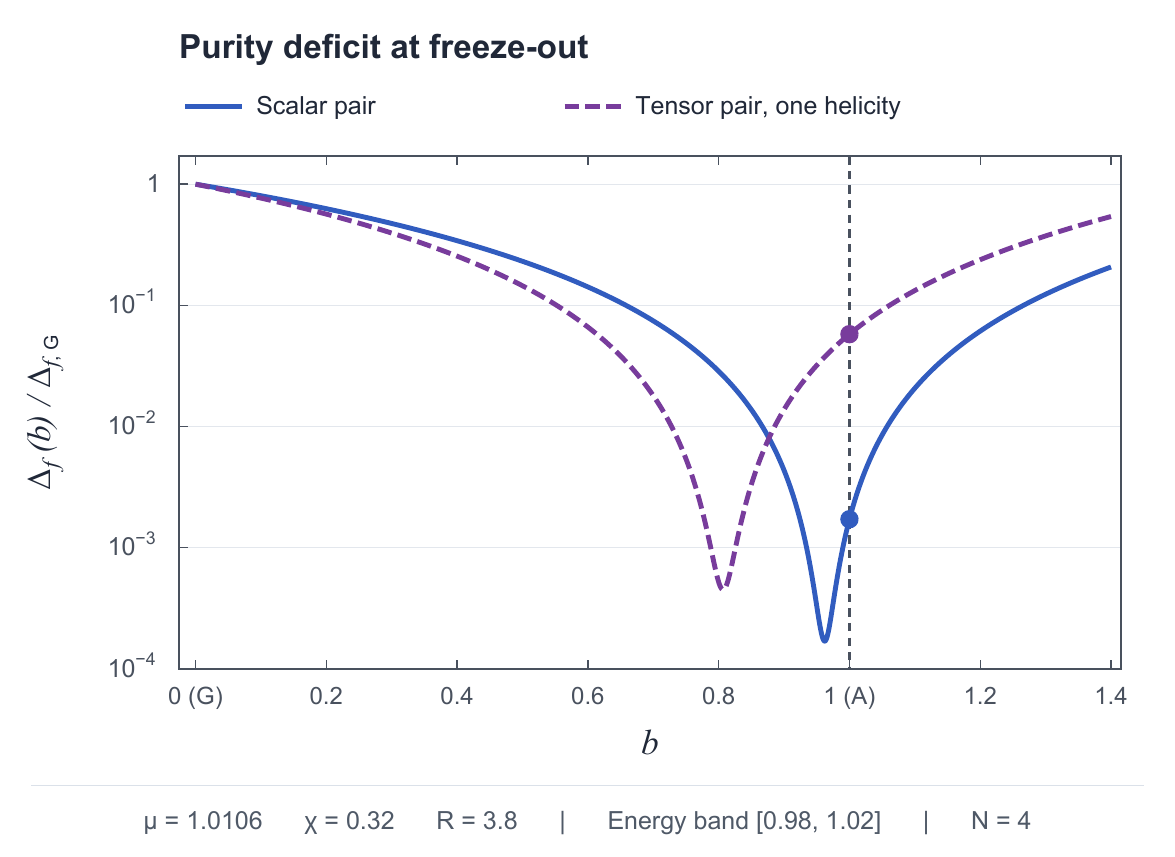}
\caption{Final deficits in units of their Gaussian values (\(b=0\)).
Dots mark A (\(b=1\)). The reference calculation uses
\((\mu,\chi)=(1.0106,0.32)\), \(R=3.8\), \(w=0.02\), \(N=4\)
and the inputs of figure~\ref{fig:preparation-window}.}
\label{fig:purity-interference}
\end{figure}

At the reference point \(SSS\) dominates the scalar
deficit and \(T_\lambda SS\) dominates the tensor deficit in both
preparations. The much smaller \(T_\lambda TT\) contribution is
larger in A than in G, even though the total tensor deficit is
smaller in A.

The same \(SST\) vertex contributes very little to the scalar
deficit. To see the role of phase space, keep the state, both
time slices and the band fixed while varying the observed pair.
For each species \(X\), let \({\cal B}_X\) be the shell in
Eq.~\eqref{eq:scan-band}. We average the individual pair deficits,
taking the tensor volume per helicity,
\begin{align*}
 V_X&=\int_{{\cal B}_X}\frac{d^3k}{(2\pi)^3},&
 \overline{\Delta}_{XYZ}
 &=\frac{1}{V_X}\int_{{\cal B}_X}\frac{d^3k}{(2\pi)^3}
     \Delta_{XYZ}(k).
\end{align*}

Integrating over the observed momentum restores the same integral
over all three legs in the two traces. Either scalar leg can be
observed, giving \(b_{ST}/b_{SS}=2\). Parity makes the two tensor
helicities equivalent. Since \(V_T=c_s^3 V_S\), we obtain
\begin{align*}
 V_S\overline{\Delta}_{SST}
 &=2V_T\sum_{\lambda'=\pm2}\overline{\Delta}_{T_{\lambda'}SS}
   =4V_T\overline{\Delta}_{T_\lambda SS},\\
 \overline{\Delta}_{T_\lambda SS}
 &=\frac{\overline{\Delta}_{SST}}{4c_s^3}.
\end{align*}
This identity holds at finite width for either preparation.
For example, at \((\mu,\chi)=(1.0106,0.32)\) we have
\(c_s\simeq0.0693\), so that \(1/(4c_s^3)\simeq751\).
If the central triangle is nondegenerate and the kernel is smooth
and nonzero there, the ratio
\(\Delta_{T_\lambda SS}(p_T)/\Delta_{SST}(p_S)\) tends to the same
factor as \(w\to0\). At finite width the central values can differ
from the band averages.

\subsection{Dependence on the initial state and preparation time}

At \(R=3.6\) only a small part of the reference region satisfies
the WKB condition (figure~\ref{fig:purity-maps}). At \(R=4.6\)
the highest frequency in this same region already exceeds
\(\Lambda_{3,J}\). On each of the three sets of allowed backgrounds
we find the same ordering of the channels as at the reference point.
For both pairs the final deficit is smaller in A than in G.

\begin{figure}[!htbp]
\centering
\includegraphics[page=1,width=\linewidth,height=.645\textheight,keepaspectratio]{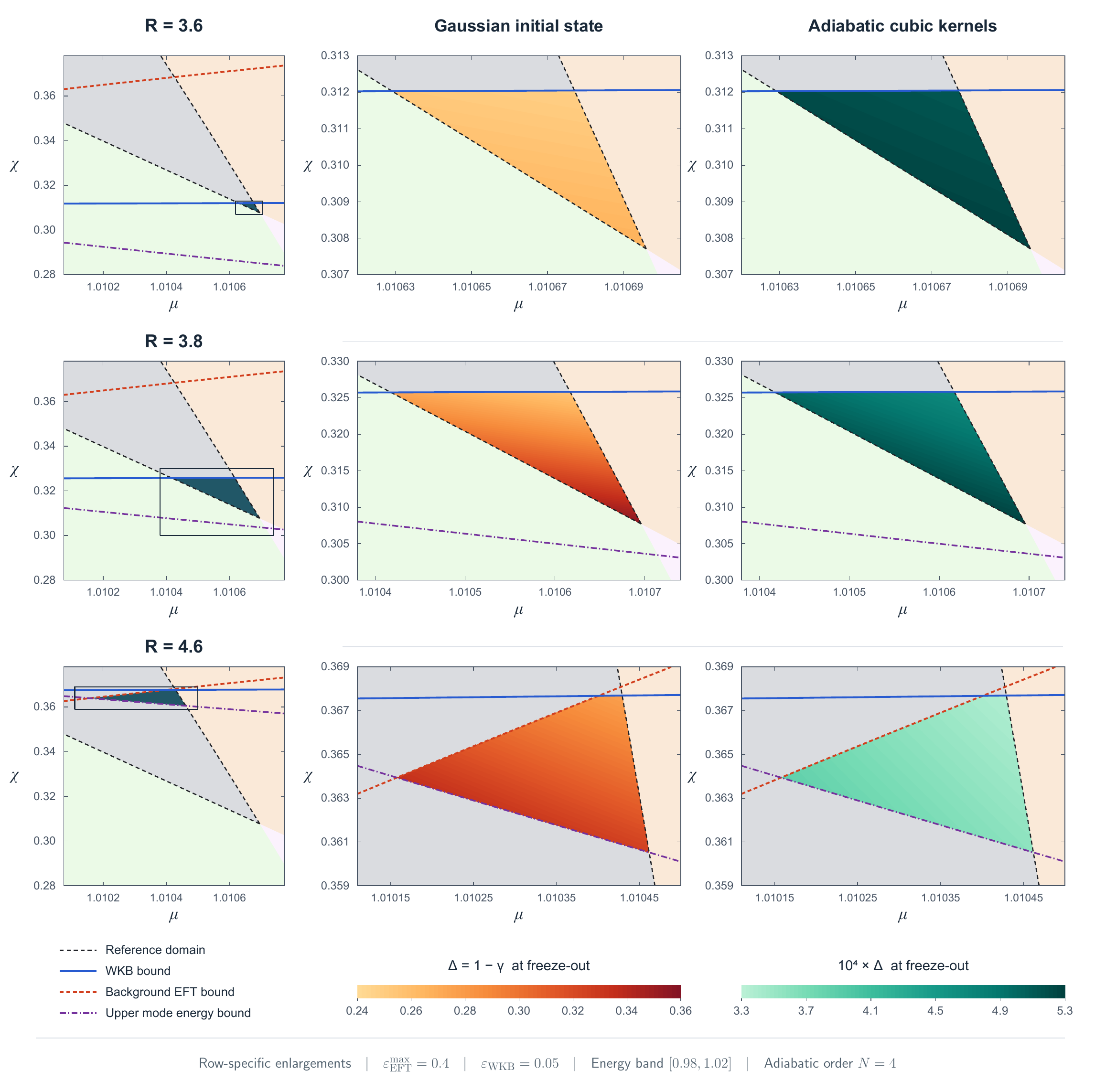}
\caption{Scalar deficit at freeze-out for \(R=3.6,3.8,4.6\)
from top to bottom. The frames locate the enlargements for G
(centre) and A (right). The scales give \(\Delta_{S,f,\mathrm G}\)
and \(10^4\Delta_{S,f,\mathrm A}\), respectively. Each scale is common to all rows. The curves show
the reference contour and the bounds in Eq.~\eqref{eq:scan-all-legs}.}
\label{fig:purity-maps}
\end{figure}

\ifextendedfigures
\begin{figure}[p]
\centering
\includegraphics[width=\linewidth,height=.90\textheight,keepaspectratio]{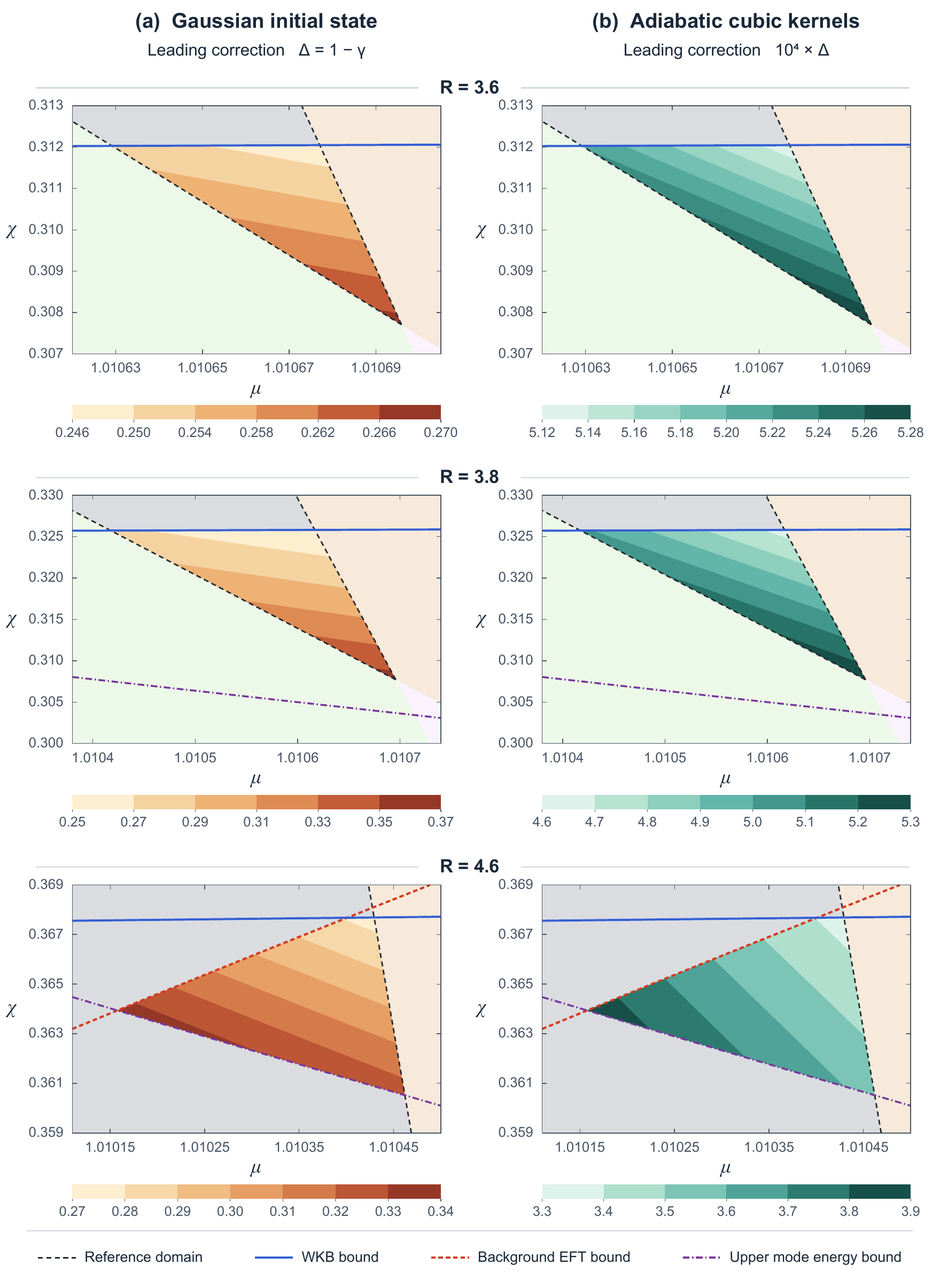}
\par\vspace{\abovecaptionskip}
\begin{minipage}{\linewidth}\small
\textbf{Figure~\ref{fig:purity-maps} (continued).}\enspace
Each panel has its own colour scale for
\(\Delta_{S,f,\mathrm G}\) (left) or \(10^4\Delta_{S,f,\mathrm A}\)
(right). The preceding page uses a common scale within each column.
\end{minipage}
\end{figure}
\fi

The first and last rows of figure~\ref{fig:purity-maps} thus
correspond to disjoint sets of backgrounds. To study the dependence
on \(R\) alone (figure~\ref{fig:purity-time}), we choose the point
\((\mu,\chi)=(1.0106,0.32)\) in the middle row. For each \(R\) we impose the initial
prescription afresh at \(\tau_i=R\tau_f\) and evaluate the purity
of the same pair at the same \(\tau_f\). On this background,
for the reference band, Eq.~\eqref{eq:band-window} reduces to
\begin{align}
 R_{\min}=\left(\frac{y \xWKB}{\ell_{\rm IR} B_f}\right)^{1/y}
 &<R<
 \left[\frac{1}{\ell_{\rm UV} B_f\,\epsEFT(\tau_f)}
 \right]^{1/(y+\delta/3)}=R_{\max}.
 \label{eq:scan-fixed-range}
\end{align}
Including the full band narrows \(3.604<R<4.103\) to
\(3.713<R<3.986\) (figure~\ref{fig:preparation-window}).
The lowest frequency saturates the WKB bound at \(R_{\min}\).
Across this window \(E_{\rm high}(\tau_i)/\Lambda_{3,J}(\tau_i)
=(R/R_{\max})^{y+\delta/3}\) rises from about \(0.953\) to unity.

\begin{figure}[!htbp]
\centering
\includegraphics[width=\linewidth]{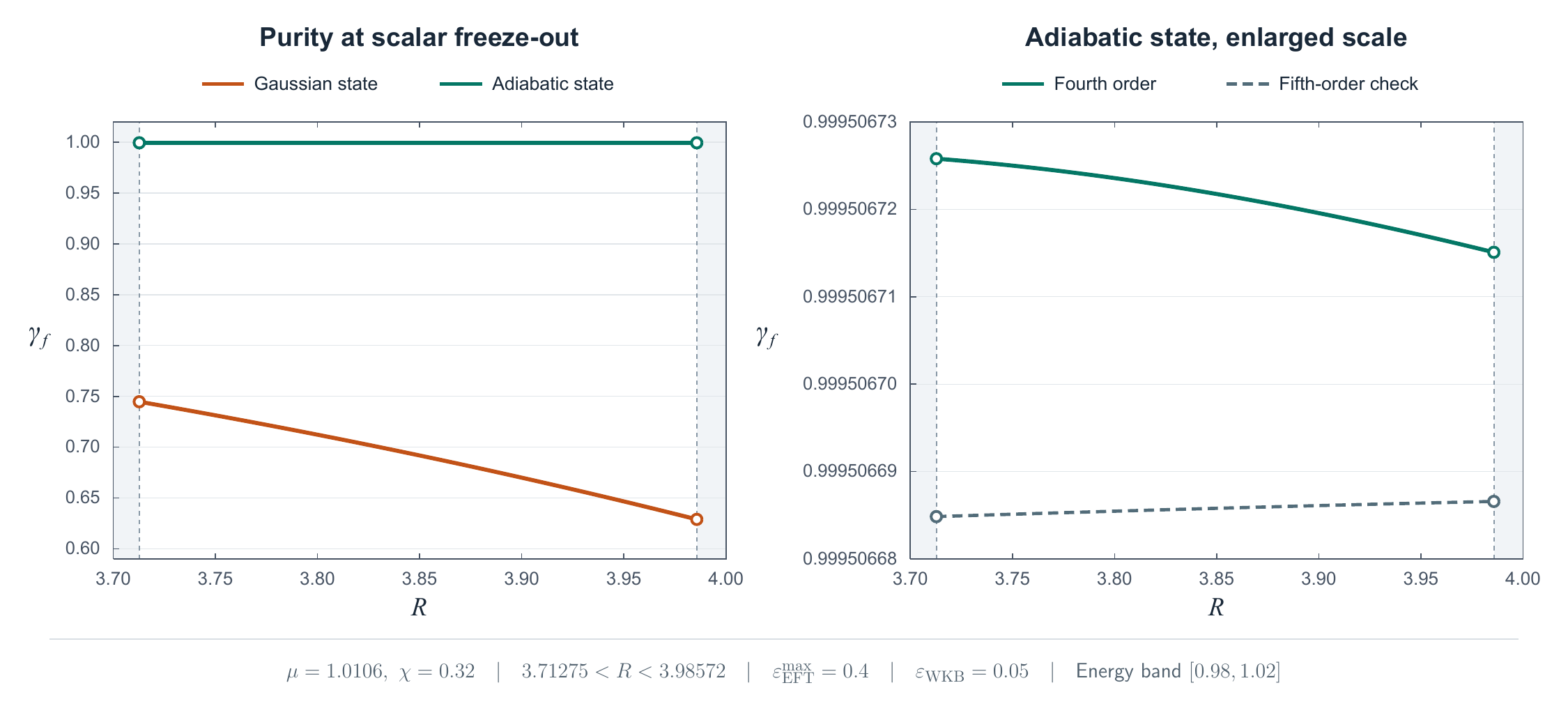}\par
\smallskip
\includegraphics[width=\linewidth]{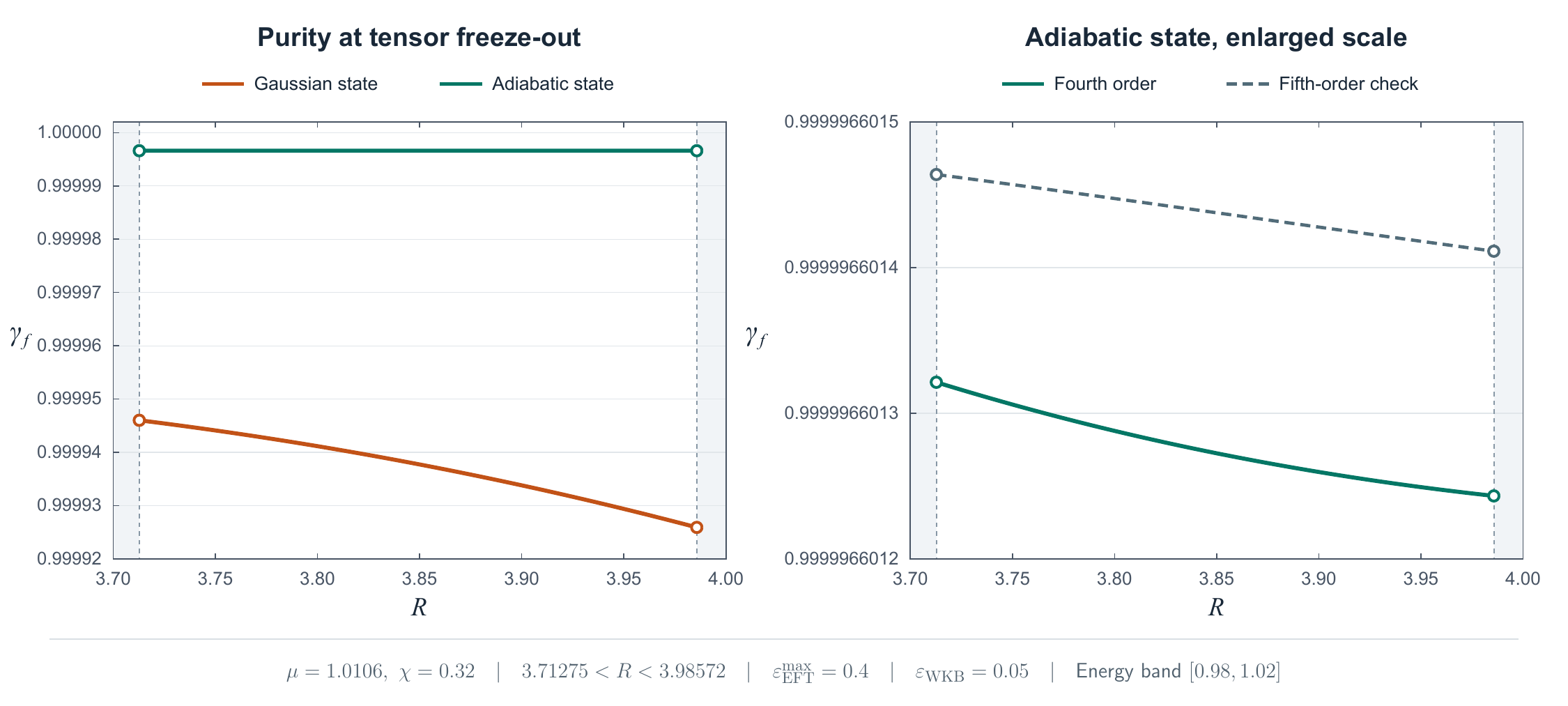}
\caption{Final purity \(\gamma_f\simeq 1-\Delta_f\) for the scalar
pair (top) and one tensor helicity (bottom). Each point is a
separate preparation. Larger \(R=\tau_i/\tau_f\) means earlier
preparation. Open circles denote one-sided limits. Left, G and A
(\(N=4\)). Right, the same A curve on an enlarged scale and the
\(N=5\) check of Eq.~\eqref{eq:scan-adiabatic-kernel}.}
\label{fig:purity-time}
\end{figure}

As we move the initial time towards the past, the final
scalar purity in G decreases from \(0.745\) to \(0.629\)
(figure~\ref{fig:purity-time}). In A it stays close to \(0.99951\).
As \(\eta_i\) varies, the change in \(\psi^{\rm in}\) nearly
cancels that in \(\psi^{\rm bulk}\) in Eq.~\eqref{eq:scan-amplitudes}.

How significant is the small residual dependence on \(R\)?
At \(N=4\) the scalar purity varies by \(1.1\times10^{-8}\).
Going to \(N=5\) shifts it by \((2.9\text{--}4.1)\times10^{-8}\)
and reverses the slope. For the tensor pair too, the change of
order has a larger effect than varying \(R\) at either order.

\subsection{Perturbative consistency and physical interpretation}

At \(R=3.8\) the initial correlations in A and the subsequent
evolution give scalar deficits of \(0.311\) and \(0.288\) separately.
Their interference leaves only \(4.93\times10^{-4}\)
(table~\ref{tab:interference}). For the tensor pair the cancellation
is less complete (figure~\ref{fig:purity-interference}).

Figure~\ref{fig:purity-history} follows each state after a
single preparation. In G the scalar purity falls from unity to
\(0.466\) at \(\tau/\tau_f\simeq2.54\) and recovers to \(0.712\)
at freeze-out. In A it is lowest at preparation (\(0.689\)).
Thus at \(w=0.02\) the largest scalar corrections are \(0.534\) and
\(0.311\), respectively. Neither is much smaller than unity.
Higher orders may therefore affect the near cancellation in A.
The tensor correction stays small
throughout.

\begin{figure}[!htbp]
\centering
\includegraphics[width=\linewidth]{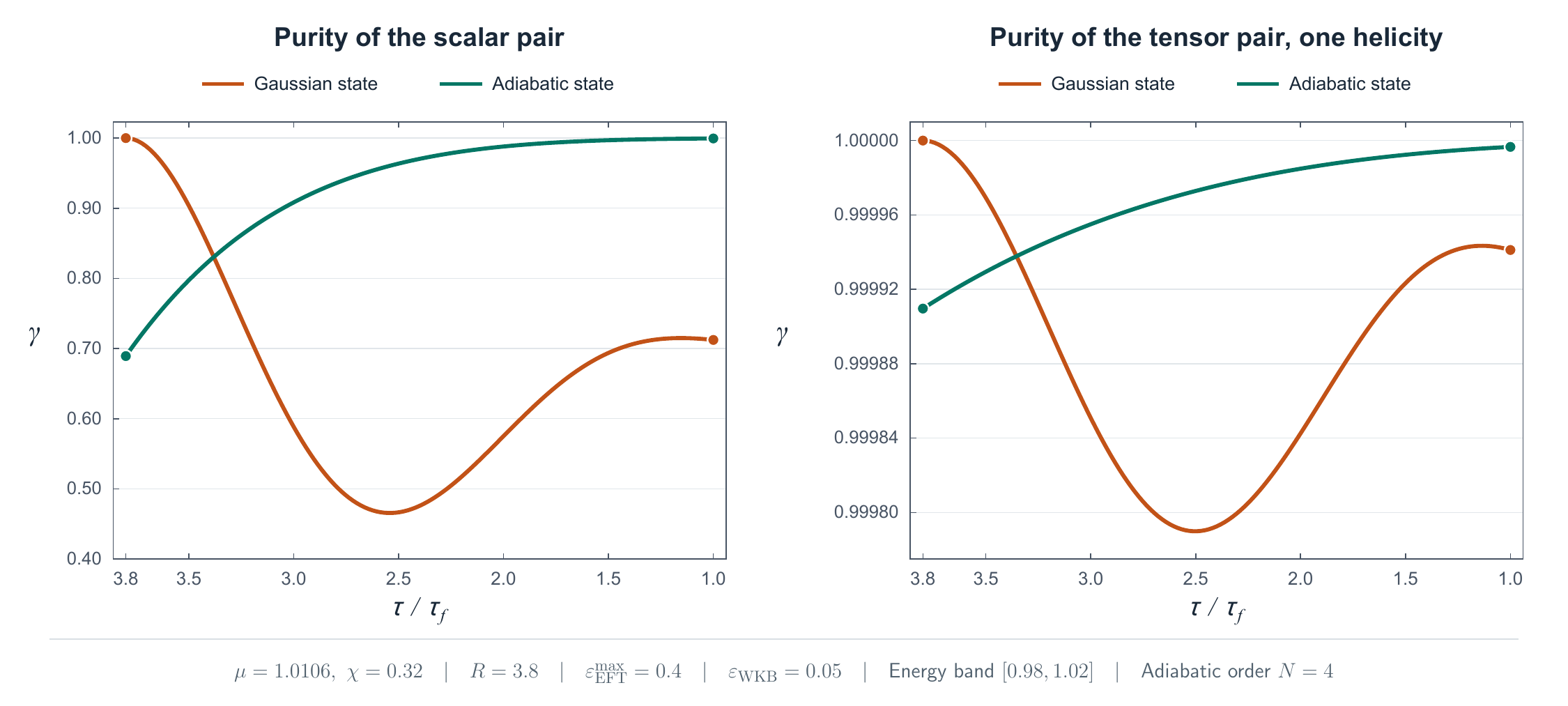}
\caption{Evolution of the leading purity estimate
\(\gamma\simeq 1-\Delta\) after a single preparation at
\(R=3.8\), with \((\mu,\chi)=(1.0106,0.32)\) and \(w=0.02\).
Time runs from left to right as \(\tau=-t_J\) decreases.
The right endpoints give the values in the left panels of
figure~\ref{fig:purity-time} at \(R=3.8\).
The tensor panel uses a much narrower vertical range.}
\label{fig:purity-history}
\end{figure}

Figure~\ref{fig:purity-band} varies the traced band at fixed
times and observed momentum. For a smooth integrand the two
momentum intervals give \(\Delta\propto w^2\) at small \(w\).
In \(T_\lambda SS\), \(|k-r|\leq p_T\) restricts phase space
once \(2w>c_s\).
At \(w=0.005\) the largest scalar correction in G falls to
\(0.0334\). We find \(\gamma_{S,f,\mathrm G}\simeq0.98202\)
and \(\gamma_{S,f,\mathrm A}\simeq0.999969\).
As at \(w=0.02\), the ratio \(\Delta_{S,f,\mathrm G}/\Delta_{S,f,\mathrm A}\)
is about \(5.8\times10^2\).
For the wider symmetric band in figure~\ref{fig:purity-band},
\(\Delta_{S,f,\mathrm G}<1\), yet \(\Delta_{SSS}\) alone exceeds
unity earlier. All channels are nonnegative, so the resulting negative
purity signals a breakdown of the approximation.
Raising only the upper edge
can give \(\Delta_{S,f,\mathrm G}>1\) even when all retained
modes are below the cutoff.

\endgroup

\section{Conclusion}
\label{sec:conclusions}

We have derived the leading contribution of cubic interactions
to the purity of a scalar momentum pair and a tensor pair of
fixed helicity during the contracting phase of a cosmological
model within Horndeski scalar--tensor theory. We have retained
all terms quadratic in the complex cubic kernels of the
wavefunctional. Our main results are summarized below.

\begin{enumerate}

\item \textit{Initial conditions and EFT validity.}
For either pair one would like to set the initial
conditions sufficiently early for the modes to evolve adiabatically.
In this model one cannot go arbitrarily far into the past.
The mode frequencies then approach the lowest of the interaction
scales, \(\Lambda_{3,J}\).
We have derived the bounds on the preparation time analytically
by imposing the WKB and EFT conditions on all modes in a given
frequency band, Eq.~\eqref{eq:band-window}.
A common initial time exists for a narrow band
of modes in part of the reference region
(figure~\ref{fig:preparation-window}). Even there the separation
of scales can be small.
For instance, at the reference point we find
\(E_{\rm high}(\tau_i)/\Lambda_{3,J}(\tau_i)\simeq0.968\).

Our estimates of the interaction scales are based on cubic
operators. A full assessment of perturbative unitarity throughout
the evolution would require including quartic interactions and
analysing the coupled scalar and tensor scattering channels.

\item \textit{Numerical evaluation of the purity.}
We have compared a Gaussian initial state (G) with an interacting
state (A) specified by a local adiabatic expansion of the cubic
kernels, Eq.~\eqref{eq:scan-adiabatic-kernel}, through order
\(N=4\).\footnote{We truncate the local adiabatic expansion at \(N=4\), since
the first omitted term is smaller than \(10^{-5}\) of the
leading term in both scalar channels over the sampled
configurations (appendix~\ref{sec:adiabatic-cubic}).
On the reference background, increasing the truncation order
to \(N=5\) changes the scalar purity at freeze-out by only
\((2.9\text{--}4.1)\times10^{-8}\)
(figure~\ref{fig:purity-time}). For both pairs, this change
exceeds the residual variation with preparation time.} To isolate the effect of initial correlations, we have
kept the quadratic state, the subsequent evolution and the traced
modes fixed in both preparations.
We have evaluated the time and momentum integrals numerically
using the exact Hankel mode functions, retaining the interference
between the initial and dynamically generated contributions
to each cubic kernel, Eq.~\eqref{eq:scan-purity}.
We have matched the scalar and tensor frequencies to evaluate
both purities on the same freeze-out slice.

\item \textit{Relative importance of the interaction channels.}
For a narrow band around the pivot energy, scalar
self-interactions dominate the scalar purity deficit in both
preparations. At the same central frequency the tensor purity
deficit is much smaller and is dominated by the coupling to two
scalar modes. The same \(SST\) vertex contributes very little
to the scalar purity deficit.
We have shown analytically that this difference is due to the
available phase space.
In fact, for this vertex the ratio of the tensor
and scalar deficits averaged over the band is \(1/(4c_s^3)\)
per tensor helicity. At a given frequency the tensor momentum
shell has only \(c_s^3\) times the volume of the scalar shell.

\item \textit{Dependence on the initial state and preparation time.}
On the reference background, moving the preparation
to earlier times across the allowed interval lowers the Gaussian
estimate of the final purity for both pairs. With local adiabatic
initial correlations the final purities stay nearly constant
(figure~\ref{fig:purity-time}).
For the scalar pair, the interference between initial correlations
and subsequent evolution nearly cancels the two positive
contributions to the purity deficit. At the reference point
these contributions are \(0.311\) and \(0.288\), whereas their
sum including interference is only \(4.93\times10^{-4}\)
(table~\ref{tab:interference}).
At \(w=0.02\) the scalar correction reaches
\(0.311\) even in A, so higher orders may affect this cancellation.
The tensor correction is small in both preparations.
The weak dependence on the initial slice in A leaves open the
effect of independent correlations from an earlier phase.

\item \textit{Perturbative control and bandwidth dependence.}
To assess the validity of the perturbative expansion, we have
followed the evolution of the purity from preparation to
freeze-out and varied the width of the traced frequency band
(figures~\ref{fig:purity-history} and~\ref{fig:purity-band}).
Increasing the bandwidth in G can make the
leading scalar correction exceed unity during the evolution
even when it is below unity at freeze-out.
For example, at \(w=0.03\) the scalar correction at freeze-out
is approximately \(0.65\), whereas the scalar self-interaction
contribution alone reaches \(1.20\) at an earlier time.
The small tensor correction by itself says
little about perturbative control of the scalar modes traced out.
A bound on \((\mu,\chi)\) from purity would require a physical
prescription for the initial state and the traced modes, as well
as an estimate of higher orders.

\end{enumerate}

\begin{samepage}
Would the cancellation found for preparation A persist
if we specified the scalar mode by its amplitude and velocity?
In a recent study of single-field inflation, the authors of ~\cite{Lu:2026boundary} kept the Fourier pair \(\pm\mathbf p\)
and chose \(\zeta_{\mathbf p}\) and \(\dot\zeta_{\mathbf p}\)
together with their Hermitian conjugates. Their Eq.~(2.6) defines
a Gaussian effective purity from the symmetrized two-point
functions and the expectation value of the commutator.
This prescription can be implemented without constructing a
reduced density matrix. At fixed field and slicing, adding \(dF_\partial/dt_J\) to the Lagrangian
changes the relation between the canonical momentum and
\(\dot\zeta\). Provided the initial wavefunctional is transformed
as in section~\ref{sec:purity}, this change compensates the
boundary phase in the correlators of \(\zeta\) and \(\dot\zeta\).

At linear order the momentum conjugate to \(v_S\)
in our convention is \(Y=a_J z_S\dot\zeta\), by
Eqs.~\eqref{eq:purity-contracting-YWZ}
and~\eqref{eq:purity-contracting-quadratic-action}.
The two choices thus describe the same pair at this order.
At the next order, \(\dot\zeta_{\mathbf p}\) expressed in canonical
variables contains products of other modes. These terms can affect
the effective purity at the very order considered here. The
canonical purity \(\gamma_S\) in
Eq.~\eqref{eq:purity-contracting-definition} alone therefore
cannot answer this question. The comparison would require deriving
the quadratic terms in \(\dot\zeta_{\mathbf p}\) from the reduced
Horndeski action, including the mixed vertices, and evaluating
the correlators for G and A in the same band at freeze-out.
One could carry out the analogous test for a single tensor helicity
using the corresponding components of \(h_{ij}\) and \(\dot h_{ij}\).
\end{samepage}

\section*{Acknowledgments}

The authors are grateful to Dmitry Ageev for useful comments and careful reading of the manuscript. This work was supported by the Russian Science Foundation, Grant No. 26-72-00152.

\appendix
\section{Scalar EFT estimate in the contracting phase}
\label{sec:eft_constraints}

We derive the scalar interaction scales using the frequency--momentum
counting of Appendix~B of Ref.~\cite{CarrilloGonzalezCespedes:2025}.
The background and the notation $\delta=\mu-1$, $y=1-\chi$ are defined
in section~\ref{sec:introduction}. The calculation consists of matching
the unitary-gauge action in a constant-Planck-mass frame, retaining the
principal gravitational response in the scalar normalization, and
converting the resulting coefficient scales back to the Jordan frame.
The fixed-metric Goldstone action used in the inflationary decoupling
limit is not parametrically justified for the contracting solution.
These scales characterize the local operators displayed below; they are
not a partial-wave unitarity bound.

The transformation to the Einstein frame is
\begin{align}
g^E_{\mu\nu}&=C^2g^J_{\mu\nu},
& C&=\frac{M_J}{M}=\frac{\sqrt g}{M\tau^\mu},
\label{eq:eft-conformal-transformation}\\
dt_E&=C\,dt_J,
& t_E&=\frac{C\tau}{\delta},
& a_E&=Ca_J\propto t_E^p,\nonumber\\
H_E&=\frac{p}{t_E},
& p&=\frac{y+\delta}{\delta}.
\label{eq:eft-Einstein-background}
\end{align}
Here $M$ is the constant reduced Planck mass  and,
in this appendix, \(p\) is the exponent of the scale factor.
The map is regular at
finite $\tau$, although its degeneration as $\tau\to\infty$ prevents an
identification of the global asymptotic completions of the two frames.
On the branch $d_3=-2$, the transformed ADM functions are
\begin{align}
A_2^E&=\frac{M^2}{\delta^2t_E^2}
 \left[c_2-\frac{\varkappa}{N}
       +\frac{3(1-\delta^2)}{N^2}\right],\nonumber\\
A_3^E&=\frac{2M^2}{t_EN},
\qquad A_4^E=-B_4^E=-\frac{M^2}{2},
\label{eq:eft-Einstein-ADM}
\end{align}
where $c_2$ and $\varkappa$ obey
Eq.~\eqref{eq:eft-background-algebraic}.

We use the single-clock EFT basis~\cite{Cheung:2007st}
\begin{align}
S_E=\int d^4x\sqrt{-g_E}\bigg[
&\frac{M^2}{2}R-\Lambda-cg^{00}
+\frac{M_2^4}{2}q^2-\frac{m}{2}q\,\delta K
-\frac{\bar M_2^2}{2}(\delta K)^2
\nonumber\\[-2pt]
&+\frac{M_3^4}{6}q^3+Uq^2\delta K+\cdots\bigg],
\label{eq:eft-standard-action}
\end{align}
with $q\equiv\delta g^{00}=1-N^{-2}$,
$m\equiv\widehat M_1^3$, and $\delta K\equiv K-3H_E$.
Before expanding in $q$, the lapse-independent part of $A_3^EK$ must be
integrated by parts:
\begin{align}
\frac{2M^2}{t_EN}K\doteq
\frac{2M^2}{t_E^2N}
+\frac{2M^2}{t_E}\left(\frac1N-1\right)(\delta K+3H_E),
\label{eq:eft-A3-reduction}
\end{align}
where $\doteq$ denotes equality of bulk actions up to a boundary term.
Expansion of $N^{-1}=\sqrt{1-q}=1-q/2-q^2/8-q^3/16+\cdots$ then gives
\begin{align}
c&=\frac{M^2p}{t_E^2},
&\Lambda&=\frac{M^2}{t_E^2}(3p^2-p),
\label{eq:eft-background-Wilson}\\
M_2^4&=\frac{M^2}{t_E^2}
 \left(\frac{3}{2\delta^2}-\frac{y}{2\delta}-2\right),
&m&=\frac{2M^2}{t_E},
\label{eq:eft-quadratic-Wilson}\\
M_3^4&=\frac32M_2^4,
&U&=-\frac m8,
\qquad \bar M_2^2=0.
\label{eq:eft-cubic-Wilson}
\end{align}
The sufficient decoupling hierarchy
$M_2^4,mH_E\ll M^2H_E^2$ used in
Ref.~\cite{CarrilloGonzalezCespedes:2025} is not satisfied here:
\begin{align}
\frac{M_2^4}{M^2H_E^2}
=\frac{3-\delta y-4\delta^2}{2(y+\delta)^2},
\qquad
\frac{mH_E}{M^2H_E^2}=\frac{2\delta}{y+\delta}.
\label{eq:eft-decoupling-ratios}
\end{align}
Only the second ratio is small on the red-tilted branch. Nor does the
ordering $M_2^4\sim mH_E$ assumed for the weakly broken Galileon
construction hold. The dimensional conversion of operator coefficients
can still be used, but the fixed-metric scalar action cannot be imported
from that decoupling limit.

Restoring time diffeomorphisms with $T=t_E+\pi$, write the scalar metric
as $ds_E^2=-e^{2\Phi}dt_E^2+a_E^2e^{-2\Psi}d\mathbf x^2$.
The principal quadratic terms are
\begin{align}
\frac{\mathcal L_2}{a_E^3}={}&
(c+2M_2^4)\dot\pi^2
-\left[c+\frac{H_Em+\dot m}{2}\right]
 \frac{(\partial_i\pi)^2}{a_E^2}
\nonumber\\
&+M^2\left[-3\dot\Psi^2
+\frac{(\partial_i\Psi)^2-2\partial_i\Phi\partial_i\Psi}{a_E^2}\right]
-3m\dot\pi\dot\Psi+\frac m{a_E^2}\Phi\partial^2\pi+\cdots .
\label{eq:eft-unreduced-quadratic}
\end{align}
The invertible substitution
\begin{align}
\rho=\frac{m}{2M^2},\qquad
\widehat\Phi=\Phi+\rho\pi,\qquad
\widehat\Psi=\Psi+\rho\pi
\label{eq:eft-demixing}
\end{align}
removes this derivative mixing. The scalar kinetic and gradient
coefficients are consequently
\begin{align}
\mathcal A&=c+2M_2^4+\frac{3m^2}{4M^2}
 =\frac{3M^2}{\delta^2t_E^2},
\nonumber\\
\mathcal B&=c+\frac{H_Em+\dot m}{2}-\frac{m^2}{4M^2}
 =\frac{2M^2y}{\delta t_E^2}.
\label{eq:eft-physical-AB}
\end{align}
Thus
\begin{align}
\pi_c=Z\pi,\qquad Z^2=2\mathcal A
=\frac{6M^2}{\delta^2t_E^2},\qquad
c_s^2=\frac{\mathcal B}{\mathcal A}=\frac{2\delta y}{3}.
\label{eq:eft-canonical-scalar}
\end{align}
This reproduces the sound speed in
Eq.~\eqref{eq:eft-contraction-sound-speed}. Per unit physical volume,
the local kinetic term is
$[\dot\pi_c^2-c_s^2(\partial_i\pi_c)^2/a_E^2]/2$;
the omitted pump and background-variation terms are negligible only in
an adiabatic regime. Since $\bar M_2^2=0$, the displayed quadratic
action has no quartic spatial-momentum term and
$\omega_E^2=c_s^2 k^2/a_E^2$.
Setting the metric perturbations to zero would instead give
$\mathcal A_{\rm fixed}=\mathcal A(1-\delta^2)$ and
$\mathcal B_{\rm fixed}=\mathcal B[1+\delta/(2y)]$.
Their numerical proximity is accidental: it is not protected by a
decoupling hierarchy and cannot be used to discard the metric response
when deriving the cubic operators.

For the cubic coefficient estimate we retain the local principal
operators with three and four derivatives. The highest-derivative
St\"uckelberg terms are
\begin{align}
q_1=-2\dot\pi,\quad
&q_2=-\dot\pi^2+\frac{(\partial_i\pi)^2}{a_E^2},\nonumber\\
K_1=-\frac{\partial^2\pi}{a_E^2},\quad
&K_2=\dot\pi\frac{\partial^2\pi}{a_E^2}
+\frac{2\partial_i\pi\partial_i\dot\pi}{a_E^2}+\cdots .
\label{eq:eft-clock-expansion}
\end{align}
Spatial integration by parts gives
\begin{align}
-\frac m2(q_1K_2+q_2K_1)+Uq_1^2K_1
\doteq{}&-\left(\frac m2+4U\right)
 \dot\pi^2\frac{\partial^2\pi}{a_E^2}\nonumber\\
&+\frac m2\frac{(\partial_i\pi)^2\partial^2\pi}{a_E^4}.
\label{eq:eft-four-derivative-reduction}
\end{align}
Hence $g_t=(m/2+4U)/Z^3=0$ and
$g_x=m/(2Z^3)=\delta^3t_E^2/(6\sqrt6M)$.
For the three-derivative operators, the coefficient prescription used
here includes the principal metric response and the time-dependent
normalization:
\begin{align}
C_t&=\frac{2M_2^4-\tfrac43M_3^4+\tfrac32m\rho+12U\rho}{Z^3}=0,
\label{eq:eft-Ct-general}\\
C_x&=\frac{-2M_2^4+\tfrac12(H_Em+\dot m)-\tfrac32m\rho
+4U\rho-(m/2+4U)\dot Z/Z}{Z^3}
\nonumber\\
&=-\frac{\delta t_E}{2\sqrt6M}(1-c_s^2).
\label{eq:eft-Cx-general}
\end{align}
The cancellations follow from $M_3^4=3M_2^4/2$ and $U=-m/8$.
The retained cubic action per unit physical volume is therefore
\begin{align}
\frac{\mathcal L_{3,\mathrm{principal}}}{a_E^3}
={}&-\frac{\delta t_E(1-c_s^2)}{2\sqrt6M}
 \dot\pi_c\frac{(\partial_i\pi_c)^2}{a_E^2}
+\frac{\delta^3t_E^2}{6\sqrt6M}
 \frac{(\partial^2\pi_c)(\partial_i\pi_c)^2}{a_E^4}.
\label{eq:eft-principal-cubic-action}
\end{align}
The bounds below refer to this operator sector. Completeness of the
constraint-reduced cubic action, including all metric-induced terms,
and the absence of a lower scale from other interactions require a
separate check; the quadratic demixing alone does not establish either
statement.

At a fixed epoch, remove the instantaneous scale factor by a constant
spatial rescaling and define
\begin{align}
\mathcal M_2^2=\frac{2\sqrt6M}{\delta t_E(1-c_s^2)},
\qquad
\mathcal M_3^3=\frac{6\sqrt6M}{\delta^3t_E^2}.
\label{eq:eft-M2-M3}
\end{align}
These are coefficients of canonically normalized operators, distinct
from the Wilson coefficient $M_2^4$.
For $\omega^2=c_s^2k^2$ the mixed units are
$[\pi_c]=[k]^{3/2}[\omega]^{-1/2}$.
Equivalently, the rescaling
$x^i=c_s\widetilde x^i$, $\varphi=c_s^{3/2}\pi_c$ makes the local
kinetic term relativistically normalized. It gives the energy scales
\begin{align}
\Lambda_{2,E}^4
&=c_s^7\mathcal M_2^4
=\frac{24M^2}{\delta^2t_E^2}
 \frac{c_s^7}{(1-c_s^2)^2},
\label{eq:eft-Lambda2-E}\\
\Lambda_{3,E}^6
&=c_s^{11}\mathcal M_3^6
=\frac{216M^2}{\delta^6t_E^4}c_s^{11}.
\label{eq:eft-Lambda3-E}
\end{align}
This uses the dimensional method of
Ref.~\cite{CarrilloGonzalezCespedes:2025}, without its inflationary
coefficient hierarchy or quartic dispersion relation. Numerical
partial-wave or loop factors are not fixed by this counting.

Proper energies obey $\omega_E=\omega_J/C$ and
$\Lambda_{i,E}=\Lambda_{i,J}/C$, so their ratio is invariant.
Using Eq.~\eqref{eq:eft-Einstein-background}, we obtain
\begin{align}
\Lambda_{2,J}^4
&=\frac{24g\,c_s^7}{(1-c_s^2)^2\tau^{2\mu+2}},
\label{eq:eft-Lambda2-J}\\
\Lambda_{3,J}^6
&=\frac{216g\,c_s^{11}}{\delta^2\tau^{2\mu+4}}.
\label{eq:eft-Lambda3-J}
\end{align}
A local adiabatic interval requires
\begin{align}
\tau^{-1}\ll\omega_J\ll
\Lambda_{\star,J},\qquad
\Lambda_{\star,J}\equiv\min\{\Lambda_{2,J},\Lambda_{3,J}\}.
\label{eq:eft-local-window}
\end{align}
Necessary conditions within the retained sector are
\begin{align}
(\Lambda_{2,J}\tau)^4
=\frac{24g\,c_s^7}{(1-c_s^2)^2\tau^{2\delta}}\gg1,
\qquad
(\Lambda_{3,J}\tau)^6
=\frac{216g\,c_s^{11}}{\delta^2\tau^{2\delta}}\gg1.
\label{eq:eft-local-conditions}
\end{align}
For $\delta>0$ both hierarchies decrease toward the remote contracting
past. Thus the power-law phase cannot remain perturbative at a fixed
background-scaled frequency all the way to $\tau\to\infty$. It admits a finite epoch after which
the local scalar EFT becomes applicable, or must be completed by an
earlier phase with a different time dependence.
The same comparison in the Einstein frame is
$\Lambda_{i,E}/H_E=\Lambda_{i,J}\tau/(\mu-\chi)$. Individual energy
scales depend on the conformal frame, whereas a consistently transformed
hierarchy does not.

To express the estimates in terms of the scalar spectrum, we use the
reference freeze-out prescription
\begin{align}
\frac{c_sk}{d\tau_f^\chi}
=\frac{2\mu-3\chi}{\tau_f},
\qquad
\tau_f^{1-\chi}=\frac{d(2\mu-3\chi)}{c_sk}.
\label{eq:eft-freeze-equality}
\end{align}
It equates the frequency to the friction coefficient in
$\ddot\zeta+(2\mu-3\chi)\dot\zeta/\tau
+c_s^2k^2\zeta/(d^2\tau^{2\chi})=0$, with dots denoting $t_J$
derivatives. This prescription requires $2\mu-3\chi>0$, or
$\chi<(3-n_s)/(4-n_s)$. This is a condition on the
definition of freeze-out. Stability alone does not require it.
The friction criterion is not uniformly
equivalent to the pump-crossing criterion
$c_s^2k^2=z''/z$. With
$\eta=-\tau^{1-\chi}/[d(1-\chi)]$ and
$z=a_J\sqrt{2\mathcal G_S}$, the latter gives
\begin{align}
\omega_J\tau=(1-\chi)\sqrt{\nu^2-\tfrac14},
\qquad \nu=\frac{1+2\mu-3\chi}{2(1-\chi)}
=2-\frac{n_s}{2},
\label{eq:eft-pump-crossing}
\end{align}
which remains finite as $2\mu-3\chi\to0$.
We keep Eq.~\eqref{eq:eft-freeze-equality} for the numerical comparison
and do not treat its endpoint as a physical exclusion boundary.

We fix \(A_\zeta\) from the free modes as
\(c_s k_\star|\eta|\to0\), whereas we evaluate the purity at
the finite \(\tau_f\) of Eq.~\eqref{eq:eft-freeze-equality}.
The asymptotic spectrum is
\begin{align}
\mathcal P_\zeta(k)
=\frac{\Gamma^2(\nu)}{\pi^3g\,g_Sc_s^{2\nu}}
 (1-\chi)^{3-n_s}
 \left(\frac{k}{2d}\right)^{n_s-1}
=A_\zeta\left(\frac{k}{k_\star}\right)^{n_s-1}.
\label{eq:eft-power-spectrum}
\end{align}
Substituting Eq.~\eqref{eq:eft-freeze-equality} gives
\begin{align}
\frac{g}{\tau_f^{2\delta}}
=\frac{\Gamma^2(\nu)}{\pi^3g_Sc_s^3\mathcal P_\zeta(k)}
 (1-\chi)^{3-n_s}
 \left(\frac{2\mu-3\chi}{2}\right)^{n_s-1}.
\label{eq:eft-g-over-freeze-time}
\end{align}
At the pivot, insertion of $g_S=6/(1-\chi)^2$ and the tilt relations
then yields
\begin{align}
[\Lambda_{2,J}(\tau_f)\tau_f]^4
={}&\frac{4\Gamma^2(2-n_s/2)}{9\pi^3A_\zeta}
\frac{(1-n_s)^2(1-\chi)^{9-n_s}}
 {[1-(1-n_s)(1-\chi)^2/3]^2}
\nonumber\\
&\times\left[\frac{(4-n_s)(1-\chi)-1}{2}\right]^{n_s-1}
\gg1,
\label{eq:eft-observable-condition-2}\\
[\Lambda_{3,J}(\tau_f)\tau_f]^6
={}&\frac{16\Gamma^2(2-n_s/2)}{9\pi^3A_\zeta}
 (1-n_s)^2(1-\chi)^{11-n_s}
\nonumber\\
&\times\left[\frac{(4-n_s)(1-\chi)-1}{2}\right]^{n_s-1}
\gg1.
\label{eq:eft-observable-condition-3}
\end{align}
At each mode's own freeze-out time, replacing
\(A_\zeta\) by \(\mathcal P_\zeta(k)\) gives the scaling
\(k^{1-n_s}\) on the right-hand sides. For a red tilt the
longest wavelength therefore gives the strongest bound.
On a common initial slice the highest frequency is closest
to the cutoff.
The comparison with the mode frequency in
eq.~\eqref{eq:eft-cutoff-over-freeze-frequency} is discussed in
section~\ref{sec:comparison}.

\section{Mixed and tensor EFT estimates in the contracting phase}
\label{sec:eft_mixed_tensor_constraints}

We continue in the Einstein frame, where the Planck mass is constant,
using the background and constraint-inclusive normalization of
appendix~\ref{sec:eft_constraints}, Eqs.~\eqref{eq:eft-physical-AB} and
\eqref{eq:eft-canonical-scalar}.  The relevant interactions follow by expanding the
unitary-gauge Wilson action~\eqref{eq:eft-standard-action} and inserting
the principal scalar response of the lapse and spatial metric:
\begin{align}
ds_E^2
&=
-e^{2\Phi}dt_E^2
+a_E^2e^{-2\Psi}(e^\gamma)_{ij}dx^idx^j,
&
\partial_i\gamma_{ij}
&=
0,
&
\gamma_{ii}
&=
0,
\nonumber\\
\Phi
&=
\Psi
=
-\rho\pi,
&
\rho
&=
\frac{m}{2M^2}
=
\frac1{t_E}.
\label{eq:eft-mixed-metric-response}
\end{align}
For tensor polarizations normalized by
\(e_{ij}^{\lambda}e_{ij}^{\lambda' *}
=2\delta_{\lambda\lambda'}\), we define
\begin{align}
\gamma_{ij}
&=
\frac{\sqrt2}{M}\gamma_{c,ij},
&
\gamma_{c,ij}
&=
\sum_{\lambda=\pm2}
e_{ij}^{\lambda}\gamma_{c,\lambda}.
\label{eq:eft-tensor-canonical-normalization}
\end{align}
At a fixed epoch, after replacing the comoving coordinates by local proper
coordinates, the quadratic Lagrangian is then
\begin{align}
\mathcal L_2
={}&
\frac12
\left[
\dot\pi_c^2
-c_s^2(\partial_i\pi_c)^2
\right]
+
\frac12
\sum_{\lambda=\pm2}
\left[
\dot\gamma_{c,\lambda}^2
-(\partial_i\gamma_{c,\lambda})^2
\right].
\label{eq:eft-mixed-quadratic-action}
\end{align}
For physical wavenumber \(k_{\rm phys}=k/a_E\) we have
\(\omega_S^2=c_s^2 k_{\rm phys}^2\) and
\(\omega_T^2=k_{\rm phys}^2\). A single spatial rescaling cannot
set both speeds to unity, so we keep the powers of \(c_s\) explicit.

The two-derivative \(SST\) vertex is already contained in the exact scalar
gradient term.  Expanding the inverse spatial metric gives
\begin{align}
-\mathcal B(e^{-\gamma})^{ij}
\partial_i\pi\partial_j\pi
&\supset
\mathcal B\gamma_{ij}
\partial_i\pi\partial_j\pi
\nonumber\\
&=
\frac{c_s^2}{\sqrt2M}
\gamma_{c,ij}
\partial_i\pi_c\partial_j\pi_c,
\label{eq:eft-SST-two-derivative-origin}
\end{align}
where we used
\(\mathcal B=\mathcal A c_s^2\) and \(Z^2=2\mathcal A\).
The braiding operator supplies the independent three-derivative
structure.  Its tensor part may be reduced, using
\(\partial_i\gamma_{ij}=0\), as
\begin{align}
\int dt_E\,d^3x\,
a_E m\dot\pi\,
\gamma_{ij}\partial_i\partial_j\pi
\doteq{}&
\frac12
\int dt_E\,d^3x\,a_E
\left[
m\dot\gamma_{ij}
+
(\dot m+H_Em)\gamma_{ij}
\right]
\partial_i\pi\partial_j\pi.
\label{eq:eft-SST-braiding-reduction}
\end{align}
The term without \(\dot\gamma_{ij}\), together with the remaining
Einstein--Hilbert and Wilson contributions, recombines into the physical
gradient coefficient \(\mathcal B\) already appearing in
Eq.~\eqref{eq:eft-SST-two-derivative-origin}.

The one-scalar--two-tensor vertex follows from the Einstein--Hilbert action
quadratic in tensor fluctuations,
\begin{align}
S_{\gamma^2}
\supset{}&
\frac{M^2}{8}
\int dt_E\,d^3x
\left[
a_E^3e^{-\Phi-3\Psi}\dot\gamma_{ij}^{\,2}
-
a_Ee^{\Phi-\Psi}
(\partial_k\gamma_{ij})^2
\right].
\label{eq:eft-STT-source}
\end{align}
Because \(\Phi=\Psi=-\rho\pi\), the scalar correction to the
spatial-gradient prefactor cancels, whereas the temporal prefactor
produces \(M^2\rho\pi\dot\gamma_{ij}^{\,2}/2\).  Finally, for pure tensor
fluctuations one has \(q=\delta K=0\) in the exponential parametrization.
The apparent cubic interaction with three time derivatives is proportional
to a trace of a commutator and vanishes identically, while the expansion
of the spatial curvature gives the usual Einstein--Hilbert tensor vertex.

Collecting the canonically normalized local operators, one finds
\begin{align}
\mathcal L_{S^2T}
={}&
g_2\gamma_{c,ij}
\partial_i\pi_c\partial_j\pi_c
+
g_3\dot\gamma_{c,ij}
\partial_i\pi_c\partial_j\pi_c,
\nonumber\\
\mathcal L_{ST^2}
={}&
g_{STT}\pi_c\dot\gamma_{c,ij}^{\,2},
\nonumber\\
\mathcal L_{T^3}
={}&
\frac1{\sqrt2M}
\left(
\gamma_{c,ik}\gamma_{c,jl}
-\frac12\gamma_{c,ij}\gamma_{c,kl}
\right)
\partial_k\partial_l\gamma_{c,ij},
\label{eq:eft-mixed-tensor-local-action}
\end{align}
with
\begin{align}
g_2
&=
\frac{c_s^2}{\sqrt2M},
&
g_3
&=
\frac{m}{2\sqrt2M\mathcal A}
=
\frac{\delta^2t_E}{3\sqrt2M},
&
g_{STT}
&=
\frac{m}{2M^2Z}
=
\frac{\delta}{\sqrt6M}.
\label{eq:eft-mixed-tensor-coefficients}
\end{align}
The operators \(q^3\) and \(q^2\delta K\) do not generate additional
cubic mixed terms, because neither \(q\) nor the trace \(\delta K\)
contains a linear tensor fluctuation.
These are the principal local operators used in the coefficient-level
ultraviolet test.
Interactions containing additional powers of the background variation
rate do not define lower reference frequencies within this counting.

The unequal scalar and tensor speeds are most cleanly handled by retaining
the two propagators separately.  Comparing the scale-dependent correction
with the corresponding quadratic kernel gives the direct weak-coupling
conditions
\begin{align}
\frac{|g_2|\omega}{c_s^{7/2}}
&\ll
1,
&
\frac{|g_3|\omega^2}{c_s^{7/2}}
&\ll
1,
&
\frac{|g_{STT}|\omega}{c_s^2}
&\ll
1,
&
\frac{\omega}{\sqrt2M}
&\ll
1.
\label{eq:eft-mixed-tensor-weak-coupling}
\end{align}
Here \(\omega\) is the proper characteristic frequency of the quadratic
mode being tested.  As in the scalar analysis, fixed loop factors are not
included in the definition of these coefficient reference scales.  The
Einstein-frame frequencies associated with
Eq.~\eqref{eq:eft-mixed-tensor-weak-coupling} are
\begin{align}
\Lambda_{SST,2,E}
&=
\sqrt2M c_s^{3/2},
&
\Lambda_{SST,3,E}^{\,2}
&=
\frac{3\sqrt2M c_s^{7/2}}
{\delta^2t_E},
\nonumber\\
\Lambda_{STT,E}
&=
\frac{\sqrt6M c_s^2}{\delta},
&
\Lambda_{T,E}
&=
\sqrt2M.
\label{eq:eft-mixed-tensor-scales-E}
\end{align}
Using the proper-frequency transformation \(\Lambda_J=C\Lambda_E\),
\(t_E=C\tau/\delta\) and \(M_J=CM\), the Jordan-frame scales are
\begin{align}
\Lambda_{SST,2,J}
&=
\sqrt2M_Jc_s^{3/2},
&
\Lambda_{SST,3,J}^{\,2}
&=
\frac{3\sqrt2M_Jc_s^{7/2}}
{\delta\tau},
\nonumber\\
\Lambda_{STT,J}
&=
\frac{\sqrt6M_Jc_s^2}{\delta}
=
\frac{2\sqrt6}{3}yM_J,
&
\Lambda_{T,J}
&=
\sqrt2M_J.
\label{eq:eft-mixed-tensor-scales-J}
\end{align}
Since \(M_J^2=g/\tau^{2\mu}\), the existence of a common local interval
above the background scale \(\tau^{-1}\) requires
\begin{align}
\left(
\Lambda_{SST,2,J}\tau
\right)^2
&=
\frac{2g c_s^3}{\tau^{2\delta}}
\gg
1,
&
\left(
\Lambda_{SST,3,J}\tau
\right)^4
&=
\frac{18g c_s^7}
{\delta^2\tau^{2\delta}}
\gg
1,
\nonumber\\
\left(
\Lambda_{STT,J}\tau
\right)^2
&=
\frac{6g c_s^4}
{\delta^2\tau^{2\delta}}
=
\frac{8g y^2}
{3\tau^{2\delta}}
\gg
1,
&
\left(
\Lambda_{T,J}\tau
\right)^2
&=
\frac{2g}{\tau^{2\delta}}
\gg
1.
\label{eq:eft-mixed-tensor-local-conditions}
\end{align}
All four ratios decrease toward the remote past when \(\delta>0\), in
the same way as the scalar ratios in
Eq.~\eqref{eq:eft-local-conditions}.

The scalar and tensor equations have the same friction coefficient but
different propagation speeds. Their freeze-out times in the convention
of Eq.~\eqref{eq:eft-freeze-equality} are
\begin{align}
\tau_{f,S}^{\,y}
&=
\frac{d(2\mu-3\chi)}
{c_sk},
&
\tau_{f,T}^{\,y}
&=
\frac{d(2\mu-3\chi)}
{k},
&
\frac{\tau_{f,S}}
{\tau_{f,T}}
&=
c_s^{-1/y}
>
1.
\label{eq:eft-scalar-tensor-freeze-times}
\end{align}
Thus the scalar mode of a given comoving momentum freezes earlier, when
the local interaction hierarchies are smaller.  Evaluating the mixed
sectors at \(\tau_{f,S}\equiv\tau_f\) is therefore the conservative common
choice.  Substituting Eq.~\eqref{eq:eft-g-over-freeze-time}, taking
\(\mathcal P_\zeta(k_\star)=A_\zeta\), and using \(g_S=6/y^2\)
gives
\begin{align}
\left[
\Lambda_{SST,2,J}(\tau_{f,S})\tau_{f,S}
\right]^2
={}&
\frac{\Gamma^2(\nu)}
{3\pi^3A_\zeta}
y^{5-n_s}
\left(
\frac{2\mu-3\chi}{2}
\right)^{n_s-1}
\gg
1,
\nonumber\\
\left[
\Lambda_{SST,3,J}(\tau_{f,S})\tau_{f,S}
\right]^4
={}&
\frac{4\Gamma^2(\nu)}
{3\pi^3A_\zeta}
y^{7-n_s}
\left(
\frac{2\mu-3\chi}{2}
\right)^{n_s-1}
\gg
1,
\nonumber\\
\left[
\Lambda_{STT,J}(\tau_{f,S})\tau_{f,S}
\right]^2
={}&
\frac{4\Gamma^2(\nu)}
{\sqrt3\pi^3A_\zeta(1-n_s)^{3/2}}
y^{4-n_s}
\left(
\frac{2\mu-3\chi}{2}
\right)^{n_s-1}
\gg
1.
\label{eq:eft-mixed-freeze-conditions}
\end{align}
The pure tensor scale is naturally evaluated at \(\tau_{f,T}\).  Using
\(\mathcal P_T(k_\star)=rA_\zeta\) and then the model relation
Eq.~\eqref{eq:eft-r-relation}, one obtains
\begin{align}
\left[
\Lambda_{T,J}(\tau_{f,T})\tau_{f,T}
\right]^2
={}&
\frac{16\Gamma^2(\nu)}
{\pi^3rA_\zeta}
y^{3-n_s}
\left(
\frac{2\mu-3\chi}{2}
\right)^{n_s-1}
\nonumber\\
={}&
\frac{\Gamma^2(\nu)}
{3\pi^3A_\zeta}
y
\left(
\frac{3}{1-n_s}
\right)^\nu
\left(
\frac{2\mu-3\chi}{2}
\right)^{n_s-1}
\gg
1.
\label{eq:eft-tensor-freeze-condition}
\end{align}

Section~\ref{sec:comparison} compares all six scales on the common
time interval for the scalar and tensor pairs with \(p_T=c_s p_S\).

\section{Raw cubic actions and wavefunctional kernels}
\label{sec:purity-cubic}

We first identify the total time derivative implicit in
the passage from the ADM action to the cubic action used
below. To exhibit its origin, set the lapse to its background
value, set the shift to zero and retain the scalar terms
without spatial derivatives. Since
\(K^i{}_j=(H+\dot\zeta)\delta^i_j\), the corresponding
Lagrangian density is
\begin{align*}
 {\cal L}_0
 &=a^3e^{3\zeta}
 \left[A_2(t,1)+3A_3(t,1)(H+\dot\zeta)
 -3{\cal G}_T(H+\dot\zeta)^2\right]\\
 &=a^3e^{3\zeta}
 \left[F_0+3P_{\rm ADM}\dot\zeta
 -3{\cal G}_T\dot\zeta^2\right],
\end{align*}
where
\begin{align*}
 F_0&=A_2(t,1)+3HA_3(t,1)-3H^2{\cal G}_T,\\
 P_{\rm ADM}&=A_3(t,1)-2H{\cal G}_T .
\end{align*}
Using Eqs.~\eqref{eq:eft-Jordan-functions}
and~\eqref{eq:eft-background-algebraic}, we find
\begin{align*}
 P_{\rm ADM}
 &=\frac{{\cal G}_T}{\tau}(c_3-2y),\\
 F_0
 &=\frac{1+2\mu-3\chi}{\tau}P_{\rm ADM}
 =\frac{1}{a^3}\frac{d}{dt}(a^3P_{\rm ADM}).
\end{align*}
The first two terms in \({\cal L}_0\) therefore combine
into a total time derivative,
\begin{align*}
 {\cal L}_0
 &=\frac{d}{dt}
 \left(a^3P_{\rm ADM}e^{3\zeta}\right)
 -3a^3{\cal G}_Te^{3\zeta}\dot\zeta^2 .
\end{align*}
In particular, at cubic order,
\begin{align*}
 {\cal L}_0^{(3)}
 &=\frac{d}{dt}
 \left(\frac92 a^3P_{\rm ADM}\zeta^3\right)
 -9a^3{\cal G}_T\zeta\dot\zeta^2 .
\end{align*}
The second term appears explicitly in
Eq.~\eqref{eq:purity-contracting-raw-scalar-preconstraint}.
The first is the cubic part of the endpoint functional
subtracted in section~\ref{sec:purity}.

The subtraction extends to arbitrary lapse and shift.
Writing \(\gamma_{(3)}=\det g_{ij}\), the definition of
the extrinsic curvature gives
\begin{align*}
 &N\sqrt{\gamma_{(3)}}
 \left(P_{\rm ADM}K+\frac{\dot P_{\rm ADM}}{N}\right)
 \\
 &\qquad =
 \partial_t\left(\sqrt{\gamma_{(3)}}P_{\rm ADM}\right)
 -\partial_i\left(\sqrt{\gamma_{(3)}}N^iP_{\rm ADM}\right).
\end{align*}
The spatial divergence integrates to zero in a periodic
box or for fields with sufficient falloff. Subtracting the
remaining endpoint contribution is therefore equivalent
to the replacements
\begin{align*}
 A_3&\longrightarrow A_3-P_{\rm ADM},&
 A_2&\longrightarrow A_2-\frac{\dot P_{\rm ADM}}{N}.
\end{align*}
For the functions in Eq.~\eqref{eq:eft-Jordan-functions}
these replacements read
\begin{align*}
 c_3&\longrightarrow 2y,&
 d_2&\longrightarrow d_2-(1+2\mu)(c_3-2y).
\end{align*}
The combination \(\varkappa=(1+2\mu)c_3-d_2\) is
unchanged. Thus the choice of boundary convention
introduces no additional restriction on the background
parameters.

\subsection{\texorpdfstring{Scalar action and linear constraints}{Scalar action and linear constraints}}

To avoid a collision with the background exponent \(\mu\), we denote the
standard Horndeski quantity \(\dot\phi XG_{5X}\) by \(\mu_5\). The present
contracting model has
\begin{align}
\mu_5
&=
0,
&
\Gamma
&=
\mathcal G_T
=
\mathcal F_T
=
\frac{g}{\tau^{2\mu}},
&
\Theta
&=
\frac{gy}{\tau^{2\mu+1}},
\nonumber\\
\Sigma
&=
\frac{
3g\chi(2-\chi)
}{
\tau^{2\mu+2}
},
&
\Xi
&=
-\frac{
6gy
}{
\tau^{2\mu+1}
},
&
\left(
\Sigma+2X\Sigma_X+H\Xi
\right)_{\mathrm{bg}}
&=
3\Sigma.
\label{eq:purity-contracting-background-combinations}
\end{align}
Writing the lapse and scalar shift as \(N=1+\alpha\)
and \(N_i=\partial_i\beta\), we obtain the cubic scalar Lagrangian
\begin{align}
{\cal L}_{\zeta\zeta\zeta,\mathrm{pre}}^{(3)}
={}&
-a^3\Sigma\alpha^3
+
a^3
\left[
3\Sigma\zeta
+\Xi\dot\zeta
-\frac{\Xi}{3a^2}\partial^2\beta
\right]\alpha^2
\nonumber\\
&-
2a\Theta\alpha\zeta_{,i}\beta_{,i}
+
18a^3\Theta\alpha\zeta\dot\zeta
-
\frac{\mathcal G_T}{2a}\alpha
\left[
\beta_{,ij}\beta_{,ij}
-(\partial^2\beta)^2
\right]
\nonumber\\
&-
2a\Theta\alpha(\partial^2\beta)\zeta
-
2a\mathcal G_T\alpha(\partial^2\beta)\dot\zeta
-
2a\mathcal G_T\alpha\zeta\partial^2\zeta
-
a\mathcal G_T\alpha(\partial_i\zeta)^2
\nonumber\\
&+
3a^3\mathcal G_T\alpha\dot\zeta^2
+
a\mathcal G_T\zeta(\partial_i\zeta)^2
-
9a^3\mathcal G_T\zeta\dot\zeta^2
+
2a\mathcal G_T\beta_{,i}\zeta_{,i}\dot\zeta
\nonumber\\
&+
2a\mathcal G_T(\partial^2\beta)\dot\zeta\zeta
+
\frac{3\mathcal G_T}{2a}\zeta
\left[
\beta_{,ij}\beta_{,ij}
-(\partial^2\beta)^2
\right]
-
\frac{2\mathcal G_T}{a}
(\partial^2\beta)\beta_{,j}\zeta_{,j}.
\label{eq:purity-contracting-raw-scalar-preconstraint}
\end{align}
The linear constraints are
\begin{align}
\alpha
&=
\frac{\mathcal G_T}{\Theta}\dot\zeta
=
\frac{\tau}{y}\dot\zeta,
\nonumber\\
\beta
&=
-\frac{\mathcal G_T}{\Theta}\zeta
+
\frac{a^2\mathcal G_S}{\mathcal G_T}
\partial^{-2}\dot\zeta
\nonumber\\
&=
-\frac{\tau}{y}\zeta
+
\frac{3a^2}{y^2}
\partial^{-2}\dot\zeta.
\label{eq:purity-contracting-linear-constraints}
\end{align}
After substituting Eq.~\eqref{eq:purity-contracting-linear-constraints}
we organize the scalar action in terms of eighteen structures,
following Ref.~\cite{Ageeva:2020gti}. We introduce
\begin{align}
\varpi
&\equiv
\partial^{-2}(a\dot\zeta).
\label{eq:purity-contracting-varpi}
\end{align}
and write
\begin{align}
S_{\zeta\zeta\zeta,\mathrm{raw}}^{(3)}
=
\int dt\,d^3x\,a\Big\{&
\widehat\Lambda_1(a\dot\zeta)^3
+
\widehat\Lambda_2(a\dot\zeta)^2\zeta
+
\widehat\Lambda_3(a\dot\zeta)^2\partial^2\zeta
+
\widehat\Lambda_4(a\dot\zeta)\zeta\partial^2\zeta
\nonumber\\
&+
\widehat\Lambda_5(a\dot\zeta)(\partial_i\zeta)^2
+
\widehat\Lambda_6\zeta(\partial_i\zeta)^2
+
\widehat\Lambda_7(a\dot\zeta)(\partial^2\zeta)^2
+
\widehat\Lambda_8\zeta(\partial^2\zeta)^2
\nonumber\\
&+
\widehat\Lambda_9\partial^2\zeta(\partial_i\zeta)^2
+
\widehat\Lambda_{10}(a\dot\zeta)
(\partial_i\partial_j\zeta)^2
+
\widehat\Lambda_{11}\zeta
(\partial_i\partial_j\zeta)^2
\nonumber\\
&+
\widehat\Lambda_{12}(a\dot\zeta)
\partial_i\zeta\partial_i\varpi
+
\widehat\Lambda_{13}\partial^2\zeta
\partial_i\zeta\partial_i\varpi
+
\widehat\Lambda_{14}\partial^2\zeta
(\partial_i\varpi)^2
\nonumber\\
&+
\widehat\Lambda_{15}(a\dot\zeta)
(\partial_i\partial_j\varpi)^2
+
\widehat\Lambda_{16}\zeta
(\partial_i\partial_j\varpi)^2
\nonumber\\
&+
\widehat\Lambda_{17}(a\dot\zeta)
\partial_i\partial_j\zeta\,
\partial_i\partial_j\varpi
+
\widehat\Lambda_{18}\zeta
\partial_i\partial_j\zeta\,
\partial_i\partial_j\varpi
\Big\}.
\label{eq:purity-contracting-raw-scalar-18}
\end{align}
Direct substitution in Eq.~\eqref{eq:purity-contracting-raw-scalar-preconstraint}
gives \(\widehat\Lambda_{14}=0\) before spatial integrations by parts.
Under the spatial integral, \((\partial^2\zeta)(\partial_i\varpi)^2\)
reduces to a combination of structures \(2,12,16\) by integration
by parts and \(\partial^2\varpi=a\dot\zeta\).
In the numerical calculation we sum all six permutations of the
full vertex without integrating by parts in time.

The canonical substitution is algebraic:
\begin{align}
\zeta
&=
\frac{v_S}{z_S},
&
a\dot\zeta
&=
\frac{Y}{z_S},
&
\varpi
&=
\frac{W}{z_S}.
\label{eq:purity-contracting-scalar-canonical-map}
\end{align}
Thus the canonical coefficient multiplying the \(i\)-th monomial is
\begin{align}
\lambda_i(\eta)
&=
\frac{
a^2(\eta)
}{
z_S^3(\eta)
}
\widehat\Lambda_i(\eta),
\qquad
i=1,\ldots,18.
\label{eq:purity-contracting-lambda-raw}
\end{align}
Writing the action in terms of \(Y\) and \(W\) keeps all terms
due to the time dependence of the normalization without introducing
an extra boundary term.

\subsection{Mixed and tensor actions}

The unredefined one-scalar--two-tensor and two-scalar--one-tensor actions
of Ref.~\cite{Gao:2012ib}, specialized to
\(\mu_5=0\) and
\(\Gamma=\mathcal F_T=\mathcal G_T\), are
\begin{align}
S_{\zeta hh,\mathrm{pre}}^{(3)}
=
\int dt\,d^3x\Bigg\{&
a^3
\left[
\frac{3\mathcal G_T}{8}
\zeta\dot h_{ij}\dot h_{ij}
-
\frac{\mathcal G_T}{8a^2}
\zeta h_{ij,k}h_{ij,k}
\right.
\nonumber\\
&\left.
\hspace{16mm}
-
\frac{\mathcal G_T}{8}
\alpha\dot h_{ij}\dot h_{ij}
-
\frac{\mathcal G_T}{8a^2}
\alpha h_{ij,k}h_{ij,k}
\right]
\nonumber\\
&-
\frac{a\mathcal G_T}{4}
\beta_{,k}\dot h_{ij}h_{ij,k}
\Bigg\},
\label{eq:purity-contracting-raw-STT-preconstraint}
\end{align}
\begin{align}
S_{\zeta\zeta h,\mathrm{pre}}^{(3)}
=
\int dt\,d^3x\,a\Bigg\{&
2\Theta\alpha\beta_{,ij}h_{ij}
+
\frac{\mathcal G_T}{2}
\alpha\beta_{,ij}\dot h_{ij}
-
\frac{3\mathcal G_T}{2}
\zeta\beta_{,ij}\dot h_{ij}
\nonumber\\
&-
2\mathcal G_T
\dot\zeta\beta_{,ij}h_{ij}
-
\mathcal G_T
\zeta_{,i}\zeta_{,j}h_{ij}
-
2\mathcal G_T
\alpha_{,i}\zeta_{,j}h_{ij}
\nonumber\\
&+
\frac{\mathcal G_T}{2a^2}
\beta_{,ij}\beta_{,k}h_{ij,k}
\Bigg\}.
\label{eq:purity-contracting-raw-SST-preconstraint}
\end{align}
The first and fourth terms in
Eq.~\eqref{eq:purity-contracting-raw-SST-preconstraint} cancel directly by
the lapse constraint
\(\Theta\alpha=\mathcal G_T\dot\zeta\). After substituting the remaining
constraints and making only the canonical replacements in
Eqs.~\eqref{eq:purity-contracting-canonical-fields} and
\eqref{eq:purity-contracting-YWZ}, the raw canonical actions become
\begin{align}
S_{SST,\mathrm{raw}}^{(3)}
=
\int d\eta\,d^3x\Bigg[&
\frac{\sqrt{\mathcal G_T}}{2}
(\alpha-3\zeta)\beta_{,ij}Z_{ij}
-
a_{(h)}
\zeta_{,i}\zeta_{,j}\mathsf h_{ij}
\nonumber\\
&-
2a_{(h)}
\alpha_{,i}\zeta_{,j}\mathsf h_{ij}
+
\frac{\sqrt{\mathcal G_T}}{2a}
\beta_{,ij}\beta_{,k}\mathsf h_{ij,k}
\Bigg],
\label{eq:purity-contracting-raw-SST-canonical}
\end{align}
\begin{align}
S_{STT,\mathrm{raw}}^{(3)}
=
\int d\eta\,d^3x\Bigg[&
\frac{3\zeta-\alpha}{8}
Z_{ij}Z_{ij}
-
\frac{\zeta+\alpha}{8}
\mathsf h_{ij,k}\mathsf h_{ij,k}
\nonumber\\
&-
\frac{1}{4a}
\beta_{,k}Z_{ij}\mathsf h_{ij,k}
\Bigg].
\label{eq:purity-contracting-raw-STT-canonical}
\end{align}
The pure-tensor action is
\begin{align}
S_{TTT}^{(3)}
=
\frac14
\int d\eta\,d^3x\,
\frac1{a_{(h)}}
\left(
\mathsf h_{ik}\mathsf h_{jl}
-\frac12\mathsf h_{ij}\mathsf h_{kl}
\right)
\partial_k\partial_l\mathsf h_{ij}.
\label{eq:purity-contracting-raw-TTT-canonical}
\end{align}
It has no scalar subsystem leg and therefore does not make an independent
leading contribution to the purity of a scalar pair. It enters the tensor purity through
\(\Delta_{T_\lambda TT}\) in Eq.~\eqref{eq:scan-purity} and can
contribute to the scalar reduced state at higher orders.

\subsection{Wavefunctional coefficients}

At the evaluation time the wavefunctional is written as
\begin{align}
\Psi[v_S,v_T;\eta_\star]
&=
{\cal N}
\exp\left[
-W_2-W_3+\cdots
\right],
\label{eq:purity-contracting-wavefunctional}
\end{align}
with
\begin{align}
W_2
={}&
\frac12\int_{\mathbf k}
A_S(k)
v_{S,\mathbf k}v_{S,-\mathbf k}
\nonumber\\
&+
\frac12\sum_{\lambda=\pm2}
\int_{\mathbf k}
A_T(k)
v_{T,\lambda,\mathbf k}
v_{T,\lambda,-\mathbf k},
\label{eq:purity-contracting-W2}
\end{align}
\begin{align}
W_3
={}&
\frac1{3!}
\int_{123}
\psi_{SSS}(1,2,3)
v_{S,1}v_{S,2}v_{S,3}
\nonumber\\
&+
\frac12\sum_\lambda
\int_{123}
\psi_{SST_\lambda}(1,2,3)
v_{S,1}v_{S,2}v_{T,\lambda,3}
\nonumber\\
&+
\frac12\sum_{\lambda,\lambda'}
\int_{123}
\psi_{ST_\lambda T_{\lambda'}}(1,2,3)
v_{S,1}v_{T,\lambda,2}v_{T,\lambda',3}
\nonumber\\
&+
\frac1{3!}
\sum_{\lambda_1,\lambda_2,\lambda_3}
\int_{123}
\psi_{T_{\lambda_1}T_{\lambda_2}T_{\lambda_3}}(1,2,3)
v_{T,\lambda_1,1}
v_{T,\lambda_2,2}
v_{T,\lambda_3,3}.
\label{eq:purity-contracting-W3}
\end{align}
Here
\begin{align}
\int_{123}
&\equiv
\prod_{a=1}^3
\int\frac{d^3k_a}{(2\pi)^3}
(2\pi)^3
\delta^{(3)}
\left(
\mathbf k_1+\mathbf k_2+\mathbf k_3
\right).
\label{eq:purity-contracting-measure-123}
\end{align}

For the scalar kernel, let
\begin{align}
K_a
&=
K_S(k_a,\eta),
&
D_a
&=
D_SK_S(k_a,\eta),
&
q_{ab}
&=
\mathbf k_a\cdot\mathbf k_b,
\label{eq:purity-contracting-scalar-leg-profiles}
\end{align}
and let \(\operatorname{Sym}_{123}\) denote the sum over all six
permutations of the leg labels, without division by six.
In the notation of Eq.~\eqref{eq:purity-contracting-raw-scalar-18}
the vertex reads
\begin{align}
{\cal V}_{SSS}(1,2,3;\eta)
=
\operatorname{Sym}_{123}
\Bigg\{&
\lambda_1D_1D_2D_3
+
\lambda_2K_1D_2D_3
-
\lambda_3k_3^2D_1D_2K_3
-
\lambda_4k_3^2K_1D_2K_3
\nonumber\\
&-
\lambda_5q_{23}D_1K_2K_3
-
\lambda_6q_{23}K_1K_2K_3
+
\lambda_7k_2^2k_3^2D_1K_2K_3
\nonumber\\
&+
\lambda_8k_2^2k_3^2K_1K_2K_3
+
\lambda_9k_1^2q_{23}K_1K_2K_3
+
\lambda_{10}q_{23}^2D_1K_2K_3
\nonumber\\
&+
\lambda_{11}q_{23}^2K_1K_2K_3
+
\lambda_{12}\frac{q_{23}}{k_3^2}
D_1K_2D_3
-
\lambda_{13}\frac{k_1^2q_{23}}{k_3^2}
K_1K_2D_3
\nonumber\\
&+
\lambda_{14}
\frac{k_1^2q_{23}}{k_2^2k_3^2}
K_1D_2D_3
+
\lambda_{15}
\frac{q_{23}^2}{k_2^2k_3^2}
D_1D_2D_3
\nonumber\\
&+
\lambda_{16}
\frac{q_{23}^2}{k_2^2k_3^2}
K_1D_2D_3
-
\lambda_{17}
\frac{q_{23}^2}{k_3^2}
D_1K_2D_3
-
\lambda_{18}
\frac{q_{23}^2}{k_3^2}
K_1K_2D_3
\Bigg\}.
\label{eq:purity-contracting-SSS-vertex}
\end{align}
Here and in the mixed channels below, the time integrals give the
bulk kernels. They coincide with the full kernels for Gaussian
preparation. For the scalar channel we obtain
\begin{align}
{\psi^{\rm bulk}_{SSS}}(1,2,3;\eta_\star)
&=
-i
\int_{\eta_i}^{\eta_\star}
d\eta\,
{\cal V}_{SSS}(1,2,3;\eta).
\label{eq:purity-contracting-SSS-kernel}
\end{align}
We sum all terms before squaring the kernel to keep their interference.

For the mixed kernels it is convenient to define the scalar profiles of
\(\zeta\), \(\alpha\), and \(\beta\) generated by one scalar boundary
leg:
\begin{align}
\mathfrak z_a
&\equiv
\frac{K_S(k_a,\eta)}{z_S},
\nonumber\\
\mathfrak a_a
&\equiv
\frac{\mathcal G_T}{\Theta}
\frac{
D_SK_S(k_a,\eta)
}{
a z_S
},
\nonumber\\
\mathfrak b_a
&\equiv
-\frac{\mathcal G_T}{\Theta}
\frac{
K_S(k_a,\eta)
}{
z_S
}
-
\frac{
a\mathcal G_S
}{
\mathcal G_Tz_S
}
\frac{
D_SK_S(k_a,\eta)
}{
k_a^2
}.
\label{eq:purity-contracting-mixed-profiles}
\end{align}
The last sign follows from
\(\partial^{-2}\to-k^{-2}\) on a nonzero Fourier mode. For an \(SST\)
vertex, legs 1 and 2 are scalar and leg 3 is tensor. The tensor dependence
factorizes as
\begin{align}
\psi_{SST_\lambda}(1,2,3)
&=
\sqrt2\,
e_{ij}^{\lambda}(\widehat{\mathbf k}_3)
k_{1i}k_{2j}\,
{\cal I}_{SST}(1,2,3),
\label{eq:purity-contracting-SST-factorization}
\end{align}
where the raw time integral is
\begin{align}
{\cal I}_{SST}(1,2,3)
=
-i\int_{\eta_i}^{\eta_\star}d\eta\,
\Bigg\{&
\frac{\sqrt{\mathcal G_T}}{2}
D_TK_T(k_3,\eta)
\left[
(\mathfrak a_1-3\mathfrak z_1)\mathfrak b_2
+
(1\leftrightarrow2)
\right]
\nonumber\\
&+
2a_{(h)}
K_T(k_3,\eta)
\mathfrak z_1\mathfrak z_2
\nonumber\\
&+
2a_{(h)}
K_T(k_3,\eta)
\left(
\mathfrak a_1\mathfrak z_2
+
\mathfrak a_2\mathfrak z_1
\right)
\nonumber\\
&+
\frac{
\sqrt{\mathcal G_T}\,k_3^2
}{
2a
}
K_T(k_3,\eta)
\mathfrak b_1\mathfrak b_2
\Bigg\}.
\label{eq:purity-contracting-SST-integral}
\end{align}
For an \(STT\) vertex, leg 1 is scalar and legs 2 and 3 are tensors. One
has
\begin{align}
\psi_{ST_\lambda T_{\lambda'}}(1,2,3)
&=
2
\left[
e^{\lambda}(\widehat{\mathbf k}_2):
e^{\lambda'}(\widehat{\mathbf k}_3)
\right]
{\cal I}_{STT}(1,2,3),
\label{eq:purity-contracting-STT-factorization}
\end{align}
with
\begin{align}
{\cal I}_{STT}(1,2,3)
=
-i\int_{\eta_i}^{\eta_\star}d\eta\,
\Bigg[&
\frac14
(3\mathfrak z_1-\mathfrak a_1)
D_TK_T(k_2,\eta)
D_TK_T(k_3,\eta)
\nonumber\\
&+
\frac{
\mathbf k_2\cdot\mathbf k_3
}{4}
(\mathfrak z_1+\mathfrak a_1)
K_T(k_2,\eta)K_T(k_3,\eta)
\nonumber\\
&+
\frac{\mathfrak b_1}{4a}
\Big[
(\mathbf k_1\cdot\mathbf k_3)
D_TK_T(k_2,\eta)K_T(k_3,\eta)
\nonumber\\
&\hspace{24mm}
+
(\mathbf k_1\cdot\mathbf k_2)
D_TK_T(k_3,\eta)K_T(k_2,\eta)
\Big]
\Bigg].
\label{eq:purity-contracting-STT-integral}
\end{align}
Equations~\eqref{eq:purity-contracting-SST-integral} and
\eqref{eq:purity-contracting-STT-integral} retain the full normalization
terms contained in \(Y\), \(W\), and \(Z_{ij}\). They do not use a
plane-wave approximation, an equation of motion, a nonlinear field
redefinition, or an EFT interaction.

\section{Evaluation of the finite-time kernels and purity integrals}
\label{sec:purity-numerics}

We evaluate the scalar vertex by inserting the linear lapse
and shift directly into Eq.~\eqref{eq:purity-contracting-raw-scalar-preconstraint}.
This keeps every term without matching the individual
\(\widehat\Lambda_i\). For the mixed vertices we use the original fields.
We do not integrate by parts in time.
The kernels written as time integrals in this appendix are the
bulk contributions in Eq.~\eqref{eq:scan-amplitudes}. For preparation A
the transported initial term must be included in each kernel before
performing the trace.

\paragraph{Partial trace for one momentum pair.}
We specialize the multifield calculation of
Ref.~\cite{AgeevAgeevaEvarovskaya:prep} to one pair. Let
\(\Psi_0=f(Q)g({\cal E})\) be the Gaussian product and
\(W=W_3\) the complex cubic term in Eq.~\eqref{eq:purity-contracting-W3}.
Denote averages with \(|f|^2\), \(|g|^2\) and \(|\Psi_0|^2\) by
subscripts \(X,E\) and \(0\), respectively.
The projection of \(-W\Psi_0\) orthogonal to each Gaussian factor
is \(-W_{\rm ent}\Psi_0\), with
\begin{align*}
 W_{\rm ent}&=W-\langle W\rangle_E-\langle W\rangle_X
                  +\langle W\rangle_0 .
\end{align*}
Both partial averages of \(W_{\rm ent}\) vanish. Absorb
\(W-W_{\rm ent}\) into the two reference vectors and the
normalization to first order. Labelling each reference vector
by zero, write
\(-W_{\rm ent}\Psi_0=\sum_{a\ne0,\,b\ne0}c_{ab}|a,b\rangle\).
Through second order the normalized partial trace has diagonal
blocks \(1-\operatorname{Tr}(cc^\dagger)\) and \(cc^\dagger\).
The off-diagonal blocks start at second order and enter the purity
quadratically. Hence the leading deficit for either pair is
\begin{align*}
 \Delta_X&=2\operatorname{Tr}(cc^\dagger)
          =2\langle |W_{\rm ent}|^2\rangle_0 .
\end{align*}
The modulus retains the contribution of a cubic phase.

In a volume \(V\), take
\(v(\mathbf x)=V^{-1/2}\sum_{\mathbf k}v_{\mathbf k}
e^{i\mathbf k\cdot\mathbf x}\). Each independent \(z=v_{\mathbf k}\)
has weight \(e^{-2a|z|^2}\), so
\(\langle |z|^2\rangle_0=1/(2a)\) and \(\langle z^2\rangle_0=0\).
For a generic triangle with one observed leg, permutations cancel
the factorials in \(W_3\). The triangle and its reverse are
orthogonal with equal norm. Together they contribute
\begin{align*}
 2\cdot 2\,\frac{|\psi_{XYZ}|^2}{V}
 \frac{1}{2a_X(p)}\frac{1}{2a_Y(k)}\frac{1}{2a_Z(r)}
 &=\frac{|\psi_{XYZ}|^2}{2V a_X(p)a_Y(k)a_Z(r)} .
\end{align*}
For two environmental legs of the same species the momentum
sum counts each triangle twice, giving \(b_{SS}=b_{TT}=1/4\)
with ordered helicity sums. Fixing the scalar leg in the mixed
channel gives \(b_{ST}=1/2\). Terms with two observed legs have
no free sum and vanish as \(V^{-1}\). Excluding the zero mode
and taking \(V^{-1}\sum_{\mathbf k}\to\int d^3k/(2\pi)^3\)
reproduces Eqs.~\eqref{eq:purity-contracting-Delta-SSS}--\eqref{eq:purity-contracting-Delta-STT}
and the tensor trace of section~\ref{sec:purity}.

\paragraph{Finite-time kernels.}
We choose a scalar system momentum \(p>0\) and evaluate the state at scalar
freeze-out.  It is convenient to introduce
\begin{align}
y
&=
1-\chi,
&
\delta
&=
\mu-1,
&
c_s^2
&=
\frac{2\delta y}{3},
&
\nu
&=
\frac{1+2\mu-3\chi}{2y},
\nonumber\\
B_f
&=
2\mu-3\chi,
&
x
&\equiv
-c_sp\eta,
&
x_\star
&=
-c_sp\eta_\star
=
\frac{B_f}{y},
&
x_i
&=
-c_sp\eta_i.
\label{eq:purity-numerics-dimensionless-time}
\end{align}
The calculation is performed on the finite interval
\begin{align}
x_\star
&\leq
x
\leq
x_i,
&
0
&<
x_\star
<
x_i.
\label{eq:purity-numerics-time-interval}
\end{align}
For figure~\ref{fig:purity-history} we fix \(\eta_i\), the initial
kernels and the comoving band. At each observation time \(\eta\)
we use \(-c_sp\eta\) in place of \(x_\star\) in the time integral,
the profile normalizations and the Gaussian widths.
Since
\(\eta=-\tau^y/(dy)\), the background functions entering the raw
vertices are explicit functions of \(x\):
\begin{align}
\tau(x)
&=
\left(
\frac{dyx}{c_sp}
\right)^{1/y},
&
a(x)
&=
d\,\tau(x)^\chi,
\nonumber\\
\mathcal G_T(x)
&=
g\,\tau(x)^{-2\mu},
&
\mathcal G_S(x)
&=
\frac{g g_S}{2}\tau(x)^{-2\mu},
&
g_S
&=
\frac{6}{y^2},
\nonumber\\
\Theta(x)
&=
gy\,\tau(x)^{-2\mu-1},
&
\Sigma(x)
&=
3g\chi(2-\chi)\tau(x)^{-2\mu-2},
\nonumber\\
\Xi(x)
&=
-6gy\,\tau(x)^{-2\mu-1},
&
z_S(x)
&=
d\sqrt{g g_S}\,\tau(x)^{\chi-\mu},
\nonumber\\
a_{(h)}(x)
&=
d\sqrt g\,\tau(x)^{\chi-\mu}.
\label{eq:purity-numerics-background}
\end{align}
These formulas remove all background differential equations from the
numerical problem.

For a species \(A=S,T\), with \(c_S=c_s\) and \(c_T=1\), the exact
bulk-to-boundary profile and its normalization-covariant derivative are
\begin{align}
K_A(k;x)
&=
\sqrt{\frac{x}{x_\star}}\,
\frac{
H_\nu^{(2)}\!\left(\beta_A(k)x\right)
}{
H_\nu^{(2)}\!\left(\beta_A(k)x_\star\right)
},
&
\beta_A(k)
&=
\frac{c_Ak}{c_sp},
\nonumber\\
{\cal D}_A K_A(k;x)
&\equiv
K_A'(k,\eta)
-\frac{z_A'}{z_A}K_A(k,\eta)
\nonumber\\
&=
-c_Ak
\sqrt{\frac{x}{x_\star}}\,
\frac{
H_{\nu-1}^{(2)}\!\left(\beta_A(k)x\right)
}{
H_\nu^{(2)}\!\left(\beta_A(k)x_\star\right)
}.
\label{eq:purity-numerics-profiles}
\end{align}
Here \(z_S\) is the scalar normalization and \(z_T=a_{(h)}\); they have
the same logarithmic derivative on the power-law background.  A prime in
the definition of \({\cal D}_A\) is a derivative with respect to
\(\eta\), not \(x\).  The Gaussian widths appearing in the partial trace
are
\begin{align}
a_A(k;\eta_\star)
&\equiv
\operatorname{Re}A_A(k;\eta_\star)
\nonumber\\
&=
\frac{
2c_sp
}{
\pi x_\star
\left|
H_\nu^{(1)}
\!\left(\beta_A(k)x_\star\right)
\right|^2
}.
\label{eq:purity-numerics-widths}
\end{align}
The profiles and widths satisfy
\(K_A(k;x_\star)=1\) and \(a_A(k;\eta_\star)>0\).

For each scalar leg \(a=1,2,3\) we define
\begin{align}
\mathfrak z_a(x)
&=
\frac{
K_S(k_a;x)
}{
z_S(x)
},
&
\mathfrak d_a(x)
&=
\frac{
{\cal D}_S K_S(k_a;x)
}{
a(x)z_S(x)
},
\nonumber\\
\mathfrak n_a(x)
&=
\frac{
\mathcal G_T(x)
}{
\Theta(x)
}
\mathfrak d_a(x),
&
\mathfrak b_a(x)
&=
-\frac{
\mathcal G_T(x)
}{
\Theta(x)
}
\mathfrak z_a(x)
-
\frac{
a(x)\mathcal G_S(x)
}{
\mathcal G_T(x)z_S(x)
}
\frac{
{\cal D}_S K_S(k_a;x)
}{
k_a^2
}.
\label{eq:purity-numerics-scalar-profiles}
\end{align}
These are the profiles of \(\zeta\), \(\dot\zeta\), \(\alpha\)
and \(\beta\), respectively. In our earlier notation
\(\mathfrak n_a=\mathfrak a_a\), \({\cal D}_A=D_A\) and
\(Q_{ab}=q_{ab}\). Momentum conservation gives
\begin{align}
Q_{ab}
&\equiv
\mathbf k_a\cdot\mathbf k_b,
&
Q_{12}
&=
\frac{k_3^2-k_1^2-k_2^2}{2},
\nonumber\\
Q_{23}
&=
\frac{k_1^2-k_2^2-k_3^2}{2},
&
Q_{31}
&=
\frac{k_2^2-k_3^2-k_1^2}{2}.
\label{eq:purity-numerics-dot-products}
\end{align}
Let \(\operatorname{Sym}_{123}\) denote the sum over all six assignments
of the ordered labels \((i,j,\ell)\) to \((1,2,3)\), without division by
six.  The complete raw scalar vertex to be evaluated numerically
is
\begin{align}
{\cal V}_{SSS}^{\rm raw}(1,2,3;x)
=
\operatorname{Sym}_{123}
\Bigg\{&
-a^4\Sigma\,
\mathfrak n_i\mathfrak n_j\mathfrak n_\ell
+
3a^4\Sigma\,
\mathfrak z_i\mathfrak n_j\mathfrak n_\ell
+
a^4\Xi\,
\mathfrak d_i\mathfrak n_j\mathfrak n_\ell
\nonumber\\
&+
\frac{a^2\Xi}{3}
k_i^2
\mathfrak b_i\mathfrak n_j\mathfrak n_\ell
+
2a^2\Theta Q_{j\ell}
\mathfrak n_i\mathfrak z_j\mathfrak b_\ell
+
18a^4\Theta
\mathfrak n_i\mathfrak z_j\mathfrak d_\ell
\nonumber\\
&-
\frac{\mathcal G_T}{2}
\left(
Q_{j\ell}^2-k_j^2k_\ell^2
\right)
\mathfrak n_i\mathfrak b_j\mathfrak b_\ell
+
2a^2\Theta k_j^2
\mathfrak n_i\mathfrak b_j\mathfrak z_\ell
\nonumber\\
&+
2a^2\mathcal G_T k_j^2
\mathfrak n_i\mathfrak b_j\mathfrak d_\ell
+
2a^2\mathcal G_T k_\ell^2
\mathfrak n_i\mathfrak z_j\mathfrak z_\ell
+
a^2\mathcal G_T Q_{j\ell}
\mathfrak n_i\mathfrak z_j\mathfrak z_\ell
\nonumber\\
&+
3a^4\mathcal G_T
\mathfrak n_i\mathfrak d_j\mathfrak d_\ell
-
a^2\mathcal G_T Q_{j\ell}
\mathfrak z_i\mathfrak z_j\mathfrak z_\ell
-
9a^4\mathcal G_T
\mathfrak z_i\mathfrak d_j\mathfrak d_\ell
\nonumber\\
&-
2a^2\mathcal G_T Q_{ij}
\mathfrak b_i\mathfrak z_j\mathfrak d_\ell
-
2a^2\mathcal G_T k_i^2
\mathfrak b_i\mathfrak d_j\mathfrak z_\ell
\nonumber\\
&+
\frac{3\mathcal G_T}{2}
\left(
Q_{j\ell}^2-k_j^2k_\ell^2
\right)
\mathfrak z_i\mathfrak b_j\mathfrak b_\ell
-
2\mathcal G_T k_i^2Q_{j\ell}
\mathfrak b_i\mathfrak b_j\mathfrak z_\ell
\Bigg\}.
\label{eq:purity-numerics-raw-SSS-vertex}
\end{align}
All background quantities are evaluated at the same \(x\).
Equation~\eqref{eq:purity-numerics-raw-SSS-vertex} includes the
terms from the time dependence of the canonical normalization.
The bulk contribution to the scalar kernel is
\begin{align}
{\psi^{\rm bulk}_{SSS}}(k_1,k_2,k_3;\eta_\star)
&=
-\frac{i}{c_sp}
\int_{x_\star}^{x_i}
dx\,
{\cal V}_{SSS}^{\rm raw}(k_1,k_2,k_3;x).
\label{eq:purity-numerics-SSS-kernel}
\end{align}
The factor \((c_sp)^{-1}\) follows from
\(d\eta=-dx/(c_sp)\).

The mixed kernels are evaluated from the unredefined raw actions.  For
an \(SST\) vertex, legs 1 and 2 are scalar and leg 3 is tensor.  We write
\begin{align}
\psi_{SST_\lambda}(1,2,3)
&=
\sqrt2\,
e_{ij}^{\lambda}(\widehat{\mathbf k}_3)
k_{1i}k_{2j}\,
{\cal I}_{SST}(1,2,3),
\label{eq:purity-numerics-SST-factorization}
\end{align}
where
\begin{align}
{\cal I}_{SST}(1,2,3)
=
-\frac{i}{c_sp}
\int_{x_\star}^{x_i}dx\,
\Bigg\{&
\frac{\sqrt{\mathcal G_T}}{2}
{\cal D}_T K_T(k_3)
\Big[
(\mathfrak n_1-3\mathfrak z_1)\mathfrak b_2
+
(\mathfrak n_2-3\mathfrak z_2)\mathfrak b_1
\Big]
\nonumber\\
&+
2a_{(h)}K_T(k_3)
\mathfrak z_1\mathfrak z_2
+
2a_{(h)}K_T(k_3)
\left(
\mathfrak n_1\mathfrak z_2
+
\mathfrak n_2\mathfrak z_1
\right)
\nonumber\\
&+
\frac{
\sqrt{\mathcal G_T}\,k_3^2
}{
2a
}
K_T(k_3)
\mathfrak b_1\mathfrak b_2
\Bigg\}.
\label{eq:purity-numerics-SST-kernel}
\end{align}
All functions in the integrand of
Eq.~\eqref{eq:purity-numerics-SST-kernel} are evaluated at \(x\).

For an \(STT\) vertex, leg 1 is scalar and legs 2 and 3 are tensors:
\begin{align}
\psi_{ST_\lambda T_{\lambda'}}(1,2,3)
&=
2
\left[
e^{\lambda}(\widehat{\mathbf k}_2):
e^{\lambda'}(\widehat{\mathbf k}_3)
\right]
{\cal I}_{STT}(1,2,3),
\label{eq:purity-numerics-STT-factorization}
\end{align}
with
\begin{align}
{\cal I}_{STT}(1,2,3)
=
-\frac{i}{c_sp}
\int_{x_\star}^{x_i}dx\,
\Bigg\{&
\frac14
\left(
3\mathfrak z_1-\mathfrak n_1
\right)
{\cal D}_T K_T(k_2)
{\cal D}_T K_T(k_3)
\nonumber\\
&+
\frac{Q_{23}}{4}
\left(
\mathfrak z_1+\mathfrak n_1
\right)
K_T(k_2)K_T(k_3)
\nonumber\\
&+
\frac{\mathfrak b_1}{4a}
\Big[
Q_{13}\,
{\cal D}_T K_T(k_2)K_T(k_3)
+
Q_{12}\,
{\cal D}_T K_T(k_3)K_T(k_2)
\Big]
\Bigg\}.
\label{eq:purity-numerics-STT-kernel}
\end{align}
The plus sign in the last line follows from the two spatial
derivatives, which give an extra minus sign in Fourier space.
For the trace we use the sides of the momentum triangle,
\begin{align}
q
&=
\frac{k}{p},
&
s
&=
\frac{r}{p},
&
r
&=
|\mathbf p+\mathbf k|,
\nonumber\\
u
&\equiv
\widehat{\mathbf p}\cdot\widehat{\mathbf k}
=
\frac{s^2-1-q^2}{2q},
&
\xi
&\equiv
\widehat{\mathbf k}\cdot\widehat{\mathbf r}
=
\frac{1-q^2-s^2}{2qs}.
\label{eq:purity-numerics-triangle-variables}
\end{align}
The triangle condition and the azimuthally reduced measure are
\begin{align}
|1-q|
&\leq
s
\leq
1+q,
&
\frac{d^3k}{(2\pi)^3}
&=
\frac{
p^3 q s
}{
4\pi^2
}
\,dq\,ds.
\label{eq:purity-numerics-triangle-measure}
\end{align}
For instance, in \(SST\) the tensor momentum \(r\) is of order
\(c_s p\). At fixed \(q\simeq1\) one has \(du=s\,ds/q\), so a
small interval in \(s\) corresponds to a still narrower interval
in the angular variable \(u\).

Let the physical trace window at \(\eta_\star\) be measured relative to
the scalar system energy,
\begin{align}
\ell_{\rm IR}
&=
\frac{
E_{\rm IR}
}{
E_S(p,\eta_\star)
},
&
\ell_{\rm UV}
&=
\frac{
E_{\rm UV}
}{
E_S(p,\eta_\star)
},
&
0
&<
\ell_{\rm IR}
\leq
1
\leq
\ell_{\rm UV}.
\label{eq:purity-numerics-energy-window}
\end{align}
A scalar environmental momentum then lies in
\begin{align}
{\cal R}_S
&=
\left[
\ell_{\rm IR},
\ell_{\rm UV}
\right],
\label{eq:purity-numerics-scalar-range}
\end{align}
whereas a tensor environmental momentum lies in
\begin{align}
{\cal R}_T
&=
\left[
c_s\ell_{\rm IR},
c_s\ell_{\rm UV}
\right].
\label{eq:purity-numerics-tensor-range}
\end{align}
For intervals \({\cal R}_1\) and \({\cal R}_2\), define the corresponding
triangle domain by
\begin{align}
{\cal T}({\cal R}_1,{\cal R}_2)
&=
\left\{
(q,s):
q\in{\cal R}_1,\quad
s\in{\cal R}_2,\quad
|1-q|\leq s\leq1+q
\right\}.
\label{eq:purity-numerics-domain}
\end{align}
The \(STT\) domain is empty unless
\begin{align}
2c_s\ell_{\rm UV}
&\geq
1.
\label{eq:purity-numerics-STT-threshold}
\end{align}
This is a kinematic statement: two tensor environment momenta below the
chosen energy cutoff cannot balance the scalar system momentum when their
largest allowed comoving magnitudes sum to less than \(p\).

Using the full kernels \(\psi^{\rm bulk}+\psi^{\rm in}\)
and the polarization sums of section~\ref{sec:purity}, we obtain
\begin{align}
\Delta_{SSS}(p)
={}&
\frac{
p^3
}{
16\pi^2 a_S(p)
}
\int_{{\cal T}({\cal R}_S,{\cal R}_S)}
dq\,ds\,
q s\,
\frac{
\left|
\psi_{SSS}(p,pq,ps)
\right|^2
}{
a_S(pq)a_S(ps)
},
\label{eq:purity-numerics-Delta-SSS}
\\
\Delta_{SST}(p)
={}&
\frac{
p^3
}{
4\pi^2 a_S(p)
}
\int_{{\cal T}({\cal R}_S,{\cal R}_T)}
dq\,ds\,
q s\,
\frac{
{\cal P}_{SST}(p,q,s)
\left|
{\cal I}_{SST}(p,pq,ps)
\right|^2
}{
a_S(pq)a_T(ps)
},
\label{eq:purity-numerics-Delta-SST}
\\
\Delta_{STT}(p)
={}&
\frac{
p^3
}{
4\pi^2 a_S(p)
}
\int_{{\cal T}({\cal R}_T,{\cal R}_T)}
dq\,ds\,
q s\,
\frac{
{\cal P}_{STT}(q,s)
\left|
{\cal I}_{STT}(p,pq,ps)
\right|^2
}{
a_T(pq)a_T(ps)
},
\label{eq:purity-numerics-Delta-STT}
\end{align}
where
\begin{align}
{\cal P}_{SST}(p,q,s)
&=
p^4
\frac{
q^4(1-u^2)^2
}{
s^4
},
&
u
&=
\frac{s^2-1-q^2}{2q},
\nonumber\\
{\cal P}_{STT}(q,s)
&=
1+6\xi^2+\xi^4,
&
\xi
&=
\frac{1-q^2-s^2}{2qs}.
\label{eq:purity-numerics-polarization-factors}
\end{align}
Equations
\eqref{eq:purity-numerics-SSS-kernel},
\eqref{eq:purity-numerics-SST-kernel},
\eqref{eq:purity-numerics-STT-kernel}, and
\eqref{eq:purity-numerics-Delta-SSS}--\eqref{eq:purity-numerics-Delta-STT}
define the integrals to be evaluated numerically.
In the mixed channels we apply the same prescription to
\({\cal I}_{SST}\) and \({\cal I}_{STT}\) with the time-independent
polarization tensors factored out.

For generic \(\nu\), the finite-time integrals are incomplete
triple-Hankel integrals.  Each term can be reduced to the master family
\begin{align}
{\mathfrak H}_{\rho}^{abc}
\left(
\beta_1,\beta_2,\beta_3;
x_\star,x_i
\right)
&=
\int_{x_\star}^{x_i}
dx\,
x^\rho
H_{\nu-a}^{(2)}(\beta_1x)
H_{\nu-b}^{(2)}(\beta_2x)
H_{\nu-c}^{(2)}(\beta_3x),
\nonumber\\
a,b,c
&\in
\{0,1\}.
\label{eq:purity-numerics-master-Hankel}
\end{align}
This representation is useful for analytic checks. For large \(x_i\), the
prescription below evaluates the exact profile products directly.

The oscillatory time integral is divided into finite segments.  For a
given cubic kernel, define the dimensionless total early-time frequency
\begin{align}
\Omega_x
&=
\beta_1+\beta_2+\beta_3.
\label{eq:purity-numerics-total-phase}
\end{align}
The segment size is chosen so that
\begin{align}
\Delta x
&\leq
\frac{\pi}{\Omega_x}.
\label{eq:purity-numerics-segment-size}
\end{align}
On every segment the real and imaginary parts are integrated by
Gauss--Legendre quadrature. We test convergence by
increasing the quadrature orders as detailed in
appendix~\ref{sec:prep-details}. The outer \((q,s)\) integrations are also performed by Gauss--Legendre
quadrature, with the \(s\)-interval intersected explicitly with the
triangle inequalities at each value of \(q\).

Changing \(x_i\) and imposing \(\psi_{ABC,i}=0\) anew prepares
a different state. There is no reason to expect convergence as
\(x_i\to\infty\). For the ranges in
Eqs.~\eqref{eq:purity-numerics-scalar-range}
and~\eqref{eq:purity-numerics-tensor-range}, the smallest initial
Hankel argument is
\begin{align}
\beta_{\min}x_i
&=
\ell_{\rm IR}x_i.
\label{eq:purity-numerics-initial-argument}
\end{align}
For a prescribed value of \(\ell_{\rm IR}x_i\), lowering
\(\ell_{\rm IR}\) moves the initial slice towards the past.
At \(p=k_\star\), \(E_S(p,\eta_i)\tau_i=yx_i\) and
\(\Lambda_{3,J}\tau\propto x^{-(1-n_s)/6}\). Thus
\begin{align*}
 \frac{E_S(p,\eta_i)}{\Lambda_{3,J}(\tau_i)}
 &=yx_i\,\epsEFT(\tau_f)
   \left(\frac{yx_i}{B_f}\right)^{\delta/(3y)} .
\end{align*}
The highest retained frequency gives a further factor
\(\ell_{\rm UV}\). Improving the initial WKB approximation by
increasing \(x_i\) can therefore violate the local frequency
bound.

The Gaussian widths must be positive and each kernel symmetric
under exchange of identical legs. Every retained mode must satisfy
\begin{align}
E_A(k,\eta)
&<
E_{\rm strong}(\eta),
&
E_{\rm strong}(\eta)
&>
E_{\rm cl}(\eta)
\sim
\tau^{-1},
\qquad
\eta_i\leq\eta\leq\eta_\star.
\label{eq:purity-numerics-history-check}
\end{align}
The check in Eq.~\eqref{eq:purity-numerics-history-check} concerns
the physical strong-coupling scale. Our finite-time selection
uses the coefficient estimates in
Eq.~\eqref{eq:purity-contracting-history-validity}.
The partial-wave condition at freeze-out alone leaves the
scattering bound at earlier times undetermined.

The leading result for the scalar pair is
\begin{align}
\gamma_S(p;\eta_\star)
&=
1-
\Delta_{SSS}(p)
-
\Delta_{SST}(p)
-
\Delta_{STT}(p)
+\cdots .
\label{eq:purity-numerics-final-purity}
\end{align}
Control of the leading purity expansion requires that the sum of
the three displayed corrections remain well below unity.

\paragraph{Tensor pair of fixed helicity.}

The reference scalar momentum remains \(p\). For the tensor trace
we set \(q=k/p_T\), \(s=r/p_T\), where \(p_T=c_s p\).
The profiles in Eq.~\eqref{eq:purity-numerics-profiles} still use
\(x=-c_s p\eta\). The integration intervals in units of \(p_T\) are
\begin{align*}
 {\cal R}^{(T)}_S&=[\ell_{\rm IR}/c_s,\ell_{\rm UV}/c_s],&
 {\cal R}^{(T)}_T&=[\ell_{\rm IR},\ell_{\rm UV}].
\end{align*}
We use the triangle domain of Eq.~\eqref{eq:purity-numerics-domain}
with these intervals. Set \(u=(s^2-1-q^2)/(2q)\) and
\(v=(q^2-1-s^2)/(2s)\), the cosines between the observed momentum
and the two environmental momenta. For \(BC=SS,ST,TT\) we find
\begin{align}
 \Delta_{T_\lambda BC}
 &=\frac{p_T^3}{4\pi^2a_T(p_T)}
 \int_{{\cal T}({\cal R}^{(T)}_B,{\cal R}^{(T)}_C)}
 dq\,ds\,qs\,
 \frac{{\cal F}_{T_\lambda BC}}{a_B(k)a_C(r)},
 \label{eq:tensor-trace-D}\\
 {\cal F}_{T_\lambda SS}
 &=\frac{p_T^4 q^4}{4}(1-u^2)^2
    |{\cal I}_{SST}(k,r,p_T)|^2,\nonumber\\
 {\cal F}_{T_\lambda ST}
 &=(1+6v^2+v^4)|{\cal I}_{STT}(k,p_T,r)|^2,\nonumber\\
 {\cal F}_{T_\lambda TT}
 &=\frac{p_T^4(1-u^2)^2}{64s^4}
 \sum_{h_2,h_3=\pm1}(h_1+h_2q+h_3s)^8
 |{\cal I}_{TTT}(p_T,k,r)|^2 .
 \label{eq:tensor-weights-D}
\end{align}
Here \(h_a=\lambda_a/2\), with \(\lambda_1=\lambda\) fixed.
The kernels include the transported initial term in
Eq.~\eqref{eq:scan-amplitudes}. All symmetry factors and environmental
helicity sums are included in \({\cal F}\). In particular,
\(|\sqrt2\,e^\lambda_{ij}k_i r_j|^2=k^4(1-u^2)^2\) by
transversality. The two identical scalars give the weight \(1/4\).
In the \(ST\) channel the scalar carries momentum \(k\). The sum
of \(|e^\lambda:e^{\lambda'}|^2\) over \(\lambda'\) is
\((1+6v^2+v^4)/2\), which combines with the squared vertex factor
and the weight \(1/2\).

For the last line, write \(e_a=e^{\lambda_a}(\widehat{\mathbf k}_a)\).
Differentiating Eq.~\eqref{eq:purity-contracting-raw-TTT-canonical}
with respect to all three tensor amplitudes gives
\begin{align*}
 {\cal E}_{123}
 &=\sum_{(a,b,c)\in S_3}\left[
 -(e_a\mathbf k_c)_i(e_b\mathbf k_c)_j(e_c)_{ij}
 +\tfrac12(e_a:e_c)(\mathbf k_c\cdot e_b\mathbf k_c)\right],\\
 \psi_{T_{\lambda_1}T_{\lambda_2}T_{\lambda_3}}
 &=2\sqrt2\,{\cal E}_{123}\,{\cal I}_{TTT},\qquad
 {\cal I}_{TTT}^{\rm bulk}
 =-\frac{i}{4c_s p}\int_{x_\star}^{x_i}
 \frac{dx}{a_{(h)}(x)}\prod_{a=1}^3K_T(k_a;x).
\end{align*}
The factor \(2\sqrt2\) follows from
Eq.~\eqref{eq:purity-contracting-canonical-fields}. For a unit
normal \(\mathbf n\) to the triangle, choose
\(\boldsymbol\varepsilon_a=(\mathbf n\times\widehat{\mathbf k}_a+
i h_a\mathbf n)/\sqrt2\) and
\(e_{a,ij}=\sqrt2\,\varepsilon_{a,i}\varepsilon_{a,j}\).
Then \(\boldsymbol\varepsilon_a\cdot\boldsymbol\varepsilon_b
=(\widehat{\mathbf k}_a\cdot\widehat{\mathbf k}_b-h_a h_b)/2\) and
\(\boldsymbol\varepsilon_a\cdot\mathbf k_c
=\mathbf n\cdot(\mathbf k_a\times\mathbf k_c)/(\sqrt2 k_a)\).
With \((k_1,k_2,k_3)=(p_T,k,r)\) the permutation sum reduces to
\begin{align*}
 {\cal E}_{123}
 &=\frac{\sqrt2\,p_T^2(1-u^2)}{16s^2}
 (h_1+h_2q+h_3s)^4 .
\end{align*}
Multiplying its squared modulus by \((2\sqrt2)^2/4\) and summing
over \(h_2,h_3\) gives Eq.~\eqref{eq:tensor-weights-D}.
If both observed helicities are retained together, their leading
deficits add in the continuum. Configurations containing two
specified observed momenta have zero measure in the trace.

As a normalization check, take the flat-space limit in A with
\(a_{(h)}=M_{\rm Pl}\), \(a_T(k)=k\), \(k_t=p_T+k+r\) and
\(I_a=k_t-2k_a\). The phase-stripped vertex is constant. The
initial term cancels the initial endpoint of the bulk integral,
giving \({\cal I}_{TTT}=-1/(4M_{\rm Pl}k_t)\).
Using \(4p_T^2k^2(1-u^2)=k_t I_1I_2I_3\) we obtain
\begin{align*}
 \Delta_{T_\lambda TT}^{\rm flat}
 &=\frac{1}{M_{\rm Pl}^2}\int\frac{d^3k}{(2\pi)^3}
 \frac{(I_1 I_2 I_3)^2(k_t^8+I_1^8+I_2^8+I_3^8)}
 {16384(p_Tkr)^5}.
\end{align*}
This reproduces the integrand of \(1-\gamma^+(p_T)\) in
Eq.~(4.25) of Ref.~\cite{DuasoPueyo:2025purity}, after reversing
the loop momentum. Comparing integrated values requires identical
momentum cuts.

\paragraph{Choice of pivot.}

In section~\ref{sec:purity-results} we fix \(p_S=k_\star\).
If we anchor the tensor at \(p_T=k_\star\), its scalar partner
has \(p_S=k_\star/c_s\), and the common freeze-out time changes.
At fixed dimensionless times and band the physical free profiles
scale as \(g^{-1/2}\) in units \(p_T=\tau_f=1\), while the action
is proportional to \(g\). Each squared cubic amplitude including
the Gaussian widths thus scales as \(g^{-1}\). Equations~\eqref{eq:eft-power-spectrum}
and~\eqref{eq:eft-g-over-freeze-time} give, for either preparation,
\begin{align*}
 \frac{\Delta_{T_\lambda,f}(p_T=c_s k_\star)}
      {\Delta_{T_\lambda,f}(p_T=k_\star)}
 &=\frac{\mathcal P_\zeta(k_\star)}
         {\mathcal P_\zeta(k_\star/c_s)}
 =c_s^{n_s-1}.
\end{align*}
This comparison applies at a fixed background whenever both
choices admit the specified \(R\). On the red branch the second
choice relaxes the upper frequency and background bounds.
Consequently the two pivot choices can select different sets
of backgrounds at the same \(R\).

\begingroup

\section{\texorpdfstring{Initial-state dependence and numerical evaluation of the purity}{Initial-state dependence and numerical evaluation of the purity}}
\label{sec:prep-details}

\subsection{A common initial slice for the retained modes}

We use the same comoving modes on every slice. Since the propagation
speeds are constant, the energy of a leg in units of the scalar pivot
energy is \(\beta_A(k)=c_A k/(c_s p)\) throughout the evolution. At
\(x_i=B_f R^y/y\) we thus have
\begin{align}
 c_A k|\eta_i|=\beta_A x_i,\qquad
 \frac{E_A}{E_{\rm bg}}=\beta_A B_f R^y,\qquad
 \frac{E_A}{\Lambda_{3,J}}=\beta_A B_f R^y\,\epsEFT(\tau_f)R^{\delta/3}.
 \label{eq:band-energies}
\end{align}
The WKB ratios are largest and \(E_A/E_{\rm bg}\) smallest at
\(\ell_{\rm IR}\), while \(E_A/\Lambda_{3,J}\) peaks at
\(\ell_{\rm UV}\). Solving Eq.~\eqref{eq:scan-all-legs} as in
Eq.~\eqref{eq:pivot-window-endpoints} gives
\begin{align}
\begin{aligned}
 R_{\min}&=\max\left\{1,
 \left[\frac{\max(1,y\xWKB)}{\ell_{\rm IR} B_f}\right]^{1/y}\right\},\\
 R_{\max}&=\min\left\{
 \left[\frac{\epsEFTmax}{\epsEFT(\tau_f)}\right]^{3/\delta},
 \left[\frac{1}{\ell_{\rm UV} B_f\,\epsEFT(\tau_f)}\right]^{1/(y+\delta/3)}
 \right\}.
\end{aligned}
\label{eq:band-window}
\end{align}
A common time exists if \(R_{\min}<R_{\max}\). Both
\(\epsEFT(\tau)\) and \(E_A/\Lambda_{3,J}\) decrease from
preparation to freeze-out, so it suffices to impose the two upper
bounds at \(\tau_i\). We use the ordering of the six interaction
scales established for the sampled backgrounds in
section~\ref{sec:comparison}.

\subsection{Local adiabatic expansion of the cubic kernel}
\label{sec:adiabatic-cubic}

{For a fixed state we can split the evolution at
any intermediate \(x\). Let \(P(x)\) denote the cubic kernel there
multiplied by the three profiles normalized at \(x_\star\).
Equation~\eqref{eq:scan-amplitudes} then reads
\begin{align*}
 \psi_f&=P(x)-\frac{i}{c_sp}
       \int_{x_\star}^{x}{\rm d}u\,{\cal V}(u).
\end{align*}
Differentiating at fixed \(\psi_f\) gives}
\begin{align}
 \frac{{\rm d}P}{{\rm d}x}=\frac{i}{c_sp}{\cal V}(x).
 \label{eq:kernel-flow}
\end{align}
Each \(H^{(2)}\) profile carries the early-time phase
\(e^{-i\beta_A x}\). Write \(P(x_i+z)=e^{-i\Omega_x z}U(z)\)
and use \(F(z)\) of section~\ref{sec:purity-results}.
With primes denoting \(z\)-derivatives, we obtain
\begin{align}
 U'-i\Omega_x U=\frac{i}{c_sp}F,\qquad
 U=-\frac{F}{c_sp\,\Omega_x}-\frac{i}{\Omega_x}U'.
 \label{eq:local-kernel-recursion}
\end{align}
Iteration at \(z=0\) gives Eq.~\eqref{eq:scan-adiabatic-kernel}.
In preparation A we set \(C=0\) in the homogeneous solution
\(U_{\rm hom}(z)=C e^{i\Omega_x z}\). A nonzero \(C\) would specify
independent initial correlations for each momentum triangle. We set
\(\psi_i=P(x_i)/(K_1K_2K_3)\) afresh at each \(x_i\). Exact transport
of one state by Eq.~\eqref{eq:kernel-flow} would leave \(\psi_f\) unchanged.

In flat space consider two canonically normalized massless fields
with constant speeds \(c_{(1)},c_{(2)}\) and interaction
\({\cal L}_{\rm int}=-g_{112}\phi_1^2\phi_2/2\).
Write \(\Omega=c_{(1)}(k_1+k_2)+c_{(2)}k_3=c_s p\,\Omega_x\), where
\(c_s p\) is the reference frequency used to define \(x\), and set
\(T=\eta_\star-\eta_i\). Since
\(\prod_j K_j(\eta)=e^{i\Omega(\eta-\eta_\star)}\), we have
\(F(z)=-g_{112}e^{-i\Omega T}\) for all \(z\).
Equation~\eqref{eq:scan-adiabatic-kernel} therefore gives
\(\psi_{112,i,\mathrm A}=g_{112}/\Omega\) at every truncation order.
Transporting this coefficient to \(\eta_\star\) gives
\begin{align*}
 \psi^{\rm bulk}_{112}
 &= i g_{112}\int_{\eta_i}^{\eta_\star}d\eta\,
       e^{i\Omega(\eta-\eta_\star)}
  =\frac{g_{112}}{\Omega}\big(1-e^{-i\Omega T}\big),\\
 \psi^{\rm in}_{112,\mathrm A}
 &=e^{-i\Omega T}\frac{g_{112}}{\Omega},\\
 \psi_{112,\star,\mathrm A}
 &=\psi^{\rm bulk}_{112}+\psi^{\rm in}_{112,\mathrm A}
   =\frac{g_{112}}{\Omega}
   =g_{112}\int_{-\infty}^{0}d\tau_E\,e^{\Omega\tau_E}.
\end{align*}
The last integral is the Euclidean vacuum prescription. Thus A
reproduces the tree-level cubic coefficient of the interacting vacuum
on every slice, even for unequal speeds. In G only the first line
survives. In the contracting background the free frequencies cannot
fix \(C\). Setting it to zero remains a choice of initial state.

WKB for the free modes does not bound derivatives of the interactions.
For a triangle with \(F(0)\ne0\) the magnitudes of successive terms
relative to the leading term in Eq.~\eqref{eq:scan-adiabatic-kernel}
are
\begin{align}
 {\cal R}_n&=\frac{|F^{(n)}(0)|}{\Omega_x^n|F(0)|}.
 \label{eq:kernel-term-sizes}
\end{align}
For the scalar pair we sample each of the two energy ratios
at five equally spaced values for the maps and nine for the scan
in \(R\), including both edges. The largest \({\cal R}_n\) for
\(n=1,\ldots,5\), respectively, are
{
\begin{align*}
 SSS\quad &0.342,\quad 0.0888,\quad 0.0156,\quad
 1.40\times10^{-3},\quad 2.04\times10^{-6},\\
 SST\quad &0.201,\quad 0.0275,\quad 0.00244,\quad
 1.54\times10^{-5},\quad 8.38\times10^{-6}.
\end{align*}}
The first correction in \(SSS\) reaches a third of the
leading term even for \(\epsWKB=0.05\). The decrease of the first
few terms does not establish convergence. Figure~\ref{fig:purity-time}
compares the results at \(N=4\) and \(5\).

\subsection{Initial entanglement and interference}

Equations~\eqref{eq:purity-contracting-bulk-boundary}
and~\eqref{eq:purity-contracting-Gaussian-width} imply, leg by leg,
\begin{align}
 |K_j(\eta_i)|^2=\frac{a_j(\eta_\star)}{a_j(\eta_i)},\qquad
 \frac{|\psi^{\rm in}|^2}{\prod_j a_j(\eta_\star)}
 =\frac{|\psi_i|^2}{\prod_j a_j(\eta_i)} .
 \label{eq:transport-widths}
\end{align}
For the same comoving modes the squared initial term thus gives
the initial correction. The bulk term is common to both states.
For either pair, at leading order, Eq.~\eqref{eq:scan-purity} gives
\begin{align}
 \Delta_{f,{\rm A}}=\Delta_{f,{\rm G}}+\Delta_{i,{\rm A}}
                     +\Delta_{\rm int},
 \label{eq:interference-purity}
\end{align}
where \(\Delta_{\rm int}\) is the trace of the cross term.
Applying the Cauchy--Schwarz inequality to the channel integrals
gives
\begin{align*}
 |\Delta_{\rm int}|&\leq
 2\sqrt{\Delta_{f,{\rm G}}\Delta_{i,{\rm A}}}.
\end{align*}
For the scalar pair the interference term nearly saturates
this bound with the negative sign (table~\ref{tab:interference}).
The small remainder at freeze-out gives no bound on higher orders.

\begin{table}[!htbp]
\centering\small
\begin{tabular}{ccccc}
\toprule
\(R\) & \(\Delta_{f,{\rm G}}\) & \(\Delta_{i,{\rm A}}\) &
\(\Delta_{\rm int}\) & \(\Delta_{f,{\rm A}}\)\\
\midrule
3.75 & 0.268637413 & 0.290022434 & \(-0.558166572\) & 0.000493275\\
3.80 & 0.287706758 & 0.310720587 & \(-0.597934069\) & 0.000493276\\
3.95 & 0.353344169 & 0.380205540 & \(-0.733056425\) & 0.000493283\\
\bottomrule
\end{tabular}
\caption{Scalar contributions to Eq.~\eqref{eq:interference-purity} for
\((\mu,\chi)=(1.0106,0.32)\), \(w=0.02\) and \(N=4\).
Extra digits show the cancellation at this order.}
\label{tab:interference}
\end{table}

\subsection{Numerical checks and dependence on the traced band}

We may set \(p=\tau_f=1\), so \(d=c_s/B_f\), or use
\(p_T=\tau_f=1\), so \(d=1/B_f\). In both cases we fix \(g\) by
Eq.~\eqref{eq:eft-g-over-freeze-time} at the scalar pivot.
For each momentum triangle we first integrate in time
with \(\Delta x\leq\pi/(1+2\ell_{\rm UV})\). We then integrate the
squared modulus of the full kernel over the two momenta,
using Gauss--Legendre quadrature for all three integrals.
For \(n\geq1\) we evaluate the derivatives by Cauchy's formula,
\begin{align}
 F^{(n)}(0)&\simeq\frac{n!}{M}
 \sum_{j=0}^{M-1}\frac{F(z_j)}{z_j^n},
 & z_j&=\rho_c e^{2\pi i j/M}.
 \label{eq:kernel-cauchy}
\end{align}
The circle is centred at \(x_i\) in the \(x\) plane and stays on
the same analytic branch of the profiles. We remove the rapid
phase before differentiating.

For the scalar maps and the scan in \(R\) we use
five nodes per momentum variable, nine per time segment
and \(M=16\) at \(\rho_c=0.8\). Repeating the calculation with
ten and fifteen nodes, respectively, and \(M=28\) at \(\rho_c=0.98\)
changes \(\gamma_f\) by less than \(10^{-12}\) at 25 test points
per scalar map and for both pairs at the 273 interior values of
\(R\) and the two limiting values in figure~\ref{fig:purity-time}.
This tests the integration at fixed orders in the interactions and
in the adiabatic expansion.

A Taylor expansion using the mode equation independently
checks the derivatives at the reference preparation and at the two
limits of the time scan. We also checked the angular weights by
direct polarization contractions on rotated momentum triangles.
Integrating over the observed momentum at fixed initial and
final times reproduces the factor \(1/(4c_s^3)\) relating the two
band averages in section~\ref{sec:purity-results}.

\ifextendedfigures
Figure~\ref{fig:purity-full} uses the same axes in each
row to show how the allowed region moves as the initial time
changes. Figure~\ref{fig:purity-maps} enlarges each region separately.

\begin{figure}[H]
\centering
\includegraphics[page=2,width=\linewidth,height=.72\textheight,keepaspectratio]{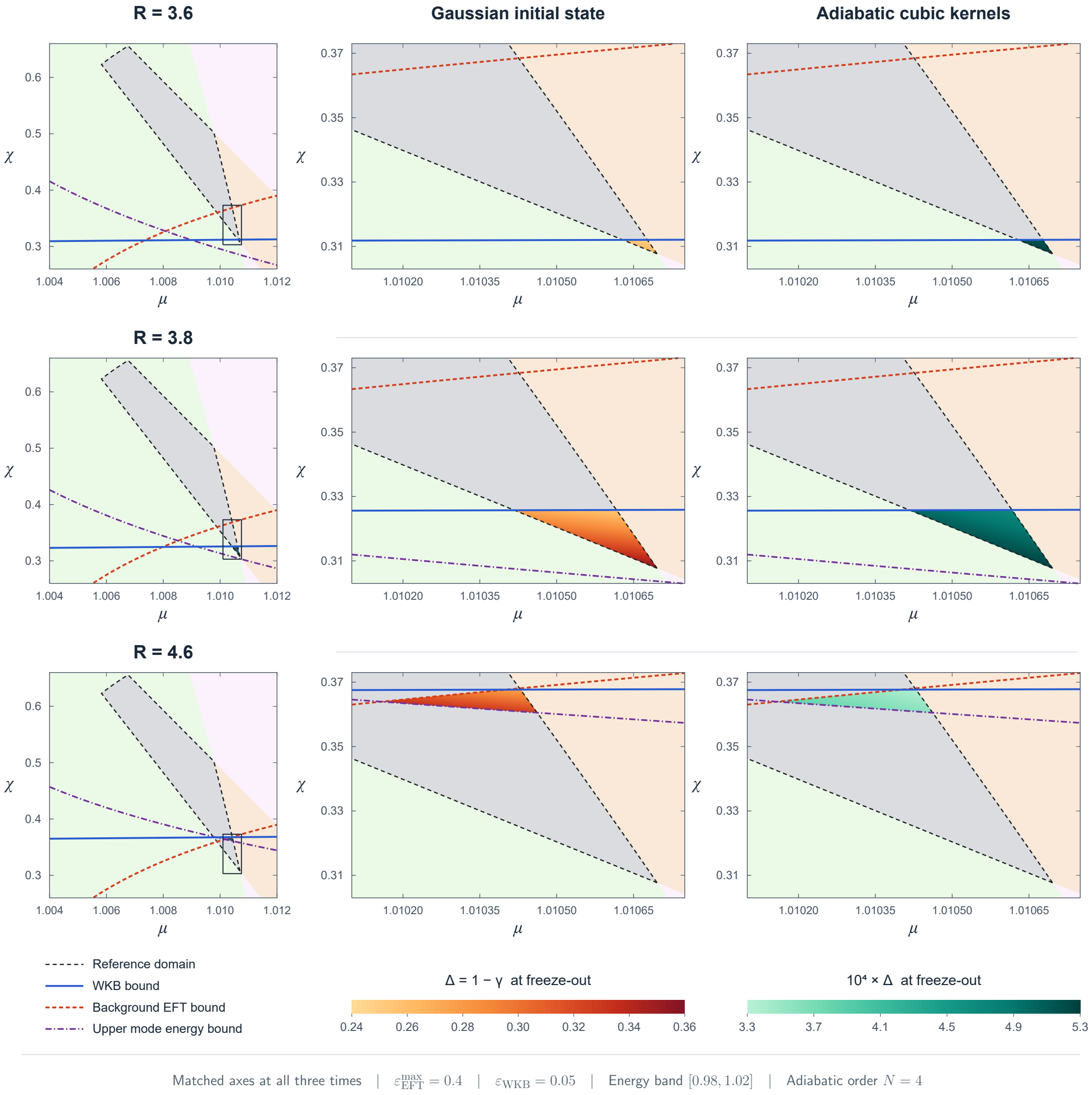}
\caption{The two preparations of figure~\ref{fig:purity-maps} on
common \((\mu,\chi)\) axes. The coloured regions satisfy
Eq.~\eqref{eq:scan-all-legs} inside the reference contour.
The two columns use different scales for the purity correction.}
\label{fig:purity-full}
\end{figure}
\fi

For the bandwidth scan in figure~\ref{fig:purity-band}
we use eight nodes per momentum variable, twelve per time segment,
\(M=22\), \(\rho_c=0.8\) and \(N=4\) for A. We keep the background
and the time slices of figure~\ref{fig:purity-history} fixed.
For a symmetric band
\(w=\ell_{\rm UV}-1=1-\ell_{\rm IR}\) and a preparation time
satisfying the background bound, Eq.~\eqref{eq:scan-all-legs} gives
{
\begin{align}
 w &<
 \min\left\{1-\frac{\xWKB}{x_i},\
 1-\frac{1}{B_fR^y},\
 \frac{1}{B_fR^y\,\epsEFT(\tau_i)}-1\right\}.
 \label{eq:band-half-width}
\end{align}
}
Here the WKB bound is active. We intersect the two momentum
intervals with the triangle inequalities before integration,
splitting the domain wherever the active boundary changes.
In the \(T_\lambda SS\) channel the first such change occurs
at \(2w=c_s\). The final tensor deficit remains small for both
states over the symmetric bands of figure~\ref{fig:purity-band}.

In the left panel of figure~\ref{fig:purity-band} we hold
\(\ell_{\rm IR}\) fixed at a value satisfying the WKB and lower
energy bounds. The upper edge can then approach
\(\ell_{\rm UV}=[B_fR^y\,\epsEFT(\tau_i)]^{-1}\)
from below.

\begin{figure}[H]
\centering
\includegraphics[width=.94\linewidth]{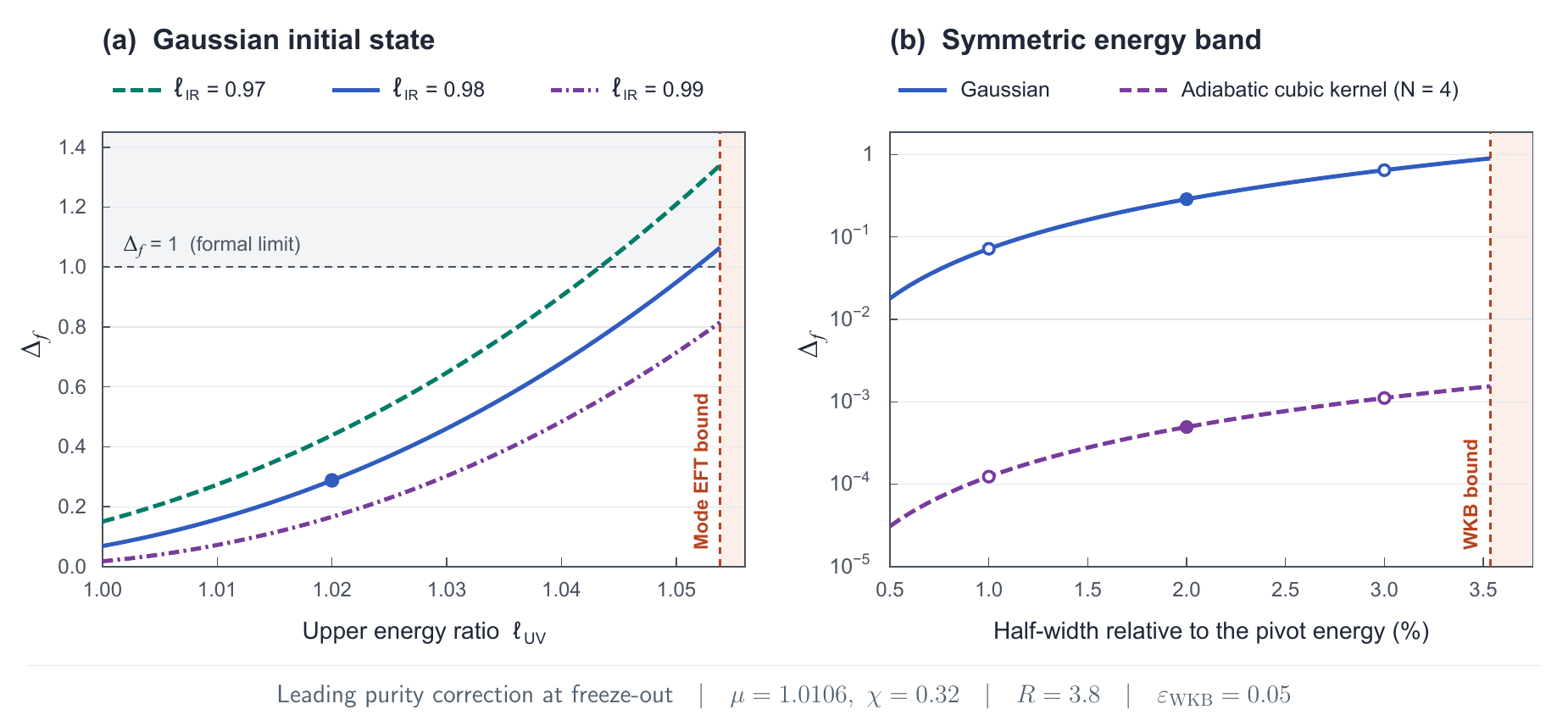}
\caption{Scalar deficit at freeze-out for \((\mu,\chi)=(1.0106,0.32)\)
and \(R=3.8\). Left, G with the lower edge fixed on each curve.
Right, G and A for symmetric bands \([1-w,1+w]\) on a logarithmic
vertical scale. The filled blue points give the same Gaussian
result for \([0.98,1.02]\). The vertical dashed lines mark the
upper frequency bound (left) and the WKB bound (right).
The horizontal line at \(\Delta_f=1\) marks zero truncated purity.
For the rightmost open blue circle (\(w=0.03\)),
\(\Delta_{S,f,\mathrm G}\simeq0.65\). A separate check along
this trajectory gives \(\max_\tau\Delta_{SSS,\mathrm G}\simeq1.20\).}
\label{fig:purity-band}
\end{figure}
\endgroup

\end{document}